%% file: main.tex
\pdfoutput=1
\documentclass[twocolumn]{aastex701}

\usepackage{array}
\usepackage{graphicx}
\usepackage{amsmath}
\usepackage{amssymb}
\usepackage{txfonts}
\usepackage{makecell}
\usepackage{enumitem}
\usepackage{bm}
\usepackage{comment}
\usepackage{color}
\usepackage{colortbl} 
\usepackage{natbib}
\usepackage{rotating}
\usepackage{refcount}
\usepackage{atbegshi}
\newtoks\origpageattr
\AtBeginDocument{\global\origpageattr\expandafter{\the\pdfpageattr}}
\AtBeginShipout{\ifnum\getpagerefnumber{rotpage:method}=\value{page}\global\pdfpageattr\expandafter{\the\origpageattr/Rotate 90}\else\global\pdfpageattr\expandafter{\the\origpageattr}\fi}
\usepackage{adjustbox}
\usepackage{caption}
\usepackage{supertabular}
\usepackage{multirow}
\usepackage{wrapfig}
\usepackage{tabularx}
\usepackage{hyperref}
\usepackage{refs}  
\usepackage{booktabs}   
\usepackage{morefloats}
\usepackage{CJKutf8}

\newcommand{\degree}{\ensuremath{{}^{\circ}}}
\newcommand{\plx}{\varpi}
\newcommand{\eplx}{\sigma_{\varpi}}
\newcommand{\plxsnr}{\ensuremath{\varpi/\sigma_{\varpi}}}

\defcitealias{Edenhofer2024}{E24}
\defcitealias{Zhang2023}{ZGR23}
\defcitealias{Quintana2025}{Q25}
\defcitealias{Quintana2026}{Q26}
\defcitealias{Rix2026}{HWR26}
\definecolor{pinkedit}{rgb}{0.91,0.16,0.54}

\definecolor{gennum}{rgb}{0.0,0.50,0.50}
\newcommand{\gen}[1]{#1}   %
\newcommand{\cat}{\texttt{XPOB3}}
\newcommand{\xpobgit}{\url{https://github.com/AlexanderLaroche/XPOB3}}   %
\newcommand{\xpobswdoi}{\href{https://doi.org/10.5281/zenodo.25164040}{doi:10.5281/zenodo.25164040}}   %
\newcommand{\xpobdoi}{\href{https://doi.org/10.5281/zenodo.25023736}{doi:10.5281/zenodo.25023736}}   %
\definecolor{unreadcol}{rgb}{0.42,0.16,0.56}
\newcommand{\isread}{}
\input{figures/p1_numbers.tex}
\input{v2/p1_numbers_v2.tex}   %
\colorlet{RED}{red}   %
\newcommand{\Nqueryall}{\gen{151,833,824}}

\newcommand{\Nfit}{\nNfit}

\newcommand{\Nquerytwo}{\gen{57,432,782}}
\newcommand{\Nfitall}{\gen{8,548,658}}

\newcommand{\NfitCool}{\nNfitCool}
\newcommand{\NfitPone}{\nNfitPone}

\newcommand{\Nnewfit}{\gen{1,488,670}}
\newcommand{\Nnewweak}{\gen{4,294,179}}
\newcommand{\Ntmpl}{\gen{2,021}}
\newcommand{\Ntmplhot}{\gen{124}}
\newcommand{\NOB}{\nNOB}
\newcommand{\cOB}{+0.007}               %
\newcommand{\PurR}{\nPurR}              %
\newcommand{\PurL}{\nPurL}              %

\newcommand{\BPRP}{\ensuremath{\mathit{BP}-\mathit{RP}}}
\newcommand{\cfit}{\ensuremath{(\mathit{BP}-\mathit{RP})_{0,{\rm fit}}}}

\begin{document}
 
\title{\cat: A catalog of 1 million OB stars in the Galactic Disk from Gaia DR3 XP spectrophotometry and 3D dust maps}
\shortauthors{Laroche et al.}
\shorttitle{\cat: 1 million Galactic OB-type stars from Gaia DR3 XP}

\author[0000-0002-5522-0217]{Alexander Laroche}
\affiliation{David A. Dunlap Department of Astronomy \& Astrophysics, University of Toronto, 50 St George St, Toronto, ON M5S 3H4, Canada}
\affiliation{Dunlap Institute for Astronomy \& Astrophysics, University of Toronto, 50 St George Street, Toronto, ON M5S 3H4, Canada}
\email[show]{alex.laroche@mail.utoronto.ca}

\author[0000-0003-2573-9832]{Joshua S. Speagle (\begin{CJK*}{UTF8}{gbsn}沈佳士\end{CJK*})}
\affiliation{David A. Dunlap Department of Astronomy \& Astrophysics, University of Toronto, 50 St George St, Toronto, ON M5S 3H4, Canada}
\affiliation{Dunlap Institute for Astronomy \& Astrophysics, University of Toronto, 50 St George Street, Toronto, ON M5S 3H4, Canada}
\affiliation{Department of Statistical Sciences, University of Toronto, 9th Floor, Ontario Power Building, 700 University Ave, Toronto, ON M5G 1Z5, Canada}
\affiliation{Department of Computer Science, University of Toronto, 40 St George Street, Toronto, ON M5S 2E4, Canada}
\affiliation{Data Sciences Institute, University of Toronto, 17th Floor, Ontario Power Building, 700 University Ave, Toronto, ON M5G 1Z5, Canada}
\email{j.speagle@utoronto.ca}

\author[0000-0001-7081-0082]{Maria R. Drout}
\affiliation{David A. Dunlap Department of Astronomy \& Astrophysics, University of Toronto, 50 St George St, Toronto, ON M5S 3H4, Canada}
\affiliation{Dunlap Institute for Astronomy \& Astrophysics, University of Toronto, 50 St George Street, Toronto, ON M5S 3H4, Canada}
\email{maria.drout@utoronto.ca}

\begin{abstract}
\input{v2/abstract}
\end{abstract}


\isread %
\input{v2/intro}
\input{v2/data}
\input{v2/model}

\input{v2/sample}

\input{v2/validation}
\isread %
\isread %
\isread %
\input{v2/selection}
\isread %
\input{v2/limitations}
\input{v2/science}

\isread %
\input{v2/summary}

\begin{acknowledgments}
We acknowledge helpful interactions on various aspects of this work. Catherine Zucker, Cameren Swiggum, and Matthew O'Callaghan provided valuable advice for comparisons to other OB-type samples, implications for star formation rates, and avenues to improve our templates and stellar parameters. Jiadong Li graciously shared code to perform error propagation to XP. Hans-Walter Rix and Johanna M\"uller-Horn suggested future work with Gaia DR4.

A.L.\ acknowledges support from the Natural Sciences and Engineering Research Council of Canada (NSERC) and is funded through an NSERC Canada Graduate Scholarship--Doctoral. A.L.\ is also supported by the Data Sciences Institute at the University of Toronto through grant number DSI-DSFY3R1P02. J.S.S.\ acknowledges support from the NSERC through funding reference RGPIN-2023-04849. 
M.R.D. acknowledges support from NSERC through grant RGPIN-2025-06224, the Canada Research Chairs Program (CRC-2023-00127), the Ontario ERA program (ER22-17-164) and the Dunlap Institute at the University of Toronto.
The Dunlap Institute is funded with an endowment established by the David Dunlap family and University of Toronto.

This work has made use of data from the European Space Agency (ESA) mission {\it Gaia} (\url{https://www.cosmos.esa.int/gaia}), processed by the {\it Gaia} Data Processing and Analysis Consortium (DPAC, \url{https://www.cosmos.esa.int/web/gaia/dpac/consortium}). Funding for the DPAC has been provided by national institutions, in particular the institutions participating in the {\it Gaia} Multilateral Agreement. This work also made use of the Python package \texttt{GaiaXPy}, developed and maintained by members of the Gaia DPAC, Coordination Unit 5 (CU5), and the Data Processing Centre located at the Institute of Astronomy, Cambridge, UK (DPCI).

\textit{Use of AI tools.} This work was aided by Claude \citep[Anthropic; used through Claude Code;][]{claude}, following \href{https://baas.aas.org/pub/2023i016/release/1}{guidelines} of the American Astronomical Society on AI-based writing tools. Claude was used to (i) write/edit code for figures and summary statistics; (ii) outline preliminary draft portions of the manuscript from detailed author instructions, which were subsequently \emph{heavily} revised and edited; (iii) compile literature and references.
\end{acknowledgments}

\facilities{Gaia}
\software{Astropy \citep{Astropy2022}, dustmaps \citep{Green2018}, GaiaXPy \citep{DeAngeli2023, Montegriffo2023}, healpy \citep{Zonca2019}, Matplotlib \citep{Hunter2007}, NumPy \citep{Harris2020}, PyTorch \citep{Paszke2019}, SciPy \citep{Virtanen2020}, XPOB3 (\xpobgit; catalog \xpobdoi; code \xpobswdoi)}

\appendix
\input{v2/appendix}

\bibliography{refs}{}
\bibliographystyle{aasjournalv7}

\end{document}

%% file: figures/p1_numbers.tex
\providecommand{\gen}[1]{#1}  %

\newcommand{\nALSmEligInMain}{\gen{93\%}}  %
\newcommand{\nALSmEligRed}{\gen{0.4\%}}  %
\newcommand{\nAVagree}{\gen{1--6\%}}  %
\newcommand{\nAVmaxDiff}{\gen{0.10\,mag}}  %
\newcommand{\nAVoffI}{\gen{-0.05}}  %
\newcommand{\nAVscatHigh}{\gen{0.50\,mag}}  %
\newcommand{\nAVscatLow}{\gen{0.16\,mag}}  %
\newcommand{\nBaseMisfitLate}{\gen{69\%}}  %
\newcommand{\nBayScaleCas}{\gen{11\%}}  %
\newcommand{\nBelowZAMSdelta}{\gen{0.09}}  %
\newcommand{\nBelowZAMSerr}{\gen{16\%}}  %
\newcommand{\nBelowZAMSfrac}{\gen{27\%}}  %
\newcommand{\nBinColShift}{\gen{0.03\,mag}}  %
\newcommand{\nBinCompStrict}{\gen{3--4\%}}  %
\newcommand{\nBinCompTier}{\gen{47\%}}  %
\newcommand{\nBinFrac}{\gen{0.8\%}}  %
\newcommand{\nBinLshift}{\gen{0.2--0.5\,mag}}  %
\newcommand{\nBinNullChi}{\gen{59}}  %
\newcommand{\nBinPhysTcut}{\gen{14\,kK}}  %
\newcommand{\nBinSBtwoLate}{\gen{12\%}}  %
\newcommand{\nBinSBtwoTier}{\gen{55\%}}  %
\newcommand{\nCCSNcubeCatXP}{\gen{7.8}}  %
\newcommand{\nClumpNR}{\gen{4,817}}  %
\newcommand{\nClumpOff}{\gen{+0.10\,dex}}  %
\newcommand{\nClumpTR}{\gen{17}}  %
\newcommand{\nCompLeligMidHot}{\gen{94\%}}  %
\newcommand{\nCompQelig}{\gen{99\%}}  %
\newcommand{\nCompRelig}{\gen{89\%}}  %
\newcommand{\nCompReligHot}{\gen{91\%}}  %
\newcommand{\nCompReligLow}{\gen{75\%}}  %
\newcommand{\nCompReligMap}{\gen{90\%}}  %
\newcommand{\nCompReligMid}{\gen{96\%}}  %
\newcommand{\nCompReligMidBright}{\gen{100\%}}  %
\newcommand{\nCompReligMidFaint}{\gen{86\%}}  %
\newcommand{\nCompReligMidHot}{\gen{96\%}}  %
\newcommand{\nCompReligSFD}{\gen{87\%}}  %
\newcommand{\nCoolFracL}{\gen{0.7\%}}  %
\newcommand{\nCoolFracR}{\gen{2.3\%}}  %
\newcommand{\nCovKappaMax}{\gen{0.027}}  %
\newcommand{\nCovNmemTyp}{\gen{481}}  %
\newcommand{\nCovScaleShareBright}{\gen{99\%}}  %
\newcommand{\nCovTmplBright}{\gen{3.28}}  %
\newcommand{\nCovTmplTyp}{\gen{0.21}}  %
\newcommand{\nCovXPmed}{\gen{2.0}}  %
\newcommand{\nCulpanCand}{\gen{2,549}}  %
\newcommand{\nCulpanCandAll}{\gen{61,585}}  %
\newcommand{\nCulpanCandIsl}{\gen{73\%}}  %
\newcommand{\nCulpanCandWeak}{\gen{91\%}}  %
\newcommand{\nCulpanLimRatio}{\gen{8}}  %
\newcommand{\nCulpanSdBLim}{\gen{2\%}}  %
\newcommand{\nCulpanSdOLim}{\gen{32\%}}  %
\newcommand{\nSSCand}{\gen{9,584}}  %
\newcommand{\nSScolBlue}{\gen{$-$0.58}}  %
\newcommand{\nSScolRed}{\gen{$-$0.37}}  %
\newcommand{\nSSmassCut}{\gen{1.6}}  %
\newcommand{\nSSmgBright}{\gen{$-$1.5}}  %
\newcommand{\nSSmgFaint}{\gen{+5.4}}  %
\newcommand{\nSSnearGap}{\gen{1.4}}  %
\newcommand{\nSSnearMass}{\gen{5.1}}  %
\newcommand{\nSSsdMGhi}{\gen{+5.4}}  %
\newcommand{\nSSsdMGlo}{\gen{+3.8}}  %
\newcommand{\nSSzamsDist}{\gen{6}}  %
\newcommand{\nSSzamsGap}{\gen{4.0}}  %
\newcommand{\nDistFitLowSnrMed}{\gen{+27.5\%}}  %
\newcommand{\nDistFitMidSnrMed}{\gen{+7.2\%}}  %
\newcommand{\nDistHRlowSnrMed}{\gen{+9.3\%}}  %
\newcommand{\nDistHRlowSnrScat}{\gen{14\%}}  %
\newcommand{\nDistHRmed}{\gen{+1.5\%}}  %
\newcommand{\nDistHRmidSnrMed}{\gen{+1.0\%}}  %
\newcommand{\nDistHRn}{\gen{46,787}}  %
\newcommand{\nDistHRncl}{\gen{4,587}}  %
\newcommand{\nDistHRscat}{\gen{6\%}}  %
\newcommand{\nEBVagree}{\gen{0.015\,mag}}  %
\newcommand{\nEBVscat}{\gen{0.03--0.07\,mag}}  %
\newcommand{\nFfaceALSOneCat}{\gen{14\%}}  %
\newcommand{\nFfaceALSOneQ}{\gen{18\%}}  %
\newcommand{\nFfaceQNotFit}{\gen{29\%}}  %
\newcommand{\nFitKeepHighE}{\gen{94\%}}  %
\newcommand{\nFracCatHot}{\gen{5.7\%}}  %
\newcommand{\nFracCatHotHighE}{\gen{87\%}}  %
\newcommand{\nGcovDiag}{\gen{0.57}}  %
\newcommand{\nGcovFloor}{\gen{0.49}}  %
\newcommand{\nGcovN}{\gen{142,498}}  %
\newcommand{\nGlueChange}{\gen{$+0.4\%$}}  %
\newcommand{\nGlueDecRise}{\gen{$1.21\pm0.09$}}  %
\newcommand{\nGlueLnScat}{\gen{0.20--0.27}}  %
\newcommand{\nGlueNcl}{\gen{4,030}}  %
\newcommand{\nGlueNrix}{\gen{40,484}}  %
\newcommand{\nGlueNsight}{\gen{52,169}}  %
\newcommand{\nGlueRawB}{\gen{$-9$ to $-12\%$}}  %
\newcommand{\nGlueRawD}{\gen{$+16\%$}}  %
\newcommand{\nGlueRefDiff}{\gen{3--6\%}}  %
\newcommand{\nGlueScatClB}{\gen{5--10\%}}  %
\newcommand{\nGlueScatClD}{\gen{10--16\%}}  %
\newcommand{\nGlueScatStB}{\gen{14--17\%}}  %
\newcommand{\nGlueScatStD}{\gen{17--20\%}}  %
\newcommand{\nGlueSeam}{\gen{1\%}}  %
\newcommand{\nHotCVAfter}{\gen{$-0.01$ to $-0.05$\,dex}}  %
\newcommand{\nHotCVBefore}{\gen{$-0.10$ to $-0.19$\,dex}}  %
\newcommand{\nHotMisfitLate}{\gen{96\%}}  %
\newcommand{\nHotPassReclass}{\gen{0.7\%}}  %
\newcommand{\nIslandHighb}{\gen{37\%}}  %
\newcommand{\nIslandHighbAll}{\gen{4\%}}  %
\newcommand{\nIslandWeak}{\gen{95\%}}  %
\newcommand{\nLRVslope}{\gen{$-0.44$ to $-0.64$}}  %
\newcommand{\nLdiffHigh}{\gen{$-0.02$ to $-0.03$\,dex}}  %
\newcommand{\nLdiffI}{\gen{$-0.06$ to $-0.10$\,dex}}  %
\newcommand{\nLdiffLow}{\gen{$-0.06$ to $-0.07$\,dex}}  %
\newcommand{\nLossEligPre}{\gen{2\%}}  %
\newcommand{\nLossEligRed}{\gen{8\%}}  %
\newcommand{\nLscatLow}{\gen{0.20--0.26\,dex}}  %
\newcommand{\nMSwidthBin}{\gen{19\%}}  %
\newcommand{\nMSwidthCool}{\gen{32\%}}  %
\newcommand{\nMSwidthErr}{\gen{16\%}}  %
\newcommand{\nMSwidthFarA}{\gen{65\%}}  %
\newcommand{\nMSwidthFarN}{\gen{5,114}}  %
\newcommand{\nMSwidthFarSg}{\gen{92\%}}  %
\newcommand{\nMSwidthLowg}{\gen{73\%}}  %
\newcommand{\nMainFaintFrac}{\gen{28\%}}  %
\newcommand{\nMapCorrQuarter}{\gen{20\%}}  %
\newcommand{\nMapKeepHighE}{\gen{79\%}}  %
\newcommand{\nMapPurR}{\gen{72\%}}  %
\newcommand{\nMassEightNR}{\gen{5,971}}  %
\newcommand{\nMassEightOff}{\gen{0.07\,dex}}  %
\newcommand{\nMassEightOffHighAV}{\gen{0.09\,dex}}  %
\newcommand{\nMassEightOffLowAV}{\gen{0.05\,dex}}  %
\newcommand{\nMassEightScaleHigh}{\gen{0.02\,dex}}  %
\newcommand{\nMassEightScaleLow}{\gen{0.04\,dex}}  %
\newcommand{\nMassEightScaleN}{\gen{83}}  %
\newcommand{\nMassEightStay}{\gen{62\%}}  %
\newcommand{\nMethodPhot}{\gen{$>0.999$}}  %
\newcommand{\nMisLC}{\gen{7.7\%}}  %
\newcommand{\nMisRLall}{\gen{8.7\%}}  %
\newcommand{\nMisUpperL}{\gen{11.6\%}}  %
\newcommand{\nMisUpperR}{\gen{14.3\%}}  %
\newcommand{\nNALSm}{\gen{14,273}}  %
\newcommand{\nNIsland}{\gen{10,446}}  %
\newcommand{\nNLI}{\gen{181}}  %
\newcommand{\nNOB}{\gen{1,035,489}}  %
\newcommand{\nNOBsfd}{\gen{101,091}}  %
\newcommand{\nNRVrix}{\gen{17,607}}  %
\newcommand{\nNSBtwoLate}{\gen{898}}  %
\newcommand{\nNSBtwoOB}{\gen{44}}  %
\newcommand{\nNSGhot}{\gen{252}}  %
\newcommand{\nNbaseMisfit}{\gen{9,706}}  %
\newcommand{\nNbinCand}{\gen{7,900}}  %
\newcommand{\nNbinTier}{\gen{40,988}}  %
\newcommand{\nNbothRLall}{\gen{2,159}}  %
\newcommand{\nNcatHot}{\gen{59,452}}  %
\newcommand{\nNcompQelig}{\gen{22,702}}  %
\newcommand{\nNcompRelig}{\gen{57,118}}  %
\newcommand{\nNcoolRefit}{\gen{381}}  %
\newcommand{\nNcubeCat}{\gen{72}}  %
\newcommand{\nNcubeQ}{\gen{164}}  %
\newcommand{\nNcubeQnoXP}{\gen{59}}  %
\newcommand{\nNfaceMassALSFour}{\gen{12,618}}  %
\newcommand{\nNfaceMassALSOne}{\gen{1,576}}  %
\newcommand{\nNfaceMassFour}{\gen{18,243}}  %
\newcommand{\nNfaceMassHWRFour}{\gen{3,963}}  %
\newcommand{\nNfaceMassOne}{\gen{270}}  %
\newcommand{\nNfaceMassQOne}{\gen{448}}  %
\newcommand{\nNfit}{\gen{6,791,798}}  %
\newcommand{\nNfitCool}{\gen{2,159,903}}  %
\newcommand{\nNfitPone}{\gen{403,043}}  %
\newcommand{\nNflowCut}{\gen{1,159,706}}  %
\newcommand{\nNflowMap}{\gen{1,149,857}}  %
\newcommand{\nNflowMisfit}{\gen{1,081,049}}  %
\newcommand{\nNhotMisfit}{\gen{59,102}}  %
\newcommand{\nNhotgate}{\gen{134,000}}  %
\newcommand{\nNmapHalfkpcALS}{\gen{524}}  %
\newcommand{\nNmapHalfkpcQ}{\gen{5,861}}  %
\newcommand{\nNmapHalfkpcR}{\gen{58}}  %
\newcommand{\nNmapOriALS}{\gen{51}}  %
\newcommand{\nNmapOriCat}{\gen{714}}  %
\newcommand{\nNmapOriQ}{\gen{414}}  %
\newcommand{\nNmassEightHot}{\gen{31,943}}  %
\newcommand{\nNmatchL}{\gen{75,243}}  %
\newcommand{\nNmatchR}{\gen{84,234}}  %
\newcommand{\nNoSearchChange}{\gen{$\times1.7$}}  %
\newcommand{\nNsynBin}{\gen{100,000}}  %
\newcommand{\nNthreeWay}{\gen{1,790}}  %
\newcommand{\nNtmplhotDG}{\gen{58}}  %
\newcommand{\nNtmplhotSG}{\gen{66}}  %
\newcommand{\nNvalI}{\gen{834}}  %
\newcommand{\nNvalL}{\gen{24,491}}  %
\newcommand{\nNvalR}{\gen{51,080}}  %
\newcommand{\nOlabelIacKept}{\gen{227}}  %
\newcommand{\nOlabelIacN}{\gen{231}}  %
\newcommand{\nOlabelPur}{\gen{79\%}}  %
\newcommand{\nPOfalseTR}{\gen{28\,kK}}  %
\newcommand{\nPOpurRscale}{\gen{80\%}}  %
\newcommand{\nPOrecI}{\gen{76\%}}  %
\newcommand{\nPOrecR}{\gen{29\%}}  %
\newcommand{\nPhotMidL}{\gen{82\%}}  %
\newcommand{\nPhotMidR}{\gen{83\%}}  %
\newcommand{\nPhotTopL}{\gen{96\%}}  %
\newcommand{\nPhotTopR}{\gen{97\%}}  %
\newcommand{\nPurEhigh}{\gen{77\%}}  %
\newcommand{\nPurElow}{\gen{94\%}}  %
\newcommand{\nPurGbright}{\gen{90--95\%}}  %
\newcommand{\nPurGfaint}{\gen{79\%}}  %
\newcommand{\nPurL}{\gen{81\%}}  %
\newcommand{\nPurLC}{\gen{95.6\%}}  %
\newcommand{\nPurR}{\gen{87\%}}  %
\newcommand{\nQlossAll}{\gen{24,514}}  %
\newcommand{\nQlossNoId}{\gen{73}}  %
\newcommand{\nQlossNoXP}{\gen{1,663}}  %
\newcommand{\nQlossNoXPfrac}{\gen{6.8\%}}  %
\newcommand{\nQnoXPmedG}{\gen{9.1}}  %
\newcommand{\nRVHighComp}{\gen{93--97\%}}  %
\newcommand{\nRVLowComp}{\gen{86\%}}  %
\newcommand{\nRVerrRatio}{\gen{2--3}}  %
\newcommand{\nRVfloor}{\gen{0.15}}  %
\newcommand{\nRVfreeChange}{\gen{$+2\%$}}  %
\newcommand{\nRVgofLoss}{\gen{13\%}}  %
\newcommand{\nRVgofLossThree}{\gen{$<1$\%}}  %
\newcommand{\nRVprior}{\gen{0.3}}  %
\newcommand{\nRVrRix}{\gen{0.72}}  %
\newcommand{\nRunHoursBin}{\gen{20}}  %
\newcommand{\nRunHoursSS}{\gen{7}}  %
\newcommand{\nRuweDropCstar}{\gen{81\%}}  %
\newcommand{\nRuweDropN}{\gen{45,179}}  %
\newcommand{\nSFRcubeALSRatio}{\gen{4.4}}  %
\newcommand{\nSFRcubeCat}{\gen{410}}  %
\newcommand{\nSFRcubeCatRatio}{\gen{0.49}}  %
\newcommand{\nSFRcubeCatXP}{\gen{740}}  %
\newcommand{\nSGflagged}{\gen{86\%}}  %
\newcommand{\nSGhot}{\gen{$-0.01\%$}}  %
\newcommand{\nSGscat}{\gen{5\%}}  %
\newcommand{\nSeamResHigh}{\gen{24--32\%}}  %
\newcommand{\nSeamResLow}{\gen{5--8\%}}  %
\newcommand{\nStartsChange}{\gen{2.5\% of stars}}  %
\newcommand{\nTRVslope}{\gen{$-0.073$ to $-0.085$}}  %
\newcommand{\nTeffAgreeK}{\gen{0.50}}  %
\newcommand{\nTeffEdriftL}{\gen{0.1\,kK}}  %
\newcommand{\nTeffEdriftR}{\gen{0.4\,kK}}  %
\newcommand{\nTeffHighEK}{\gen{+0.7\,kK}}  %
\newcommand{\nTeffHotIPct}{\gen{$-1\%$}}  %
\newcommand{\nTeffHotRbyOurPct}{\gen{$+21\%$}}  %
\newcommand{\nTeffHotRbyRPct}{\gen{$-7\%$}}  %
\newcommand{\nTeffHotRmidPct}{\gen{$+6\%$}}  %
\newcommand{\nTeffHotRscatHigh}{\gen{25\%}}  %
\newcommand{\nTeffHotRscatLow}{\gen{19\%}}  %
\newcommand{\nTeffScatKlow}{\gen{0.8\,kK}}  %
\newcommand{\nTmplColMax}{\gen{\ensuremath{+0.74}}}  %
\newcommand{\nTmplColMin}{\gen{\ensuremath{-0.50}}}  %
\newcommand{\nTmplHotTmax}{\gen{45}}  %
\newcommand{\nTmplHotTmin}{\gen{12}}  %
\newcommand{\nWarmFracL}{\gen{96\%}}  %
\newcommand{\nWarmFracR}{\gen{96\%}}  %
\newcommand{\neCCSNcubeCatXP}{\gen{0.7}}  %
\newcommand{\neSFRcubeCat}{\gen{50}}  %
\newcommand{\neSFRcubeCatXP}{\gen{60}}  %
\newcommand{\nfGrey}{\gen{0.42}}  %
\newcommand{\nfracAgeNone}{\gen{5\%}}  %
\newcommand{\nfracAgeUpper}{\gen{48\%}}  %
\newcommand{\nfracBeyondTwo}{\gen{80\%}}  %
\newcommand{\nfracCstarFail}{\gen{7\%}}  %
\newcommand{\nfracEunval}{\gen{2.8\%}}  %
\newcommand{\nfracPoor}{\gen{0.5\%}}  %
\newcommand{\nfracTcool}{\gen{59\%}}  %
\newcommand{\nkLRV}{\gen{0.24}}  %
\newcommand{\nmedAV}{\gen{2.3}}  %
\newcommand{\nmedD}{\gen{3.3}}  %
\newcommand{\nmedMassErr}{\gen{12\%}}  %
\newcommand{\nmedMassErrEight}{\gen{21\%}}  %
\newcommand{\nmedeLogL}{\gen{0.16}}  %
\newcommand{\nmedsigLRV}{\gen{0.025}}  %
\newcommand{\nmedsigLRVhigh}{\gen{0.055}}  %
\newcommand{\nratioR}{\gen{$\sim$16}}  %

%% file: v2/p1_numbers_v2.tex
\newcommand{\nAgreeVtRLBand}{\gen{77.8\%}}  %
\newcommand{\nAgreeVtRLTwelve}{\gen{99.6\%}}  %
\newcommand{\nPurVtLTwelve}{\gen{96\%}}  %
\newcommand{\nPurVtRTwelve}{\gen{95\%}}  %
\newcommand{\nFracGfaint}{\gen{28\%}}  %
\newcommand{\nPurLGfaint}{\gen{67\%}}  %
\newcommand{\nCarFarWeak}{\gen{56\%}}  %
\newcommand{\nGoldOB}{\gen{657,856}}  %
\newcommand{\nGoldOBround}{\gen{$\sim$660,000}}  %
\newcommand{\nGoldOBA}{\gen{3,023,388}}  %
\newcommand{\nDistHRuniq}{\gen{46,772}}  %
\newcommand{\nDistHRdup}{\gen{15}}  %
\newcommand{\nNoMapStars}{\gen{151}}  %

\newcommand{\nBinLqSeven}{\gen{0.16\,dex}}  %
\newcommand{\nBinMassTwin}{\gen{13\%}}  %
\newcommand{\nBinMassTwinO}{\gen{24\%}}  %
\newcommand{\nMassBeyondTracks}{\gen{0.6\%}}  %
\newcommand{\nBinTstar}{\gen{7--12}}  %
\newcommand{\nBinTierFrac}{\gen{7.9\%}}  %
\newcommand{\nCarFarDlo}{\gen{5}}  %
\newcommand{\nCarFarDhi}{\gen{9}}  %
\newcommand{\nCarFarAV}{\gen{5}}  %
\newcommand{\nCarFarRatio}{\gen{3}}  %

%% file: v2/abstract.tex
OB stars live fast and furiously, shape galaxy evolution, trace star formation, and usually experience binary interaction. We present \cat, a catalog of OB-type stars in the Galactic Disk, built from Gaia DR3 XP spectrophotometry, parallaxes and 3D dust maps. We derive extinction, intrinsic brightness, color and distance, with data-driven templates. We calibrate and validate $T_{\rm eff}$ empirically with SDSS-V, LAMOST and IACOB. We also estimate mass, age, and luminosity from single-star isochrones, but we flag binary star candidates, although OB binaries are difficult to detect with XP. Relative to SDSS-V, we are \nPurVtRTwelve\ pure and \nCompReligMidHot\ complete above 12\,kK, with disagreement concentrated at the definitional 10\,kK boundary. Our catalog contains \NOB\ OB-type stars, \nratioR$\times$ bigger than the largest spectroscopic sample of Galactic OB stars to date, reaches $G=17.65$ and inherits the Gaia selection function. We provide highlights for the wide range of science our catalog will enable, from massive star evolution, to disk flaring, to star formation and supernova rates, to nearby OB associations. Binary-stripped helium stars more massive than \nSSmassCut\,$M_\odot$ should be bright enough to enter the catalog, so \cat\ is the parent sample for a future search for Galactic stripped stars. Parameters for all \Nfit\ fitted stars are publicly available (\xpobdoi; code: \xpobgit), and we will apply our method to Gaia DR4.

%% file: v2/intro.tex
\section{Introduction}\label{sec:intro}

OB stars are powerful: they unleash ionizing radiation, and distribute energy and heavy elements through winds and supernovae \citep{Woosley2002, Smith2014, EldridgeStanway2022}. OB stars are in binaries: most massive stars interact with a companion \citep{Sana2012, MoeDiStefano2017, MarchantBodensteiner2024}. OB stars are useful: they trace star formation and spiral arms \citep{KennicuttEvans2012, Zari2021, Poggio2021, Xu2021}, and are visible through more dust, at greater distances, than almost any other stellar population. As a result, studies of Galactic structure, star formation, core-collapse supernovae and binary evolution would all benefit from a \emph{very large} census of Galactic OB stars with a \emph{known selection function, purity and completeness}. Throughout, we define OB-type stars as stars hotter than $T_{\rm eff}=10$\,kK, the B/A spectral type boundary.

Constructing such catalogs has been historically challenging, largely because of dust. OB stars are concentrated in the Galactic Disk, at high extinctions, such that hot, heavily reddened stars can masquerade as cooler stars. Still, nearby, Gaia photometry works: \citet[Q25]{Quintana2025} and \citet[Q26]{Quintana2026} built photometric samples of OB-type stars within 1 and 2\,kpc that were $>$95\% complete. \citetalias{Quintana2025} contains  $\sim$24,000\ stars within 1\,kpc. Farther out, however, dust is hard. \citet{Zari2021} selected candidate OBA stars from Gaia/2MASS photometry. Of those with good SDSS-V spectra, $\sim$50\% are cooler than 10\,kK \citep[HWR26]{Rix2026}. These are not contaminants of an OBA sample, but they are not OB-type either, and photometry alone cannot distinguish A stars from OB stars, due to dust. Gaia DR3 astrophysical parameters also yield large hot-star samples: $\sim$580,000 OB stars that trace spiral structure \citep{GaiaDrimmel2023}, and a golden sample of $\sim$3 million young OBA stars, \nGoldOBround\ hotter than 10\,kK \citep{GaiaCreevey2023}. Spectroscopy can conclusively determine whether a star is OB-type, but telescope time is scarce. High-resolution ($\mathcal{R}\gtrsim40{,}000$) surveys of OB stars contain $\sim$10$^3$ stars \citep{SimonDiaz2017, Holgado2020, deBurgos2024}, and low-resolution ($\mathcal{R}\sim2000$) surveys contain $\sim$10$^4$ stars \citep{Xiang2022, Rix2026}.

Two data sets now let us tackle dust, at an unprecedented scale. First, Gaia DR3 released BP/RP (XP) spectrophotometry for 220 million sources \citep{Carrasco2021, DeAngeli2023, Montegriffo2023}. XP ‘spectra’ are flux-calibrated, with an \emph{extremely low} resolution of $\mathcal{R}\approx20-100$, from near-ultraviolet to near-infrared. Second, 3D dust maps now dig deep into the Disk \citep{Green2019, Edenhofer2024, Zucker2025}. We emphasize that XP alone cannot fully break temperature/dust degeneracy, and 3D dust maps have large errors behind dense clouds. However, combined, they complement each other: dust maps predict extinction, the well-calibrated continuum of XP can refine/correct that prediction, and parallax anchors the star's brightness. Previous works have built data-driven XP models \citep{Andrae2023, Zhang2023}, and some include hot stars: SHBoost \citep{Khalatyan2024}, and Gaia Net \citep{Huson2025}.

Recently, \citetalias{Rix2026} jointly fit SDSS-V BOSS spectra \citep{Kollmeier2017, Kollmeier2025} and XP of $\sim$65,000 stars with $T_{\rm eff}$$>$10\,kK, which is the largest spectroscopic sample of Galactic OB stars to date. It measures what XP alone cannot: surface gravities, rotation, and $T_{\rm eff}$ from spectral lines, but inherits limitations of fiber spectroscopy: covering $\sim$40\% of its parent sample, in a pattern set by fiber assignment, reaching $G\approx16$. It also treated extinction as a free fit parameter. 

Here, we present a novel analysis that is complementary to \citetalias{Rix2026}. We utilize the entire Gaia DR3 XP catalog, without the requirement of additional low-resolution spectroscopy, while also providing a treatment of dust that incorporates priors from 3D dust maps. The resulting catalog: \cat, contains \NOB\ OB-type stars. Our method is `classical': a grid of templates, a Gaussian likelihood, and $\chi^2$ optimization. We do not use machine learning, and every template is data-driven. A star enters the catalog if it is intrinsically bluer than a 10\,kK star. Extinction, distance, intrinsic color and brightness do not rely on theoretical spectra, while $T_{\rm eff}$ is empirically calibrated with spectroscopy. We also provide luminosity, mass, and age estimates based on comparison to single-star isochrones. Additionally, we fit every star as a single and binary star, and identify binary star candidates.

Sections~\ref{sec:data} and~\ref{sec:model} describe data and methods. Section~\ref{sec:catalog} selects OB-type stars and presents the catalog, while Section~\ref{sec:validation} validates its parameters. Section~\ref{sec:selection-function} measures purity and completeness, and Section~\ref{sec:limitations} lists limitations. Section~\ref{sec:science} presents science snapshots. We summarize in Section~\ref{sec:summary}.

%% file: v2/data.tex
\section{Data}\label{sec:data}

\subsection{Initial Gaia DR3 query}\label{sec:query}

We use Gaia DR3 \citep{Gaia2023}. Following \citetalias{Quintana2025} and \citetalias{Rix2026}, we define OB-type as $T_{\rm eff}>10$\,kK. This consists predominantly of OB main sequence (MS) stars and blue supergiants, but can also include rarer classes of hot stars, which we address below (Section~\ref{sec:stripped}).

We design our initial Gaia query to select OB-type stars with (i) intrinsic Gaia colors bluer than a 10\,kK star, $(\BPRP)_0\approx0$ (Section~\ref{sec:cut}), and (ii) absolute magnitudes of luminous MS stars and supergiants, removing fainter hot stars such as white dwarfs and hot subdwarfs (Section~\ref{sec:stripped}). To favor completeness, we first select Gaia sources that could \emph{potentially} have $(\BPRP)_0<1$ and $M_{G,0}<2$, well beyond OB-type limits. $\BPRP$ is Gaia color, $M_G$ is absolute $G$-band magnitude, and 0 marks dereddened quantities. Extinction moves stars in the Gaia color--magnitude diagram (CMD) along a line of slope $R$. So, we test whether a star \emph{could} be in this box if dereddened by any color excess up to a maximum, $E_{\rm max}$. A star enters the query if:
\begin{align}
    M_G& < 2 + R\,E_{\rm max},
    \label{eq:mg-cut}\\
    \BPRP& < 1 + E_{\rm max},
    \label{eq:bprp-cut}\\
    M_G - R\,(\BPRP)& < 2 + 0.55\,R,
    \label{eq:blue-cut}
\end{align}
where $R=A_G/E(\BPRP),$ $A_G$ is Gaia $G$ band extinction, and $E(\BPRP)$ is the Gaia color excess.  Eq.~\ref{eq:mg-cut} removes stars that are too faint, and Eq.~\ref{eq:bprp-cut} stars that are too red, even when dereddened by $E_{\rm max}$. Eq.~\ref{eq:blue-cut} is independent of extinction: it removes stars that are too faint for their color, no matter their reddening, assuming no OB star is bluer than $(\BPRP)_0=-0.55$.\footnote{Bluer than the limit of the MIST [Fe/H]$=$0 zero-age main sequence, where the hottest stars ‘flatline’ to the same color.} In the query, we adopt $R=2.1$. For hot stars, $R\approx1.8$, but a larger $R$ loosens all three cuts, which favors completeness. We also add 0.3\,mag buffers to Eqs.~\ref{eq:mg-cut}--\ref{eq:blue-cut}. The query computes $M_G$ from Gaia parallaxes. In order for distant stars with uncertain parallaxes to not be lost, we use the $2\sigma$ lower bound: $\max(\varpi_{\rm Gaia}-2\sigma_{\rm Gaia},\,0.05\,{\rm mas})$, where $\varpi_{\rm Gaia}$ is the Gaia parallax, $\sigma_{\rm Gaia}$ is the Gaia parallax uncertainty, and 0.05\,mas corresponds to 20\,kpc.

$E_{\rm max}$ is the largest color excess a star could plausibly have, but a single large value would admit massive quantities of cool dwarfs and giants, whose photometry mimic reddened OB stars. Instead, we use the dust map of \citet[SFD]{Schlegel1998}, which gives the total reddening through the Galaxy along sightlines. In each $1.8\degree$ HEALPixel \citep{Gorski2005}, we take the largest SFD value, $E(B-V)_{\rm SFD}$, and set
\begin{equation}
    E_{\rm max}=\min\left[0.1+1.8\,E(B-V)_{\rm SFD},\;4\right],
    \label{eq:emax}
\end{equation}
where the factor of 1.8 converts color excesses. $E(\BPRP)\approx1.5\,E(B-V)_{\rm SFD}$ for hot stars, increased by 20\%, again for completeness. The 0.1\,mag floor protects sightlines with little dust. The cap, $E(\BPRP)=4$ or $A_V\approx10$\,mag, only matters for the inner Galactic plane, where SFD values are large and unreliable. Behind this much dust, only the most luminous OB stars remain brighter than the XP limit of $G=17.65$ \citep{DeAngeli2023}.

Finally, of the Gaia DR3 sources that could plausibly lie in the CMD box, we retain those with XP spectrophotometry. In total, we obtain \Nqueryall\ sources within 20\,kpc.

\subsection{Parallaxes and distances}\label{sec:astrometry}\label{sec:distances}

While our initial (very broad) Gaia DR3 query used Gaia parallaxes, we subsequently correct the parallax zero-points following \citet{MaizApellaniz2022} and \citet{Lindegren2021}. Gaia underestimates parallax uncertainties, so we define $\eplx^2=(c_G\,\sigma_{\rm Gaia})^2+\sigma_s^2$, where $\sigma_s=10.3\,\mu$as and $c_G$ is $G$-dependent \citep{MaizApellaniz2021,MaizApellaniz2022}. Hereafter, $\plx$ and $\eplx$ are corrected parallax and uncertainty. Stars with a renormalized unit weight error $\mathit{RUWE}>1.4$ have bad astrometric solutions, often binaries or blends, and \citet{MaizApellaniz2022} inflate their $\eplx$ by $\sim$1.5$\times$. Many bright OB stars have $\mathit{RUWE}>1.4$, so we select stars to fit with $\plxsnr>2$ computed without this extra factor. The fit itself uses the full $\eplx$, and the catalog then requires $\plxsnr>2$ with the factor included (Section~\ref{sec:sample}).

For every star, its distance posterior from $\plx$ and $\eplx$ is:
\begin{equation}
    p(r\,|\,\plx) \propto r^2 e^{-r/L}\,\mathcal{N}\!\left(\plx;\,1/r,\,\eplx^2\right),
\end{equation}
where $\mathcal{N}$ is Gaussian and $r^2e^{-r/L}$ is the exponentially decreasing space-density prior \citep{BailerJones2015}; $L=1.35$\,kpc \citep{Astraatmadja2016}. Distance $d$ is the posterior median, with 16th and 84th percentile uncertainties. The prior only matters for noisy parallaxes: changing $L$ by 50\% shifts $d\lesssim10\%$ at $\plx/\eplx\geq5$, but $\sim$1.5$\times$ at $\plx/\eplx=2$. 

\subsection{Gaia XP spectrophotometry}\label{sec:xp}

\begin{figure*}[p]
    \centering
    \includegraphics[width=\linewidth]{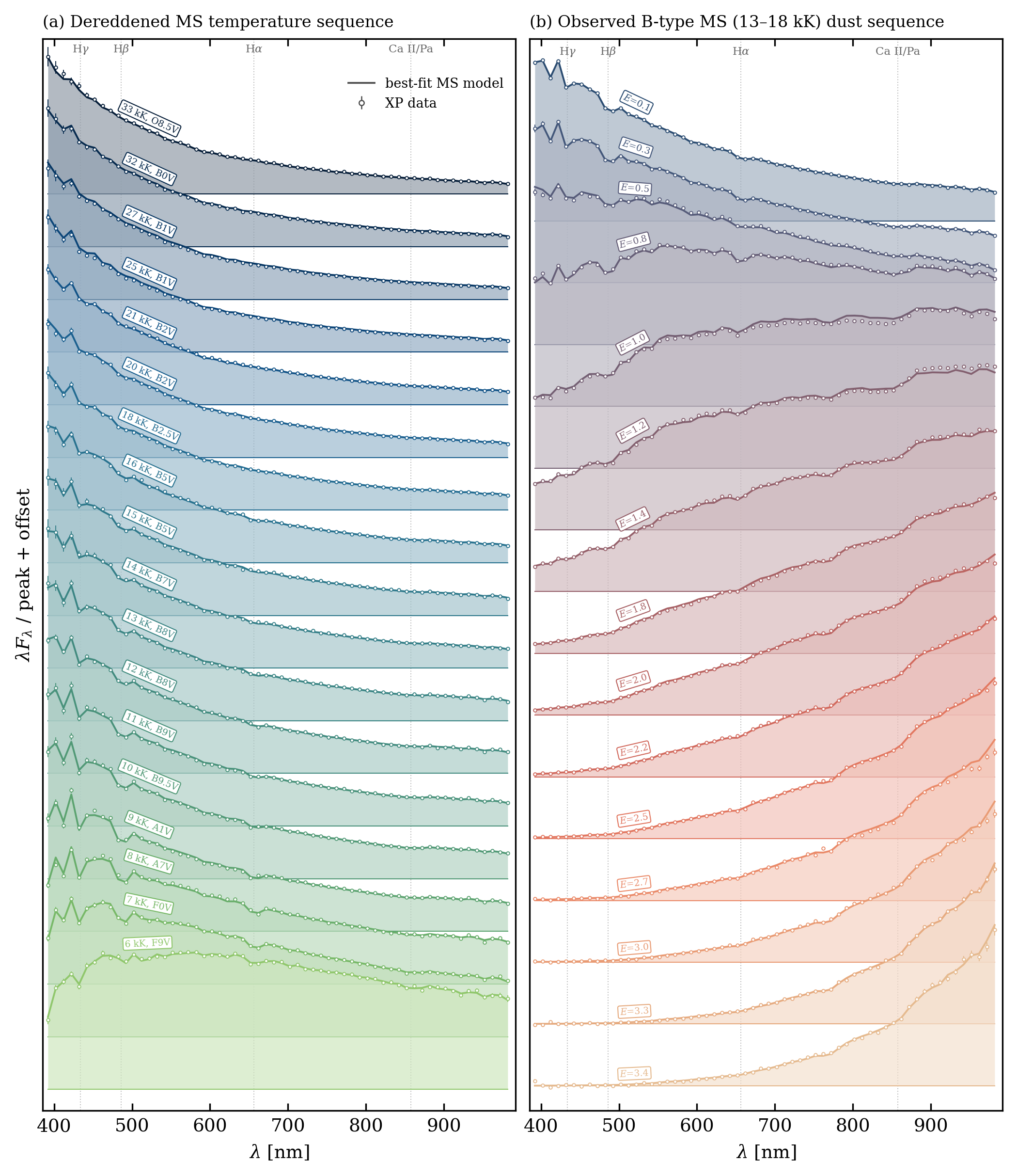}
    \caption{Joy plot of Gaia XP for MS stars, $\lambda F_\lambda$, and scaled to the best-fit model peak (solid line), and offset. Points with errors are XP data. (a) A dereddened MS $T_{\rm eff}$ sequence, labeled with best-fit $T_{\rm eff}$ and spectral type \citep{Pecaut2013}. (b) Observed dust sequence of B-type MS stars (13--18\,kK), labeled with best-fit $E$. Dotted lines mark H$\gamma$, H$\beta$, H$\alpha$, and Ca\,{\sc ii} triplet/Paschen lines.}
    \label{fig:tseq}
\end{figure*}

We use GaiaXPy \citep{DeAngeli2023, Montegriffo2023} to sample XP on 60 pixels from 392 to 982\,nm, in 10\,nm steps, and propagate coefficient covariances. We add fractional flux calibration floors \citep{Li2025}: 0.1\% correlated within BP/RP, 0.5\% across XP, and 0.5\% per pixel. To highlight the data quality that will be the basis of our fits, and how they are expected to vary with temperature and extinction for OB stars, in 
Figure~\ref{fig:tseq} we show XP of MS stars: (a) a temperature sequence from 6--33\,kK at low extinction, and (b) B-type MS stars behind increasing dust.

\subsection{Extinction prior from 3D dust maps}\label{sec:ext-maps}

As noted above, an important aspect of our fitting procedure is our use of extinction priors based on 3D dust maps. Throughout, we express extinction in dimensionless \citet[ZGR23]{Zhang2023} units: a source with extinction $E$ is dimmed by $A_\lambda=R(\lambda)\,E$ mag, where $R(\lambda)$ is the \citetalias{Zhang2023} extinction curve. Following \citet[E24]{Edenhofer2024}, we tie $E$ to 540\,nm: $A_V\equiv R(540\,{\rm nm})\,E=2.779\,E$.

We draw extinction priors from one dust map per star (Figure~\ref{fig:dust-maps} in Appendix~\ref{app:dust}): within 1.25\,kpc, we use \citetalias{Edenhofer2024}. Beyond, we use Bayestar19 \citep{Green2019}, or DECaPS \citep{Zucker2025}, built on the DECaPS2 survey \citep{Saydjari2023}. Where no 3D map exists, we use SFD. Maps are read with \texttt{dustmaps} \citep{Green2018}, and we convert to \citetalias{Zhang2023} units through $A_V$ \citep{Schlafly2011, Schafly16}.

Even after converting all maps to \citetalias{Zhang2023} units, the maps disagree. At the 1.25\,kpc \citetalias{Edenhofer2024} edge, on the same sightlines, Bayestar19 differs from \citetalias{Edenhofer2024} by \nGlueRawB, and DECaPS by \nGlueRawD. So, we rescale Bayestar19 and DECaPS to \citetalias{Edenhofer2024}, using regions of overlap. The rescaled, or ``glued'', prior is:
\begin{equation} 
    \mbox{\scriptsize$\displaystyle E_{\rm map} = s_{\rm m}(d)\left[1+\beta_{\rm m}(b_8-2\degree)\right]\left[1+(c_{\rm m}-1)f(d)\right]\frac{E_{\rm m}}{\left[1+(E_{\rm m}/E_{c,{\rm m}})^{n_{\rm m}}\right]^{1/n_{\rm m}}},$}
    \label{eq:glue}
\end{equation}
where $E_{\rm m}$ is the converted map, $s_{\rm m}(d)$ is a distance scale, $\beta_{\rm m}$ is a latitude term, $b_8=\min(|b|,8\degree)$ depends on latitude, and $E_{c,{\rm m}}$ and $n_{\rm m}$ set saturation at high extinction. A seam factor $c_{\rm m}$ removes \citetalias{Edenhofer2024} edge residuals.  Appendix~\ref{app:dust} derives the coefficients (Table~\ref{tab:glue}). Gluing changes our sample size by only \nGlueChange, because the fit refines the prior (Section~\ref{sec:fit-model}).

Our extinction prior is Gaussian with width $\sigma_E$, which combines the dust map uncertainty with a fraction of the dust map extinction value, set by $E_{\rm map}$ scatter of clusters and hot stars. SFD measures the dust along the entire sightline, so we widen its prior to $0.35E_{\rm map}$. We flag stars for which only SFD was available in the catalog (\texttt{sfd\_only}), but they are as pure and complete as stars with a 3D map (Section~\ref{sec:purity}).

\subsection{Preselection and fit sample}\label{sec:sample-fit}\label{sec:fitsample}\label{sec:requery}

\begin{figure*}[p]
    \centering
    \includegraphics[width=\linewidth]{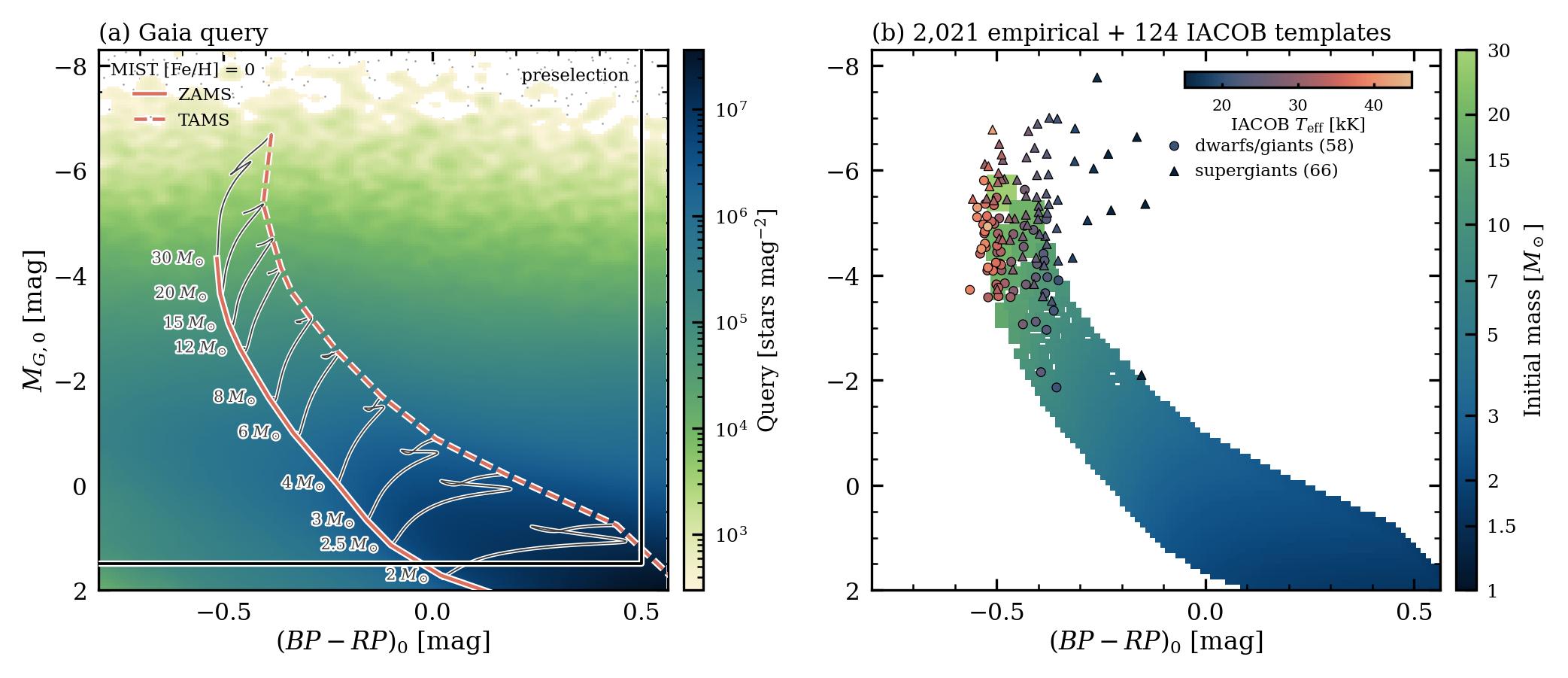}
    \caption{Dereddened Gaia CMDs. (a) Query sources, dereddened by the extinction prior and at the 84th percentile of the distance posterior. The box marks preselection cuts: $(\BPRP)_0<0.5$ and $M_{G,0}<1.5$ (Section~\ref{sec:fitsample}). Color scale is density of stars per mag$^2$. Gray points are individual stars. Orange lines show MIST [Fe/H] $=0$ ZAMS (solid) and TAMS (dashed). Thin dark lines are stellar evolution tracks, labeled by initial mass \citep{Dotter2016, Choi2016}. (b) Data-driven templates (Section~\ref{sec:ms-templates}): empirical templates, colored by initial mass. IACOB templates at their CMD labels are colored by spectroscopic $T_{\rm eff}$ (circles: dwarfs/giants, triangles: supergiants).}
    \label{fig:cmd-sample}\label{fig:templates}
\end{figure*}

Since our scientific goal is focused on OB stars, we do not fit all \Nqueryall\ sources. Instead, we preselect: we deredden each star with its extinction prior (Section~\ref{sec:ext-maps}), place it at the 84th percentile of its distance posterior, and keep stars with $(\BPRP)_0<0.5$ and $M_{G,0}<1.5$ (Figure~\ref{fig:cmd-sample}a). These limits are still well beyond our OB-type cut: $\cfit<\cOB$ (Section~\ref{sec:cut}). To deredden, we compute Gaia passband extinctions with a 20\,kK blackbody \citep[passbands from][]{Riello2021}. This is a reasonable approximation for OB stars, and overestimates the extinction of cool stars, so it is conservative. We also remove stars within $8\degree$ of the LMC and $3\degree$ of the SMC, because we are interested in Galactic OB stars, and the parallax prior does not reproduce the distances of stars in external galaxies.

These cuts assume the dust map and the parallax are optimal, which is generally not the case. A noisy parallax can place a distant star too close, making it too faint, and a map that underestimates extinction can make a hot star too red. So, we also keep stars that pass one of two tests:
\begin{enumerate}
    \item \textbf{Distance is farther than the prior.} At $d_{\rm far}=1/(\plx-2\eplx)$, up to 20\,kpc, $(\BPRP)_0<0.7$.
    \item \textbf{Extinction exceeds the dust map.} With $2\sigma_E$ more extinction than the prior, $(\BPRP)_0<0.5$.
\end{enumerate}
Test~1 matters for noisy parallaxes: \Nquerytwo\ sources with $\varpi_{\rm Gaia}\le0.15$\,mas, $\varpi_{\rm Gaia}/\sigma_{\rm Gaia}\le1.8$, or that pass Eqs.~\ref{eq:mg-cut}--\ref{eq:blue-cut} only for $\varpi_{\rm Gaia}-2\sigma_{\rm Gaia}$. Many are distant red giants, so we triage with Gaia DR3 astrophysical parameters \citep{Fouesneau2023}: a hot star should have a GSP-Phot $T_{\rm eff}$$>$6\,kK, no GSP-Phot temperature, or any ESP-HS solution. We then apply both tests, with $M_{G,0}<1.5$, and fit the \Nnewfit\ stars with $\plxsnr>2$, leaving the remaining \Nnewweak\ stars with $\plxsnr\leq2$ for future work.

For all other sources, we apply Test~2 with $M_{G,0}<0$, to limit the number of fits, motivated by our completeness check (Section~\ref{sec:completeness}): hot stars with good parallaxes are lost deep in the plane, where dust maps underestimate extinction. Of the stars that pass, we fit the \NfitPone\ whose XP we already extracted, leaving the rest for future work.

In total, the cuts and Test 1 keep \Nfitall\ stars. A preliminary fit finds \NfitCool\ of them redder than $\cfit=+0.45$ ($T_{\rm eff}$$\lesssim$7\,kK). They are not OB-type, so we discard them. Adding the \NfitPone\ stars from Test~2, we apply the full fit of Section~\ref{sec:model} to \Nfit\ stars (Table~\ref{tab:flow}).

\subsection{Reference samples}\label{sec:refs}

We use five external catalogs in this work:
\begin{itemize}
    \item \textbf{\citetalias{Rix2026} (SDSS-V).} BOSS and XP fit jointly with $\plx$, selected from photometric OBA candidates \citep{Zari2021}. We consider stars with BOSS signal-to-noise SNR$>$20, not flagged bad and not in the Magellanic Clouds: \nNmatchR\ are in our fit sample and pass our cuts (Section~\ref{sec:cut}). \citetalias{Rix2026} retain cool stars, so their sample directly measures our contamination. We use it to calibrate temperature (Section~\ref{sec:params}), to measure purity and completeness (Section~\ref{sec:selection-function}), and to validate extinctions, temperatures and luminosities (Section~\ref{sec:validation}).
    \item \textbf{LAMOST \citep{Xiang2022}.} $T_{\rm eff}$ from LAMOST DR6 spectra of hot stars, derived with HotPayne, with SNR\,$\geq50$. Of these, \nNmatchL\ are in our fit sample and pass our cuts. LAMOST covers 7--20\,kK well and avoids the inner Galactic plane. As with \citetalias{Rix2026}, we use it for temperature calibration, purity and completeness estimates, and for parameter validation.
    \item \textbf{IACOB.} $T_{\rm eff}$ from high-resolution spectra for 1,010 stars: O-type calibrators with luminosities and extinctions \citep{Holgado2025}, O stars \citep{Holgado2020}, and O9--B5 stars \citep{deBurgos2024,SimonDiaz2017}. IACOB covers 15--50\,kK, where color is less $T_{\rm eff}$ sensitive. So, IACOB stars supplement our templates (Sections~\ref{sec:ms-templates} and~\ref{sec:params}). We also use IACOB to validate hot-star temperatures and luminosities, and flag supergiants (Section~\ref{sec:validation}). 
    \item \textbf{\citetalias{Quintana2025}.} SED fits of OB-type stars within 1\,kpc, more than 95\% complete, which we use to measure our completeness (Section~\ref{sec:completeness}). We also compare massive stars, star formation rates and nearby OB associations with it (Section~\ref{sec:science}).
    \item \textbf{ALS III \citep{PantaleoniGonzalez2025}.} Galactic massive stars compiled from the literature, to test our massive star completeness (Section~\ref{sec:completeness}), and, similar to \citetalias{Quintana2025}, for science comparisons (Section~\ref{sec:science}).
\end{itemize}
Lastly, we use open cluster members from \citet{HuntReffert2023} to validate distances (Section~\ref{sec:val-dist}).

%% file: v2/model.tex
\section{Method}\label{sec:model}

\begin{figure*}[p]
    \centering
    \includegraphics[width=\linewidth]{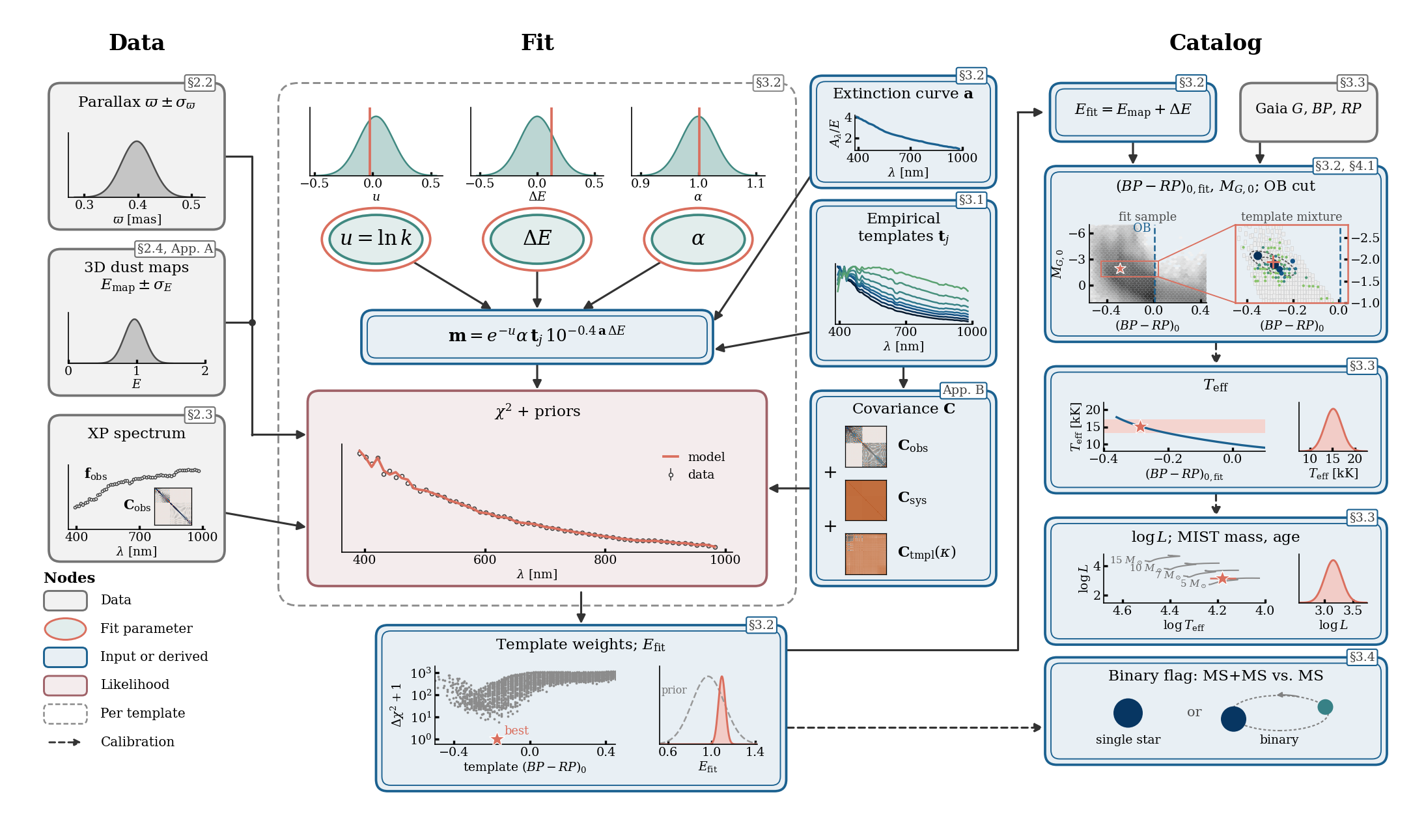}
    \caption{Directed method graph, for a B star in the catalog (Gaia DR3 251740063426841216) with $p_{\rm OB}$ \nMethodPhot\ (\eqref{eq:phot}). Data (left) and fit (center) give extinction, intrinsic color, brightness and distance. OB-type and stellar parameters (right) follow. Associated sections are listed.}
    \label{fig:method}
\end{figure*}

We use data-driven templates: \emph{no theoretical spectra enter the fit}. Dust maps and parallaxes set distance and extinction priors, which our fit then refines with XP. We summarize the overall process for going from a source's XP to inclusion in the OB catalog (Figure~\ref{fig:method}):
\begin{enumerate}
    \item \textbf{Templates.} We average XP of nearby, low-extinction MS stars in small dereddened CMD cells, yielding \Ntmpl\ data-driven templates.
    \item \textbf{Errors.} The likelihood covariance has three terms: (1) XP data covariance $\mathbf{C}_{\rm obs}$, (2) systematic covariance $\mathbf{C}_{\rm sys}$, and (3) template covariance $\mathbf{C}_{\rm tmpl}$ (Appendix~\ref{app:covariance}).
    \item \textbf{Search.} Since temperature and extinction can be degenerate, we first compare templates to data at trial extinctions.
    \item \textbf{Fit.} Initialized from the search, we fit extinction and brightness per template, with dust map and parallax priors, and weight extinctions by marginal likelihood.
    \item \textbf{Selection.} A star is selected as OB-type if its fitted, dereddened Gaia color is bluer than that of a 10\,kK star (Section~\ref{sec:sample}).
\end{enumerate}

For each star in the catalog, the fit derives extinction, which, with distance, gives intrinsic color and brightness. We also measure empirically calibrated $T_{\rm eff}$ values, while luminosity, mass and age follow from single-star MIST tracks (Section~\ref{sec:params}). Finally, we fit each star in the catalog as a single and binary star (Section~\ref{sec:binaries}).

\subsection{Data-driven templates}\label{sec:ms-templates}

Our templates are built from real stars, and therefore carry no model-atmosphere systematics and no seams between model grids. \citetalias{Rix2026}, for example, stitch grids at 8 and 15\,kK. However, our templates only exist where there are a sufficient number of observed stars to construct them.

\paragraph{Members.} To construct data-driven XP templates, we require a set of stars that overlap the OB MS, are likely single stars, high $\plxsnr$, and low reddening. Specifically, we select stars between the ZAMS and TAMS of MIST [Fe/H] $=0$ tracks from 1--30\,$M_\odot$ \citep{Dotter2016, Choi2016}, with $\mathit{RUWE}<1.4$, \texttt{non\_single\_star}$\,=0$, $\plxsnr>10,$ and $E_{\rm map}<0.65$.\footnote{$\plxsnr>5$ for $M_{G,0}<-3$, where luminous stars are distant and scarce.} We place members in the CMD with inverse-parallax distances and prior extinction.

\paragraph{Templates.} To construct templates, we take the mean XP of members in cells on the Gaia CMD. Specifically, we average within 0.012$\times$0.1\,mag $(\BPRP)_0,M_{G,0}$ cells. In general, cells with fewer than 25 members are merged with neighbors, but we require only 10 members at $(\BPRP)_0<-0.25,$ where there are few observed stars. We emphasize that because the \Ntmpl\ templates are data-driven, they are labeled by mean $(\BPRP)_0$ and $M_{G,0}$, spanning $(\BPRP)_0=\nTmplColMin$ to $\nTmplColMax$, not $T_{\rm eff}$ and $L$ (Figure~\ref{fig:templates}b). Most members are in the local Galactic Disk ($<$3\,kpc). We implement small empirical corrections to the \citetalias{Zhang2023} extinction curve from template member fit residuals, changing $R(\lambda)$ by $-0.2\%$ to $+1.5\%$. We derived this correction once, and the corrected curve is in the code release (\texttt{calibration/extinction\_curve\_r2.txt}). Members and templates are interdependent, so we iterate until converged, removing members whose $\chi^2$ are 3$\sigma$ outliers.

\paragraph{Hottest templates.} These templates do not model the full O-star parameter space, because many O-stars are distant and reddened, so few pass our member cuts. We therefore add \Ntmplhot\ templates built from IACOB stars \citep{SimonDiaz2017, Holgado2020, Holgado2025, deBurgos2024}: \nNtmplhotDG\ dwarfs and giants, and \nNtmplhotSG\ supergiants, from \nTmplHotTmin--\nTmplHotTmax\,kK. We use their observed XP, not their high-resolution spectra, for stars with $\mathit{RUWE}<1.4$, $\plxsnr\ge5$, without binaries and emission-line sources. We deredden each star with \citet{Holgado2025} extinction, or to the MIST color at its spectroscopic $T_{\rm eff}$ and $\log g$, and scale to 10\,pc. Each IACOB template is the mean of 3--5 stars, grouped in bins of spectroscopic $T_{\rm eff}$, $\sim$2\,kK wide, and within 1\,mag in $M_{G,0}$. So, the IACOB templates are sparser, and cover only luminous stars (Figure~\ref{fig:templates}b). Like the data-driven templates, each is labeled by the mean $(\BPRP)_0$ and $M_{G,0}$, but also carries mean spectroscopic $T_{\rm eff}$, which gives $T_{\rm label}$ (Section~\ref{sec:params}). We use them only for the bluest stars.

\subsection{Fitting XP spectrophotometry}\label{sec:fit-model}

Before fitting, we scale XP to 10\,pc with the inverse parallax, $\bm{f}_{10}=\bm{f}_{\rm obs}\,(100\,\text{mas}/\plx)^2$, and deredden with the prior extinction $E_{\rm map}$. Our model is then:
\begin{equation}
    \bm{m} = e^{-u}\,\alpha\,\bm{t}\;10^{-0.4\,\bm{a}\,\Delta E},
    \label{eq:model}
\end{equation}
with XP template $\bm{t}$, extinction curve $\bm{a}$, and three free parameters with Gaussian priors:
\begin{itemize}
    \item $u=\ln k$ adjusts the distance. If the true distance is $r$ rather than $1/\plx$, the model is too faint by a factor $k=(\plx\,r)^2$, which the factor $e^{-u}$ in Eq.~\ref{eq:model} absorbs. It is centered near zero, with width $\approx2\,\eplx/\plx$ for precise parallaxes. We treat $u$ as a nuisance parameter, which lets brightness change within $\eplx$.
    \item The amplitude $\alpha$, with a mean of 1 and width of 0.03, adjusts brightness within the discretization of the template grid. Its width is the flux spread within one 0.1\,mag cell.
    \item The extinction correction $\Delta E,$ with a mean of 0 and width $\sigma_E,$ refines the dust map prior. Fitted extinction is $E_{\rm fit}=E_{\rm map}+\Delta E$ (Section~\ref{sec:ext-maps}).
\end{itemize}
In practice, there are two free parameters, since XP constrains $e^{-u}\alpha$ and $\Delta E$. Together, template brightness and $u$ deal with distance/luminosity degeneracy. With our model defined, we will now elaborate on several aspects of our fit.

\paragraph{Template errors.} A template carries two errors: the mean template covariance, $\mathbf{M}_t$, and the spread of real stars around it, the intrinsic member scatter $\mathbf{S}_t$. The template covariance combines them:
\begin{equation}
    \mathbf{C}_{\rm tmpl}=\mathbf{D}\,(\kappa\,\mathbf{S}_t+\mathbf{M}_t)\,\mathbf{D},
    \label{eq:ctmpl}
\end{equation}
where $\mathbf{D}$ is the diagonal model flux. The scale $\kappa$ sets how much member scatter counts as template error. We calibrate $\kappa$, in seven bands of template color, so that the template members reach the median $\chi^2$ expected for a correct model, yielding $\kappa\leq\nCovKappaMax$. Appendix~\ref{app:covariance} shows covariance components across the CMD, and presents a ‘global’ XP covariance.

\paragraph{Extinction search.} A hot, high extinction star can resemble a cooler, low extinction star (Figure~\ref{fig:tseq}b). As a result, fits initialized at an incorrect $E$ can stay wrong. To mitigate this effect, we choose nine trial extinctions from 0.2 to 1.25 times $E_{\rm map}$, and compare templates to data. The fit initializes from the search best-fit, while retaining the extinction prior. \emph{This step is critical.} Without it, our OB count rises by \nNoSearchChange, mostly spurious cool stars. With a denser grid of 29 trial extinctions, $E_{\rm fit}$ moves by $>$5\% for only \nStartsChange.

\paragraph{Template weights.} We first perform a fast linearized fit. The 64 best templates, along with the extinction search templates, are refit non-linearly. We report their mean $E$, weighted by their marginal likelihood. When $\chi^2/\nu>1$, with $\nu$ degrees of freedom, we divide the spectral $\chi^2$ by $\chi^2/\nu$, up to a factor of three, before weighting: one number per star, set by best template ($\nu=58$). The marginal likelihoods keep their $\ln|\mathbf{C}_t|$ and prior terms, and the single-star and binary evidences of Section~\ref{sec:binary-model} are not tempered. Otherwise, a poor spectral fit can pick a template that is too bright or too faint for the parallax, most often for hot stars whose templates are sparse.

\paragraph{CMD location.} We determine the CMD location of a star with the XP fit. The color $\cfit$ is the observed Gaia color, dereddened by $E_{\rm fit}$, and $M_{G,0}$ uses median parallax posterior distance  (Section~\ref{sec:distances}). For the typical star, $\sim$10 templates share the weight, and their extinction spread gives $\cfit$ uncertainty. Each template fit is Gaussian, so the posterior projects into $\cfit, M_{G,0}$ as a Gaussian mixture, similar to \texttt{brutus} \citep[Figure~\ref{fig:method}:][]{brutus_zenodo, Speagle2025}.

\begin{figure*}[t!]
    \centering
    \includegraphics[width=\linewidth]{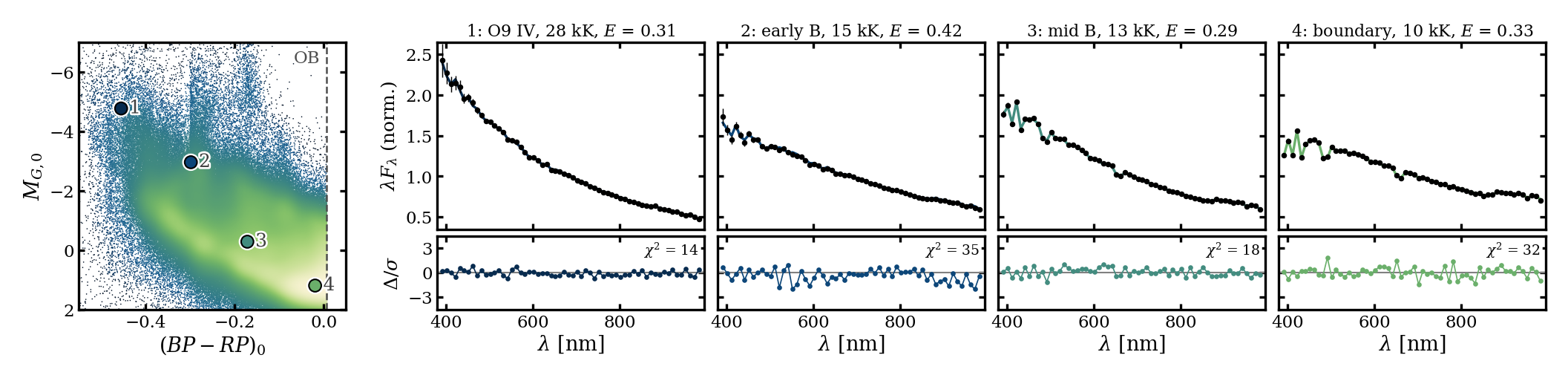}
    \caption{Representative fits across the CMD. Left: dereddened CMD of the OB-type sample, with example stars marked and the OB cut (dashed). Each point is a catalog star, colored by number density. Right, from hot to cool: observed XP (black), best single-star model (colored), and residuals, on one flux scale. Star 1 is an O9\,IV star with an IACOB spectrum (Section~\ref{sec:refs}). Titles specify fitted $T_{\rm eff}$ and $E$.}
    \label{fig:example-fits}
\end{figure*}

\paragraph{Goodness of fit.} For a correct model with correct errors, $\chi^2\approx\nu=60-2$, where $\nu$ is the degrees of freedom (60 pixels, and 2 effective free parameters). Even a correct template may not achieve this. For example, bright stars have $\chi^2>\nu$ due to small XP errors. So, we judge each fit against held-out template members, per CMD location. We group $\gtrsim$2000 members in bins of dereddened color and 1\,mag bins of $G$. A star's empirical $p$-value is the fraction of members in its bin with a larger $\chi^2$. A star is flagged if its fit is much worse than those of similar single stars, not because its $\chi^2$ is simply large. We flag fits with $p<10^{-3}$ and exclude them from the main catalog. \nfracPoor\ of OB candidates are poor fits. Figure~\ref{fig:example-fits} shows four representative fits across the CMD. For O and B stars alike, the models reproduce the spectra within error over the full XP wavelength range.

\subsection{Stellar parameters}\label{sec:params}

Our fit measures extinction $E_{\rm fit}$ directly. The dereddened color $\cfit$ and the absolute magnitude $M_{G,0}$ follow from Gaia photometry, distance, and Gaia passband extinctions computed from the best-fit template. Inferences of other stellar parameters require calibration. We describe this in detail below, but in brief: $T_{\rm eff}$ for most stars comes from a color relation calibration, while for the hottest stars $T_{\rm eff}$ uses IACOB templates. $T_{\rm eff}$ are then used to provide a probability that each star is OB-type. We also measure luminosities, masses and ages based on a comparison to MIST single star evolution isochrones.

\paragraph{Effective temperature.} Below 17.8\,kK ($\cfit\ge-0.36$), we derive $T_{\rm eff}$ from $\cfit$. In bins of $\cfit$ we take median $\log T_{\rm eff}$ of LAMOST and \citetalias{Rix2026}, average, and fit a fifth-order polynomial in $\cfit$. The relation is valid from $-0.36$ to $+0.40$, and places 10\,kK stars at $\cOB$ (Table~\ref{tab:teff}). We note that LAMOST and \citetalias{Rix2026} disagree by up to 0.04\,dex, which we adopt as systematic uncertainty. At 10--12\,kK, near the OB-type boundary, our $T_{\rm eff}$ agree with LAMOST and \citetalias{Rix2026}, with a scatter of \nTeffScatKlow, and scatter generally grows with $T_{\rm eff}$.

\begin{table}[t!]
    \centering
    \caption{Color--temperature relation.}
    \label{tab:teff}
    \begin{tabular}{cc|cc}
        \hline\hline
        $\cfit$ & $T_{\rm eff}$ (K) & $\cfit$ & $T_{\rm eff}$ (K) \\
        \hline
        $-0.36$ & 17,800 & $-0.03$ & 10,500 \\
        $-0.30$ & 15,500 & $0.00$ & 10,100 \\
        $-0.20$ & 13,200 & $+0.007$ & 10,000 \\
        $-0.09$ & 11,300 & $+0.10$ & 9,000 \\
        $-0.05$ & 10,700 & $+0.20$ & 8,300 \\
        & & $+0.40$ & 7,200 \\
        \hline
    \end{tabular}
    \tablecomments{Mean of LAMOST and \citetalias{Rix2026} temperature scales: $\log T_{\rm eff}=\sum_{k=0}^{5}a_k\,c^k$ with $c=\cfit$ \\ and {\scriptsize $(a_0,\dots,a_5)=(4.00391,\,-0.52893,\,0.32528,\,0.89616,\,0.90597,\,-6.60604)$}, \\ valid for $-0.36\le c\le+0.40$.}
\end{table}

\paragraph{Hot-star temperatures.} Above 17.8\,kK ($\cfit<-0.36$), XP observes the Rayleigh-Jeans tail, so color changes less with $T_{\rm eff}$. For \nNhotgate\ stars with $\cfit<-0.30$ we refit with the data-driven and IACOB templates together, including $T_{\rm label}$: the evidence-weighted mean $T_{\rm eff}$ over IACOB templates, labeled with their spectroscopic $T_{\rm eff}$. We test this on IACOB dwarfs and giants at 30--50\,kK, against their spectroscopic $T_{\rm eff}$. Without the IACOB templates, our $\log T_{\rm eff}$ is offset by \nHotCVBefore: too cool. With $T_{\rm label}$, the cross-validated offset shrinks to \nHotCVAfter\ (Section~\ref{sec:val-teff}). The IACOB dwarf templates begin at 20\,kK, so a refit 15--18\,kK MS star gets a $T_{\rm label}$ of 18--21\,kK, too hot, while its color still measures $T_{\rm eff}$. So, we combine color-based and IACOB-based $T_{\rm eff}$, with weighting:
\begin{equation}
    \log T_{\rm eff}=(1-w)\log T_{\rm color}+w\log T_{\rm label},\label{eq:join}
\end{equation}
where $T_{\rm color}$ is the color relation temperature (Table~\ref{tab:teff}), and the weight $w=0\to1$ linearly in $\log T_{\rm label}$ from 20 to 22\,kK. A star with $T_{\rm label}<20$\,kK keeps $T_{\rm color}$, if its first-pass $\cfit\ge-0.36$. Bluer stars, beyond the color relation adopt $T_{\rm label}$. Only stars with $\cfit<-0.30$ are refit. The supergiant templates extend down to $\sim$12\,kK, so a refitted B-type supergiant can be matched to a supergiant template. The second fit changes the OB classification of only \nHotPassReclass\ of stars. For \nNcoolRefit\ refitted stars, the final $T_{\rm eff}$ is below 10\,kK, although their color passes \eqref{eq:obcut}. Almost all of these stars have blended photometry at high extinction: they are not OB-type, so we remove them (\texttt{flag\_cool\_refit} in the full table). 

\paragraph{O-type.} We call a refit with $T_{\rm eff}\ge30$\,kK an O-type label. But, we must decide if the catalog quotes the refit $T_{\rm eff}$ for such a star, with the $L$, mass and age that follow. We either accept the label, or veto it and quote the parameters from $T_{\rm color}$ instead. Only accepted stars get a probability of being O-type, $p_{\rm O}$ (\eqref{eq:phot}). At high extinction, the refit can give a reddened B star an O-type label, because the best-fit traces $E$, not $T_{\rm eff}$. A 2\% per pixel regularizer added to the IACOB templates removes most of these false labels (Appendix~\ref{app:covariance}). We also veto an O-type label if the star lies below the MIST ZAMS, because a single O-type MS star should be on or above it. For the remainder, we keep the O-type label if $A_V\le2.5$\,mag, or $A_V\le5.5$\,mag and $M_{G,0}\le-4.25$, because extinction/temperature degeneracy is strongest at high extinction. We also veto labels for stars with SFD priors beyond 3\,kpc with $E_{\rm fit}\ge2E_{\rm map}$. SFD bounds the sightline extinction, so such fits are unphysical. Here, $E_{\rm map}$ is the saturated SFD prior (Appendix~\ref{app:dust}), which never exceeds the converted SFD column. A vetoed star stays in the catalog, but retains $T_{\rm color}$ ($w=0$), with implied $L$, mass and age, as described below. For stars that retain $T_{\rm color}$ but are bluer than $\cfit=-0.36$, we give lower limits for $T_{\rm eff}\ge17.8$\,kK, luminosity, and mass. Section~\ref{sec:val-teff} tests these vetoes.

\paragraph{Luminosity.} We compute $\log L=(4.74-M_{G,0}-BC_G)/2.5$, where 4.74 is the solar absolute bolometric magnitude \citep{Mamajek2015} and $BC_G$ is the MIST bolometric correction at $T_{\rm eff}$ and $\log g=4$ \citep{Choi2016}. We propagate $T_{\rm eff}$ uncertainty to $\log L$ through $BC_G$. 

\paragraph{Mass and age.} Even though it is a severe approximation, for convenience and ease of comparison to other catalogs, we quote estimates for the initial mass and age of stars in our sample using single-star evolution tracks. Like \citetalias{Rix2026}, we use solar-metallicity MIST models rotating at $v/v_{\rm crit}=0.4$ \citep{Dotter2016, Choi2016}. We derive initial masses and ages by linear interpolation of the tracks in $(\log T_{\rm eff},\log L)$, at our $T_{\rm eff}$ and $L$ from above. We do not use MIST synthetic colors.  For any one star the tracks are suspect \citep{deMink2014}, and an unresolved companion biases primary mass $\sim$\nBinMassTwin\ for a $q=1$ binary (Section~\ref{sec:binaries}). Ages are least certain for the hottest stars, whose $T_{\rm eff}$ and $L$ are least certain and where isochrones cluster near the ZAMS. We give 16th to 84th percentile ranges for both, by sampling $T_{\rm eff}$ and $L$ errors. The median mass uncertainty is \nmedMassErr, \nmedMassErrEight\ above 8\,$M_\odot$. A realization that falls below the ZAMS has no age, but is given the MIST ZAMS mass at its $T_{\rm eff}$. Tracks run from the ZAMS to just past the TAMS, for 1--300\,$M_\odot$. \nMassBeyondTracks\ of stars beyond the TAMS, mostly luminous supergiant candidates, are given masses extrapolated from the nearest track points. For \nfracAgeUpper\ of stars, we give only upper errors, and for another \nfracAgeNone, no age.

\paragraph{Uncertainties.} Our $T_{\rm eff}$ uncertainty is:
\begin{equation}
    \sigma_{\log T}^2=\left[(1-w)\,\frac{d\log T}{d\cfit}\,\sigma_{c}\right]^2+\left(w\,\sigma_{\rm label}\right)^2+\sigma_{\rm sys}^2,
    \label{eq:teff-err}
\end{equation}
where $w$ is the weight of Eq. \ref{eq:join}, $\sigma_c$ is $E_{\rm fit}$ uncertainty, multiplied by the star's $E(\BPRP)/E$, with 0.01\,mag added in quadrature, $\sigma_{\rm label}$ is the $T_{\rm label}$ spread in the second fit, and $\sigma_{\rm sys}$ is the scale systematic: 0.04\,dex for $T_{\rm color}$, increasing with $w$ up to 0.06\,dex for $T_{\rm label}$. We neglect the dependence of $w$ on $T_{\rm label}$ in \eqref{eq:teff-err}, which matters only for 20\,kK$\,<T_{\rm label}<22$\,kK. The $\log L$ uncertainty combines $d$, $E_{\rm fit}$ and $T_{\rm eff}$ uncertainties with the extinction curve term $\sigma_{\log L,R_V}$ (Section~\ref{sec:val-lum}), in quadrature. The median $\log L$ uncertainty is \nmedeLogL\,dex. For masses and ages, we $T_{\rm eff}$ and $L$ errors jointly. 

\paragraph{Probability of being OB-type.} Each star is given a probability of being OB- and O-type:
\begin{equation}
    p_X=\Phi\!\left(\frac{\log T_{\rm eff}-\log T_X}{\sigma_{\log T}}\right),\quad X\in\{{\rm OB},{\rm O}\},
    \label{eq:phot}
\end{equation}
with $T_{\rm OB}=10$\,kK and $T_{\rm O}=30$\,kK, where $\Phi$ is the standard normal cumulative distribution and $\sigma_{\log T}$ comes from \eqref{eq:teff-err}. $\sigma_{\log T}$ includes systematics, so $p_{\rm OB}$ is close to 0.5 near 10\,kK. $p_{\rm O}$ is empty for stars with a $T_{\rm eff}$ lower limit, and for vetoed O-type labels. We test our $p_{\rm OB}$ calibration in Section~\ref{sec:purity}.

\subsection{Unresolved binaries}\label{sec:binary-model}\label{sec:binaries}\label{sec:selection}

Most OB stars are in binaries that Gaia cannot resolve, which matters for our catalog because (i) light from a binary companion biases single-star parameters, and (ii) a binary companion may impact XP enough to be detected. We therefore fit every star as a single and binary star (Section~\ref{sec:binary-fit}). To test this, we build mock binary grids (Section~\ref{sec:mock-binaries}). With these mocks, we measure the luminosity bias of the single-star fit (Section~\ref{sec:binary-lum}), and which binaries XP can detect (Section~\ref{sec:binary-detection}). Finally, we define our binary flags (Section~\ref{sec:binary-flags}). We count binary candidates in Section~\ref{sec:hrd}, and test their completeness and purity in Section~\ref{sec:binary-cp}.

\subsubsection{Binary model}\label{sec:binary-fit}

Our binary model is identical to the single-star model (\eqref{eq:model}), but the binary is a sum of two templates, $\bm{t}_1$ and $\bm{t}_2$:
\begin{equation}
    \bm{m} = e^{-u}\,(\alpha_1\bm{t}_1+\alpha_2\bm{t}_2)\;10^{-0.4\,\bm{a}\,\Delta E},
    \label{eq:model-bin}
\end{equation}
where extinction and distance are shared by both binary components, but each star has its own amplitude, $\alpha_1$ or $\alpha_2$. The templates are scaled to 10\,pc, so each binary component should match $M_{G,0}$ of its template, and the binary must match the parallax. Any pair of templates is allowed, including twin templates, i.e. equal-mass ratio ($q=1$) binaries. We define the brighter star as the primary, and do not enforce coeval. We require the secondary to contribute $\ge$10\% of the XP flux, since a fainter secondary would barely change XP. The rest of the binary pipeline, including the extinction search and fit, mirrors that of single stars.

\paragraph{Evidence ratio.} To compare single and binary star models, we compute the evidence $\mathcal{Z}$ of each model: the likelihood integrated over extinction and brightness, and averaged over templates, i.e. a uniform prior on each template. The evidence ratio $\mathcal{Z}_{\rm MSMS}/\mathcal{Z}_{\rm MS}$ measures how probable a binary is, relative to a single star. We release its logarithm, $\log_{10}(\mathcal{Z}_{\rm MSMS}/\mathcal{Z}_{\rm MS})$ (\texttt{logZ\_ratio}), and the binary-model probability, $P_{\rm MSMS}=\mathcal{Z}_{\rm MSMS}/(\mathcal{Z}_{\rm MS}+\mathcal{Z}_{\rm MSMS})$. Two stars increases model complexity, relative to the single star fit, but $\mathcal{Z}$ naturally penalizes this complexity: $\sim$2 million binary templates, but only $\sim$2,000 single-star templates, means that averaging the likelihood over many more templates generally lowers $\mathcal{Z}_{\rm MSMS}$. So, the binary model is only favored if its better fit outweighs its extra freedom. Section~\ref{sec:binary-flags} turns the evidence ratio into binary flags.

\subsubsection{Mock binaries}\label{sec:mock-binaries}

We build two sets of mock binaries:

\paragraph{Data-driven binaries.} We split template members (Section~\ref{sec:ms-templates}) in two halves, build templates from one half, and fit the other half with them. These held-out members are presumably single stars. We create \nNsynBin\ mock binaries from them: we add the XP of a fainter template to a held-out member, at the same distance and extinction. The companion is 0--4\,mag fainter, drawn uniformly. The mass ratio $q$ follows from MIST masses of the two templates. We draw primaries evenly in color, so that the bluest stars are well sampled. Then, we fit the mock binaries as single and binary stars, to measure the luminosity bias (Section~\ref{sec:binary-lum}) and the completeness of our flags (Section~\ref{sec:binary-flags}).

\paragraph{Atmosphere models.} We build coeval binaries composed of a primary with mass $M_1$ and companion with mass $qM_1$, from ATLAS9 model atmospheres \citep{Castelli2003} on solar-metallicity MIST isochrones, for 2--15\,$M_\odot$ MS primaries. We add real XP noise of $G=9$--15 members, and fit them with ATLAS9 templates, which are perfect by construction. For each binary, we compute the expected $\Delta\chi^2$ between the best single-star and binary fits, to assess detectability (Section~\ref{sec:binary-detection}).

\subsubsection{Luminosity bias}\label{sec:binary-lum}

To measure luminosity bias, we fit the data-driven binaries as single stars. We find that the single-star fit absorbs the companion's light by shifting \nBinLshift\ brighter, at almost the same color: the fitted color changes by only $\sim$\nBinColShift. Binaries should therefore not change our OB-type classification much, but they do bias luminosity: a single-star fit overestimates $\log L$ by $\sim$\nBinLqSeven\ for $q=0.7$, and by $\log2\approx0.30$\,dex for $q=1$. For a twin binary, the primary mass is overestimated by \nBinMassTwin\ (\nBinMassTwinO\ above 30\,kK).

\subsubsection{Binary detectability}\label{sec:binary-detection}

Our fit is not equally sensitive to all binaries. To assess this, we fit the binaries constructed from atmosphere models, to perfect templates (Section~\ref{sec:mock-binaries}). Figure~\ref{fig:binary-physics}a shows why detection is hard. At low $q$, a cool companion makes the binary slightly redder. As $q$$\to$$1$, the binary returns to the color of the primary, similar to a brighter single star. In the Rayleigh--Jeans limit, $\partial\ln B_\lambda/\partial\ln T\to1$ at all wavelengths: a companion of similar $T_{\rm eff}$ adds light but no shape. For cooler MS stars, XP does reveal companions within 1\,kpc \citep{Li2025}. With perfect templates, a single star exceeds $\Delta\chi^2=10$ only 1\% of the time, and we deem a mock binary detectable above. For primaries hotter than \nBinPhysTcut, no synthetic binary reaches this threshold (Figure~\ref{fig:binary-physics}b). 

For binaries with late-B and A primaries, $\plxsnr$ helps (Figure~\ref{fig:binary-physics}b). A typical $q\ge0.7$ binary with a 2.5\,$M_\odot$ primary reaches $\Delta\chi^2=10$ at $\plxsnr\approx20$. A reddening error is more impactful than a companion (red arrow in Figure~\ref{fig:binary-physics}a). However, in practice, our templates set the threshold for binary detectability.

\subsubsection{Binary flags}\label{sec:binary-flags}

Our data-driven templates are imperfect. A single star whose XP differs slightly from its best-fit single-star template is often fit better by a binary, which has more freedom to absorb a model/data discrepancy. So, we calibrate the evidence ratio empirically, with held-out members (Section~\ref{sec:mock-binaries}), which we fit as single and binary stars. In $\cfit$ bins, we set a threshold on the evidence ratio that 1\% of held-out members exceed: 1\% of the time, a single star is classified as a binary. Some held-out members are themselves unresolved binaries, so this false-positive rate, and the 10\% rate below, are upper limits. A star passes this strict binary flag (\texttt{flag\_binary}) if its evidence ratio exceeds this threshold. 

\begin{figure}[t!]
    \centering
    \includegraphics[width=\linewidth]{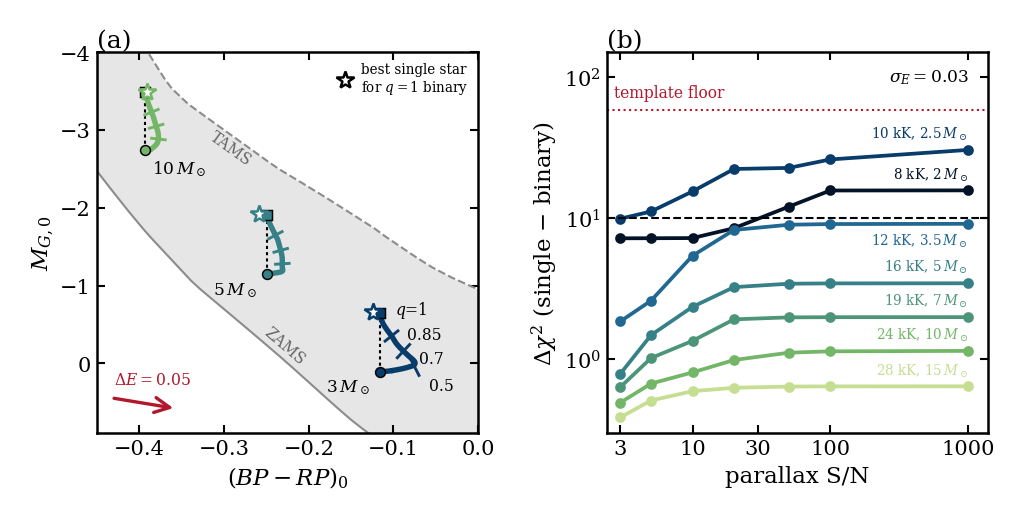}
    \caption{Simulated XP detectability of unresolved MS+MS binaries, with perfect templates and real noise of a $G\approx15$ star. (a) CMD of $M_1+qM_1$ binaries for 3, 5 and 10\,$M_\odot$ primaries halfway through the MS. Ticks are $q=0.5$, 0.7 and 0.85, squares are $q=1$. The dotted lines show 2$\times$ brightening. Gray: the single-star MS band (ZAMS to TAMS). Star symbols mark the best-fit single star to the $q=1$ binary. The red arrow is a $\Delta E=0.05$ reddening error. (b) Expected $\Delta\chi^2$ between single-star and binary fits, against parallax S/N, with $\sigma_E=0.03$. Lines are labeled by primary $T_{\rm eff}$ and mass. Dashed: $\Delta\chi^2=10$, the mock detection threshold. Dotted red: our empirical template floor ($\Delta\chi^2\approx\nBinNullChi$; Section~\ref{sec:binary-flags}).}
    \label{fig:binary-physics}
\end{figure}

This threshold is harsh, by construction: $\log_{10}(\mathcal{Z}_{\rm MSMS}/\mathcal{Z}_{\rm MS})\approx\nBinTstar$. For late-B and A stars, 1\% of the held-out members reach $\Delta\chi^2\approx\nBinNullChi$, far above $\Delta\chi^2=10$ of perfect templates (Figure~\ref{fig:binary-physics}b). So, for late-B and A stars ($\cfit\ge-0.1$), where binaries differ more from single stars, we add a looser flag (\texttt{cand\_binary}), with thresholds that 10\% of held-out members exceed: 10\% of the time, a single star would be classified as a binary. 

\nNbinCand\ catalog stars pass the strict flag, and \nNbinTier\ pass the loose flag. We discuss them in Section~\ref{sec:hrd}, and measure their completeness and purity in Section~\ref{sec:binary-cp}.

%% file: v2/sample.tex
\section{The \cat\ catalog}\label{sec:catalog-overview}\label{sec:results}\label{sec:catalog}\label{sec:sample}\label{sec:ob-flags}

\subsection{Final OB-type selection}\label{sec:cut}

\begin{figure*}
    \centering
    \includegraphics[width=\linewidth]{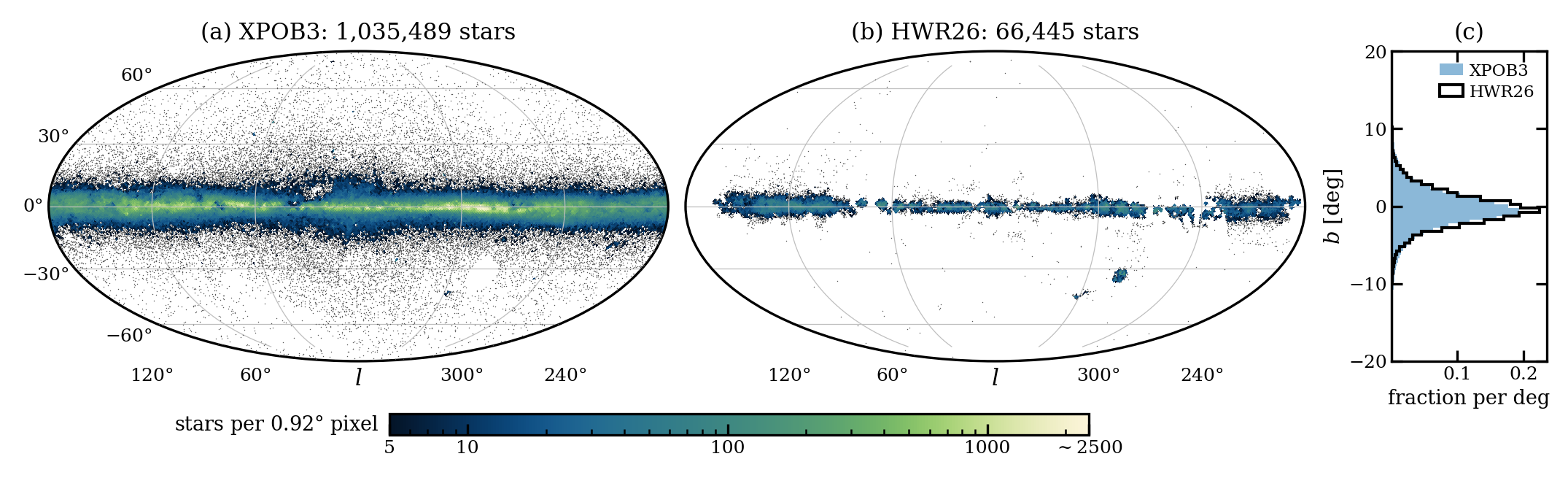}
    \caption{Galactic sky distribution: (a) \cat\ (this work) and (b) \citetalias{Rix2026}, and (c) their latitude distributions. Individual stars are gray points.}
    \label{fig:allsky}
\end{figure*}

A star is classified as OB-type if its Gaia color, dereddened with $E_{\rm fit}$, is bluer than a 10\,kK star:
\begin{equation}
    \cfit < \cOB,
    \label{eq:obcut}
\end{equation}
based on the color--temperature relation (Section~\ref{sec:params}, Table~\ref{tab:teff}). We select on color, a clean observable, to separate OB and A stars. The catalog is the subset of fitted stars that pass Eq. \ref{eq:obcut} and the cuts below, but every star is in the full table (Section~\ref{sec:catalog-columns}). A star in the OB-type catalog must have:
\begin{itemize}
    \item an acceptable fit, $p\ge10^{-3}$ (Section~\ref{sec:fit-model}),
    \item $E_{\rm fit}<2E_{\rm map}$, for stars with $E_{\rm map}>0.2$. Stars which rely on SFD are exempt within 5\,kpc. Their $E_{\rm map}$ prior is the SFD column, which we saturate at a level that rises with distance (Appendix~\ref{app:dust}), so it is not a measurement at the star's distance. Thus, a correct fit in a dense region can have much higher $E_{\rm fit}$. Beyond 5\,kpc, the rule applies for stars with an SFD prior. 
    \item a good fit at high extinction, where a reddened cool giant can mimic an OB star and pass the cuts above. For stars that were refit with the hot-star templates (Section~\ref{sec:params}), we require $\chi^2/\nu<3$ if $E_{\rm fit}\ge2$. This removes \nNhotMisfit\ stars, of which \nHotMisfitLate\ are late-type by their 2MASS colors. For stars that were not refit, we require $\chi^2/\nu<3$ if $E_{\rm fit}\ge2.5$. This removes \nNbaseMisfit\ stars, of which \nBaseMisfitLate\ are late-type. These stars are in the full table, with flags (\texttt{flag\_hot\_misfit} and \texttt{flag\_highE\_misfit}).
    \item $\plxsnr>2$. Stars with $\mathit{RUWE}>1.4$ have unreliable astrometry, and \citet{MaizApellaniz2022} inflate their $\eplx$ by $\sim$1.5$\times$. We omitted this factor earlier (Section~\ref{sec:astrometry}), but include it here. This removes \nRuweDropN\ stars. Together with the \nNcoolRefit\ refitted stars below 10\,kK (Section~\ref{sec:params}), this is the last step of Table~\ref{tab:flow}. Most of them are blends: \nRuweDropCstar\ fail $|C^\star|<3\sigma_{C^\star}$ \citep{Riello2021}, where $C^\star$ is the corrected BP/RP flux excess.
\end{itemize}
Table~\ref{tab:flow} lists the steps from our initial query to the OB-type catalog, with the number of sources per step. \cat\ contains \NOB\ OB-type stars, covering the whole sky but overwhelmingly tracing the Galactic Disk (Figure~\ref{fig:allsky}). Gaps that remain are dust: behind the densest clouds even OB stars fall below the faint XP limit, and clouds appear as underdensities.

\begin{table}[t!]
    \centering
    \caption{From the Gaia query to the catalog.}
    \label{tab:flow}
    \begin{tabular}{lr}
        \hline\hline
        Step & Stars \\
        \hline
        Gaia query (Section~\ref{sec:query}) & \Nqueryall \\
        Preselected (Section~\ref{sec:fitsample}) & \Nfitall \\
        \quad $\cfit>+0.45$ & $-$\NfitCool \\
        \quad {Underestimated extinction} & $+$\NfitPone \\
        Fitted (full table) & \Nfit \\
        Acceptable fit, $\cfit<\cOB$ & \nNflowCut \\
        $E_{\rm fit}<2E_{\rm map}$ (SFD: beyond 5\,kpc or misfit) & \nNflowMap \\
        High-extinction fits: $\chi^2/{\rm dof}<3$ & \nNflowMisfit \\
        OB-type catalog ($\plxsnr>2$; refit $T_{\rm eff}\ge10$\,kK) & \NOB \\
        \hline
    \end{tabular}
\end{table}

\subsection{Data products}\label{sec:catalog-columns}

We release two tables (Appendix~\ref{app:columns}): The catalog (\texttt{xpob3\_main.fits}) contains the \NOB\ OB-type stars of Section~\ref{sec:cut} (Table~\ref{tab:main}). The full table (\texttt{xpob3\_full.fits}) contains all \Nfit\ fitted stars. With the full table, users can apply their own cuts. Quantities we could not derive for individual stars are empty. Both tables are on Zenodo (\xpobdoi), with templates and covariances (\texttt{xpob3\_templates.h5}), the global XP covariance (\texttt{xpob3\_global\_cov.fits}; Appendix~\ref{app:covariance}) and the dust map glue coefficients and $c_{\rm m}(E)$ knots (\texttt{dust\_glue\_coefficients.csv}; Table~\ref{tab:glue}). The README explains how to reproduce $E_{\rm map}$. Code, including \texttt{xpob.templates.template\_at} which returns an XP template and covariance at any point in the dereddened CMD, is available at \xpobgit\ (tag v1.0-paper1; \xpobswdoi).

\input{figures/p1_tab_main.tex}

\subsection{Flags}\label{sec:flags}

We provide flags for stars with less reliable parameters. \texttt{Cstar\_ok} marks stars where BP and RP flux is consistent with $G$ flux: $|C^\star|<3\sigma_{C^\star}$, where $C^\star$ is the corrected flux excess of \citet{Riello2021} (Section~\ref{sec:cut}). In our catalog, \nfracCstarFail\ fail: often blended or emission-line stars. \texttt{flag\_E\_unvalidated} marks DECaPS sightlines with $E_{\rm m}>2$, where no reference tests our extinctions: \nfracEunval\ of the catalog. \texttt{flag\_supergiant} marks $M_{G,0}<-5$ supergiant candidates (Section~\ref{sec:val-teff}). \texttt{flag\_hot\_unvalidated} marks stars whose refit $T_{\rm eff}$ (Section~\ref{sec:params}) is uncertain: a vetoed O-type label, a refitted star with first-fit $E_{\rm fit}\ge3$, or an O-type label at $M_{G,0}>-2$. \texttt{flag\_template\_edge} marks stars fitted with the bluest empirical templates. Appendix~\ref{app:columns} lists all flags, including those for stars removed in Section~\ref{sec:cut}.

\subsection{\texorpdfstring{Comparison with other OB catalogs}{Comparison with other OB catalogs}}\label{sec:comparison}

\begin{figure*}[t!]
    \centering
    \includegraphics[width=\linewidth]{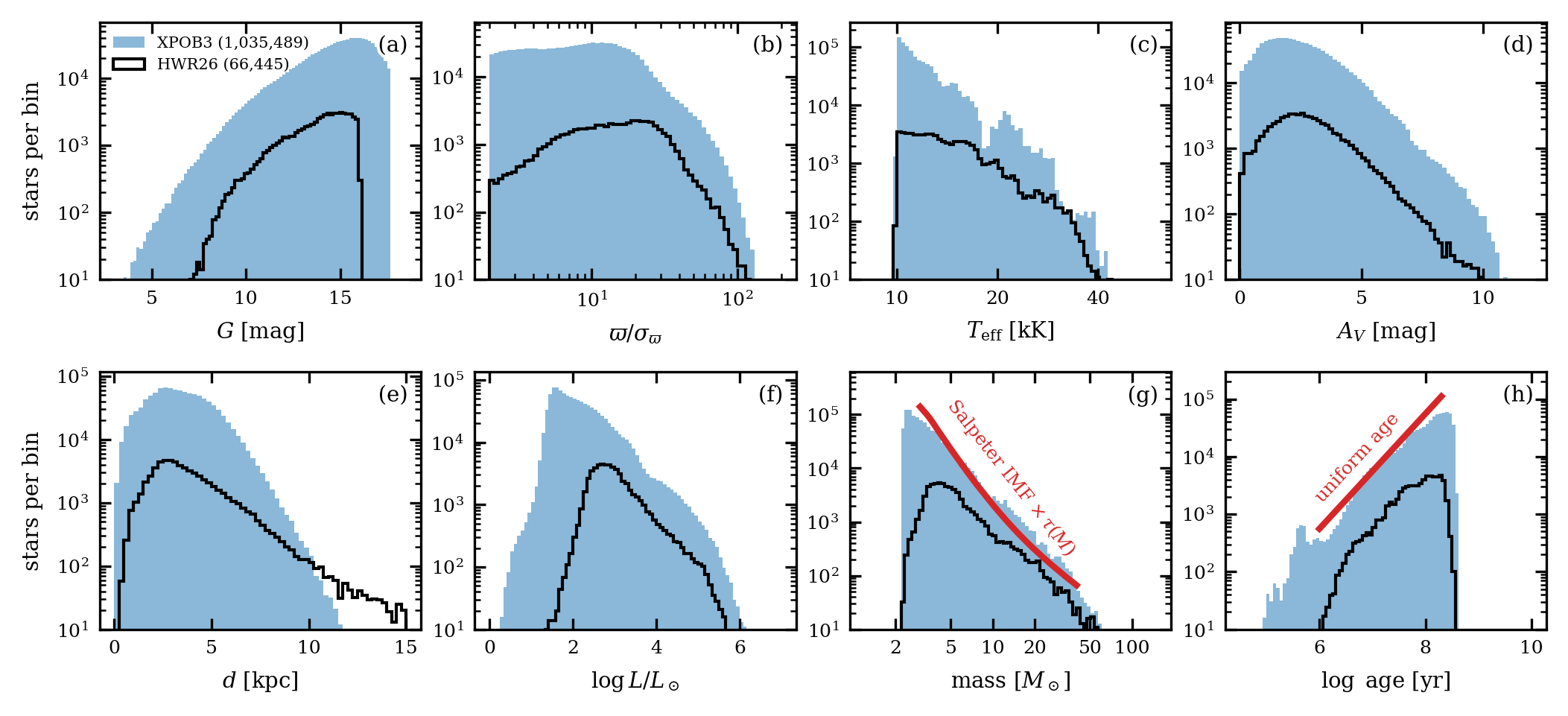}
    \caption{Distributions of \cat\ (blue, filled) and \citetalias{Rix2026} (black): (a) $G$; (b) \plxsnr; (c) $T_{\rm eff}$; (d) $A_V$; (e) distance; (f) $\log L$; (g) mass and (h) age from MIST tracks. Red lines: (g) a Salpeter initial mass function, multiplied by the lifetime at $T_{\rm eff}>10$\,kK; (h) a uniform age distribution.}
    \label{fig:distributions}
\end{figure*}

Figure~\ref{fig:distributions} compares \cat\ with \citetalias{Rix2026} in brightness, distance, extinction and stellar parameters. The catalog spans $G=4$ to 17.65, the faint limit of XP. The typical star lies \nmedD\,kpc away behind $A_V=\nmedAV$\,mag of dust. The two catalogs have similar distributions of $T_{\rm eff}$, $A_V$ and distance. \cat\ has more stars, and extends to fainter $G$, where \citetalias{Rix2026} has no spectra, and to lower $L$ and mass. \citetalias{Rix2026} reaches farther: our largest distances are pulled in by our distance prior.

\begin{deluxetable*}{llrlll}[t!]
\tabletypesize{\footnotesize}
\tablecaption{Samples of Galactic OB-type stars\label{tab:comparison}}
\tablehead{\colhead{Sample} & \colhead{Data} & \colhead{Stars} & \colhead{Limit} & \colhead{Parameters} & \colhead{Extinction}}
\startdata
IACOB\tablenotemark{a} & High-resolution spectra & 1,010 & $G\lesssim10.5$ & $T_{\rm eff}$, $\log g$, $v\sin i$, He, Si & SED \\
LAMOST \citep{Xiang2022} & Low-resolution spectra & 64,347\tablenotemark{b} & North, $G\lesssim18$ & $T_{\rm eff}$, $\log g$, $v\sin i$, [Fe/H], [Si/H] & Bayestar19; colors \\
\citetalias{Rix2026} & BOSS spectra, XP, parallax & 64,613\tablenotemark{e} & $G\lesssim16$ & \makecell[tl]{$T_{\rm eff}$, $\log g$, $v\sin i$, $A_V$, $R_V$,\\ $L$, $d$, mass, age} & Free \\
\makecell[tl]{Gaia DR3 OB\\ \citep{GaiaDrimmel2023}} & \makecell[tl]{Gaia DR3 astrophysical\\ parameters} & $\sim$580,000 & --- & $T_{\rm eff}$, $\log g$, $A_0$, $d$ & Free \\
\makecell[tl]{Gaia DR3 golden sample\\ \citep{GaiaCreevey2023}} & \makecell[tl]{Gaia DR3 astrophysical\\ parameters} & \nGoldOB\tablenotemark{f} & --- & $T_{\rm eff}$, $\log g$, $A_0$, $d$ & Free \\
\citetalias{Quintana2025} & Photometry, parallax & \nQlossAll & 1\,kpc\tablenotemark{c} & $T_{\rm eff}$, $L$, $A_V$, $d$, mass, age & \citetalias{Edenhofer2024} \\
\citetalias{Quintana2026} & Photometry, parallax & 105,971 & 2\,kpc\tablenotemark{c} & $T_{\rm eff}$, $L$, $A_V$, $d$, mass, age & \citetalias{Edenhofer2024} \\
\makecell[tl]{ALS III class M\\ \citep{PantaleoniGonzalez2025}} & \makecell[tl]{Literature compilation,\\ Gaia DR3 CMD} & \nNALSm\tablenotemark{d} & Mostly $G\lesssim13$ & $d$ & CMD tracks \\
\cat\ (this work) & XP, parallax, dust maps & \NOB & $G<17.65$ & \makecell[tl]{$T_{\rm eff}$, $L$, $A_V$, $d$, mass, age, $p_{\rm OB}$} & 3D maps, glued \\
\enddata
\tablenotetext{a}{\citet{SimonDiaz2017, Holgado2020, Holgado2025, deBurgos2024} (Section~\ref{sec:refs}). Only \citet{Holgado2025} fit SEDs.}
\tablenotetext{b}{Stars with $T_{\rm eff}>10$\,kK. LAMOST contains 332,172 stars with $T_{\rm eff}>7$\,kK.}
\tablenotetext{c}{Distance in the Galactic plane.}
\tablenotetext{d}{Stars above the 20\,kK extinction track, the path of a reddened 20\,kK star, in the Gaia color--absolute-magnitude diagram (Section~\ref{sec:galaxy}).}
\tablenotetext{e}{Their fiducial sample. Throughout, we use 66,445 stars in their sample without their 20\,kpc distance cut.}
\tablenotetext{f}{Stars with $T_{\rm eff}>10$\,kK (ESP-HS, else GSP-Phot), of the \nGoldOBA\ young OBA stars ($T_{\rm eff}>7.5$\,kK) in the sample.}
\tablecomments{Limits are approximate unless the sample explicitly cuts on them.}
\end{deluxetable*}

Table~\ref{tab:comparison} compares \cat\ to other Galactic OB samples. Spectroscopic samples (IACOB, LAMOST, \citetalias{Rix2026}) measure more parameters, such as $\log g$ and $v\sin i$, but for fewer and brighter stars. Photometric samples (\citetalias{Quintana2025}, \citetalias{Quintana2026}) are limited in distance, whereas ALS III is a literature compilation. \cat\ is significantly larger than all previous samples, and reaches the XP magnitude limit, with stellar parameters.

\subsection{Stellar populations}\label{sec:hrd}

\begin{figure}[t!]
    \centering
    \includegraphics[width=\linewidth]{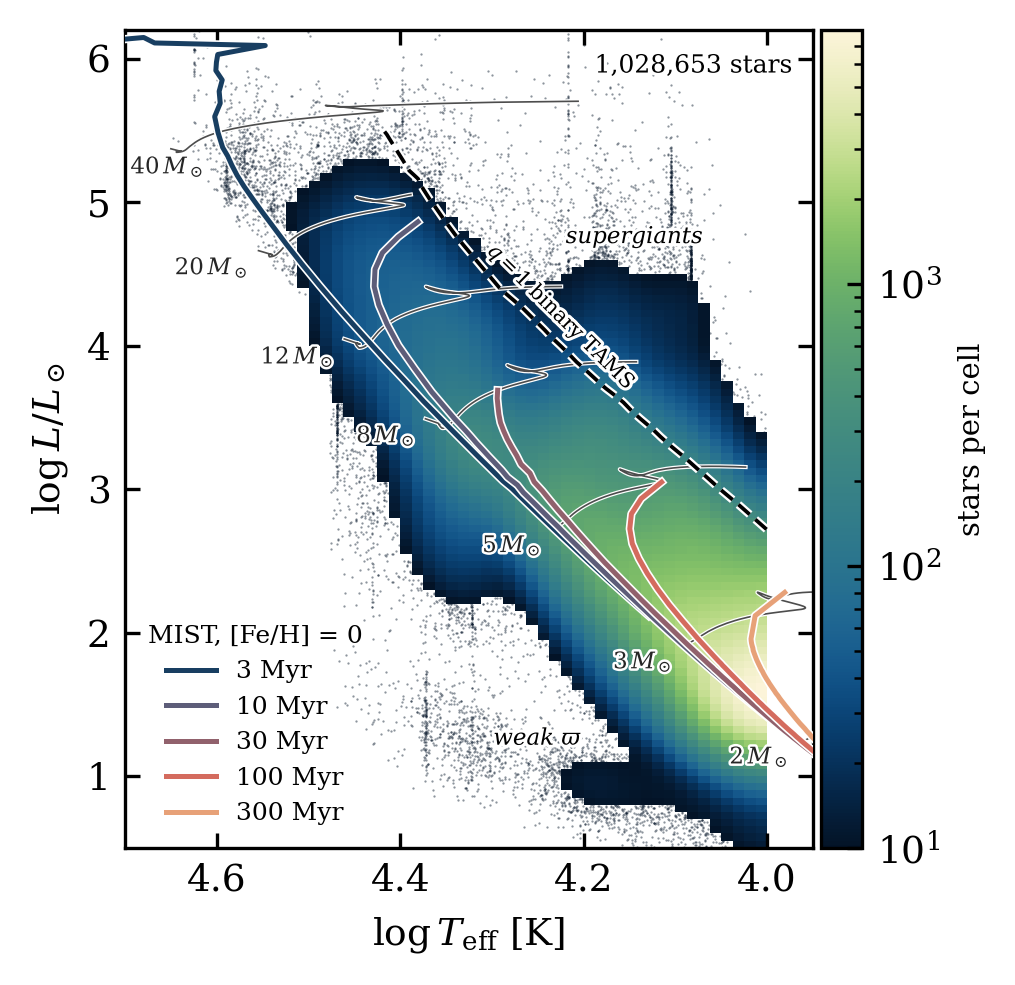}
    \caption{Hertzsprung--Russell diagram of the catalog, as the number of stars per cell of $0.0125\times0.05$\,dex$^2$ where a cell holds at least 10 stars, and points elsewhere. As in \citetalias{Rix2026}, we smooth by 0.03\,dex in $\log T_{\rm eff}$ and 0.13\,dex in $\log L$, less than our typical uncertainties. Colored lines are solar-metallicity MIST isochrones \citep{Dotter2016, Choi2016} from 3 to 300\,Myr; thin gray lines are stellar evolution tracks labeled by initial mass. The dashed line is the TAMS of equal-mass binaries ($q=1$). Labels mark supergiants and weak parallaxes, described in the text.}
    \label{fig:hrd}
\end{figure}

The catalog is dominated by late B-type MS stars (Figure~\ref{fig:hrd}): \nfracTcool\ of the stars are cooler than 12\,kK. This is expected, because late-B stars are most numerous and long-lived above our 10\,kK cut. Above $\log L/L_\odot=3.5$, where an 8\,$M_\odot$ star is on the ZAMS, \nMSwidthCool\ of stars are cooler than the single-star TAMS. Our uncertainties alone would place \nMSwidthErr\ there. Unresolved companions make stars brighter (Section~\ref{sec:binaries}), and with the MS raised by 0.3\,dex in $\log L$ for a $q=1$ binary, \nMSwidthBin\ remain cooler. Many of these stars are evolved: of those with \citetalias{Rix2026} spectra, \nMSwidthLowg\ have $\log g<3.5$. \nMSwidthFarN\ stars more than 0.1\,dex cooler are probably supergiants: \nMSwidthFarSg\ have $\log g<3$. However, \nMSwidthFarA\ of them are cooler than 10\,kK in \citetalias{Rix2026}, so our A-type supergiants are too hot (Section~\ref{sec:limitations}). These evolved stars may be single post-MS stars or products of binary interaction, such as mergers and mass gainers \citep{deMink2014}.

\nNbinCand\ stars, \nBinFrac\ of the catalog, pass our strict binary flag. Then, \nNbinTier\ late-B and A stars, \nBinTierFrac\ of the catalog stars with $\cfit\ge-0.1$, pass the looser flag (Section~\ref{sec:binary-flags}). A flagged star is a binary candidate, not a detection, and the flags do not measure the observed binary fraction, let alone the intrinsic binary fraction, which is far higher (Section~\ref{sec:binary-cp}).

An island of \nNIsland\ stars lies more than 0.5\,dex below the ZAMS, \nIslandWeak\ of which have $\plxsnr<5$, and \nIslandHighb\ of which lie beyond $|b|=10^\circ$, against \nIslandHighbAll\ of the catalog. Their luminosities are likely underestimated, and distant blue horizontal branch stars \citep{Xue2008} or blue stragglers \citep{Santucci2015} are possible explanations.

%% file: figures/p1_tab_main.tex
\begin{deluxetable*}{rrrrrrrrrrcc}[t!]
\tablecaption{Main columns of \cat, for 10 random stars, one being a binary candidate. The catalog, with all columns (Appendix~\ref{app:columns}), is on Zenodo (\xpobdoi).\label{tab:main}}
\tablehead{\colhead{Gaia DR3 \texttt{source\_id}} & \colhead{RA} & \colhead{Dec} & \colhead{$G$} & \colhead{$T_{\rm eff}$} & \colhead{$A_V$} & \colhead{$d$} & \colhead{$\log L$} & \colhead{Mass} & \colhead{$\log t$} & \colhead{$p_{\rm OB}$} & \colhead{Binary}\\ & \colhead{(deg)} & \colhead{(deg)} & \colhead{(mag)} & \colhead{(K)} & \colhead{(mag)} & \colhead{(kpc)} & \colhead{($L_\odot$)} & \colhead{($M_\odot$)} & \colhead{(yr)} & & }
\startdata
1994211319074437248 & 355.01210 & +54.52395 & 9.59 & 10,095 & 0.46 & 0.51 & 1.76 & 2.5 & 8.50 & 0.54 & Y \\
2030054122534663168 & 299.74653 & +29.34541 & 16.90 & 10,853 & 2.95 & 4.56 & 1.65 & 2.5 & 7.81 & 0.79 &  \\
5253835722881849600 & 156.63198 & -61.61858 & 11.71 & 12,573 & 0.38 & 1.54 & 2.04 & 3.2 & 7.68 & 0.99 &  \\
5311535413038344064 & 137.98724 & -53.38358 & 15.03 & 10,148 & 0.97 & 4.22 & 1.61 & 2.4 & 8.34 & 0.56 &  \\
5338033918158925184 & 166.00701 & -61.06973 & 15.90 & 11,048 & 3.28 & 7.22 & 2.57 & 3.7 & 8.30 & 0.83 &  \\
5613230546000924288 & 112.70946 & -26.59270 & 14.14 & 10,240 & 1.08 & 2.28 & 1.48 & 2.3 & 7.02 & 0.60 &  \\
5614855727268135040 & 116.72469 & -23.53630 & 15.17 & 16,464 & 1.77 & 4.84 & 2.44 & 4.7 & \nodata & 1.00 &  \\
5865014379505878656 & 204.15632 & -63.33508 & 16.05 & 12,176 & 4.66 & 4.68 & 2.63 & 4.0 & 8.19 & 0.98 &  \\
5890736972946357504 & 216.27411 & -59.93426 & 11.46 & 14,335 & 1.03 & 1.37 & 2.42 & 4.0 & 7.66 & 1.00 &  \\
5971937762094294784 & 259.17092 & -40.58934 & 15.61 & 11,316 & 4.13 & 2.39 & 2.00 & 3.0 & 8.27 & 0.87 &  \\
\enddata
\tablecomments{$T_{\rm eff}$ from Section~\ref{sec:params}. Mass from solar metallicity MIST tracks \citep{Dotter2016, Choi2016} at ($T_{\rm eff}$, $L$), assuming single stars. $\log t$: age from the same tracks, empty below the ZAMS. $p_{\rm OB}$: OB-type probability (Section~\ref{sec:purity}). Binary: calibrated candidate (Section~\ref{sec:selection}).}
\end{deluxetable*}

%% file: v2/validation.tex
\section{Validation}\label{sec:validation}

\begin{figure*}[t]
    \centering
    \includegraphics[width=\linewidth]{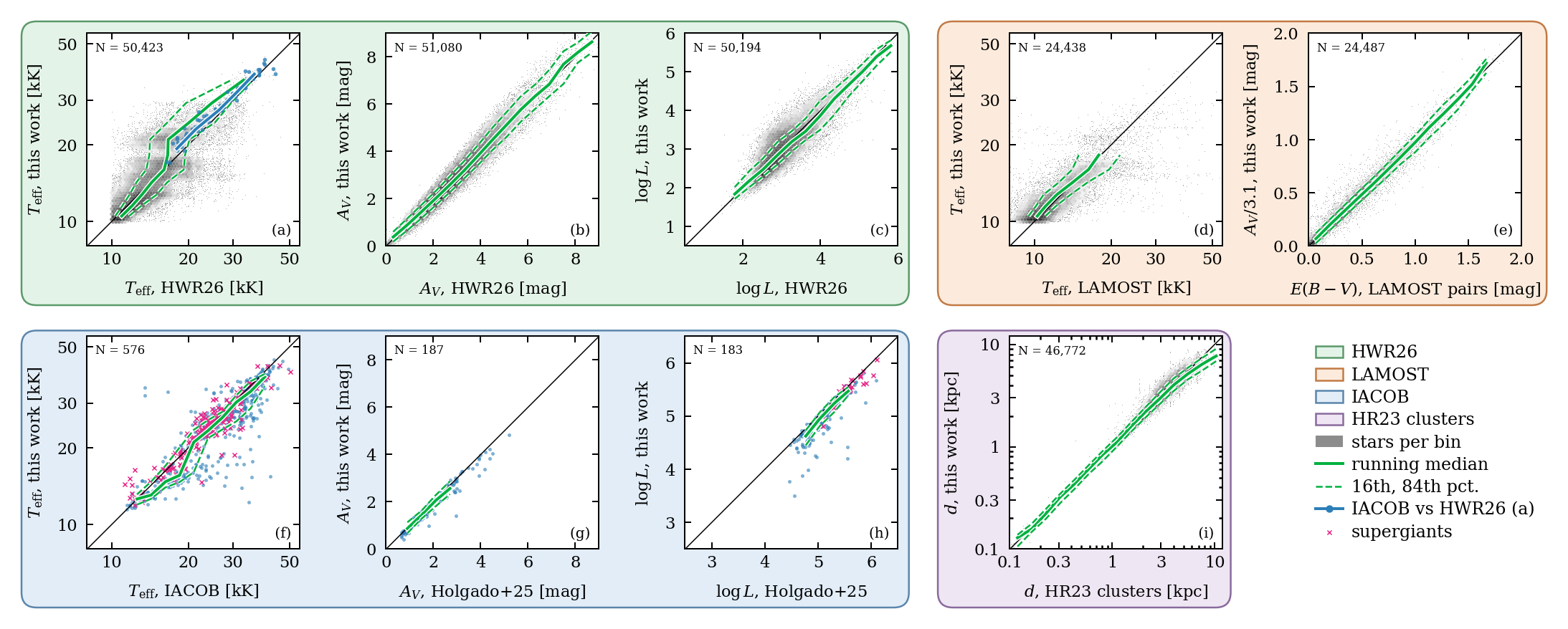}
    \caption{Parameters of \cat\ against spectroscopic catalogs, and distances against clusters. Box colors mark references (legend): \citetalias{Rix2026} (SDSS-V; a--c), LAMOST \citep[d, e;][]{Xiang2022}, IACOB (\citealt{Holgado2025} and references in Section~\ref{sec:refs}; f--h) and \citet{HuntReffert2023} clusters (i). Panels: (a, d, f) $T_{\rm eff}$; (b) $A_V$ against \citetalias{Rix2026}; (e) $A_V/3.1$ against LAMOST color excess $E(B-V)$; (g) $A_V$ against \citet{Holgado2025}; (c, h) $\log L$; (i) distance $d$ against cluster distances, for catalog cluster members (Section~\ref{sec:val-dist}). $N$ counts the stars shown: our $T_{\rm eff}$ lower limits are not drawn in (a, c, d, f, h), and (e) omits LAMOST stars without $E(B-V)$. Gray scale: stars per bin with $>$10 stars; green line: running median, dashed green lines: 16th and 84th percentiles. Blue points and line in (a): IACOB against \citetalias{Rix2026} $T_{\rm eff}$, for the stars in both. In (f--h) supergiants are crosses.}
    \label{fig:validation}
\end{figure*}

We compare our stellar parameters with \nNvalR\ \citetalias{Rix2026} stars, \nNvalL\ LAMOST stars \citep{Xiang2022}, and \nNvalI\ IACOB stars \citep{SimonDiaz2017, Holgado2020, Holgado2025, deBurgos2024} (Section~\ref{sec:refs}, Figure~\ref{fig:validation}). We define scatter as 1.4826$\times$ the median absolute deviation. This definition is equivalent to the standard deviation for a Gaussian, but is also robust to outliers.

\subsection{Extinction}\label{sec:val-ext}

Our $E_{\rm fit}$ agree with \citetalias{Rix2026}, who fit ($A_V,R_V$) without dust maps, to within \nAVagree, and the median difference is $<$\nAVmaxDiff\ over $A_V=0$--9\,mag (Figure~\ref{fig:validation}b). Scatter grows from \nAVscatLow\ at $A_V<1$ to \nAVscatHigh\ at $A_V>5$. Against LAMOST color excess, our $A_V/3.1$ agree to \nEBVagree\ in the median, with \nEBVscat\ scatter (Figure~\ref{fig:validation}e). Against \citet{Holgado2025} O-star SED extinctions, the median difference is $\nAVoffI$\,mag (Figure~\ref{fig:validation}g).

\paragraph{Extinction curve.} We use one mean extinction curve (\citetalias{Zhang2023}), but the curve varies across the Galaxy \citep{ZhangGreen2025}. In the \citetalias{Rix2026} catalog, hot star $R_V$ fall from 3.1 at low extinction to 2.7--2.9 at $E\gtrsim1.5$, lowest at $l=320\degree$--$360\degree$, on DECaPS sightlines, even though their prior is $R_V=3.1\pm0.3$. Fitting $R_V$ mostly changes candidate counts at high $E$ (Section~\ref{sec:limitations}), where only half of the stars a free $R_V$ adds/removes are hot according to \citetalias{Rix2026}. It moves boundary stars across the threshold rather than finding new OB stars.

\paragraph{$R_V$.} To test the impact of our assumed $R_V$, we refit the best model for every catalog star with $\rho=E\,(R_V-3.1)$ free along the $R_V$ derivative of the \citet{Gordon2023} curve, with a Gaussian prior of width \nRVprior\ at $R_V=3.1$, and all other parameters fixed. For the \nNRVrix\ stars in common with \citetalias{Rix2026} at $E>1$, our $R_V$ correlates with \citetalias{Rix2026} at $r=\nRVrRix$, but \citetalias{Rix2026} $R_V$ also come from XP, so this comparison tests our fit, not the curve. The differences between our $R_V$ and \citetalias{Rix2026} scatter \nRVerrRatio$\times$ more than the combined uncertainties, so we add \nRVfloor\ in quadrature to ours. For $E_{\rm fit}>1.5$, we recover \nRVLowComp\ of \citetalias{Rix2026} OB-types with $R_V<2.5$, but \nRVHighComp\ at $R_V\ge2.9$.

\subsection{Effective temperature}\label{sec:val-teff}\label{sec:val-iacob}\label{sec:val-lamost}\label{sec:val-rix}

\paragraph{Below 18\,kK.} From 10--17.8\,kK, our $T_{\rm eff}$ agree with \citetalias{Rix2026} and LAMOST to \nTeffAgreeK\,kK in the median (Figure~\ref{fig:validation}a, d). This agreement is partly by construction, because we calibrate $T_{\rm eff}$ on these surveys (Section~\ref{sec:params}): IACOB is an independent test. Scatter increases with $T_{\rm eff}$. Against IACOB, which we did not use for $T_{\rm eff}$$<$18\,kK calibration, our median offsets are $\sim$2\,kK at 12--18\,kK (Figure~\ref{fig:validation}f), but IACOB is also hotter than both \citetalias{Rix2026} and LAMOST, by a similar amount, in this regime. Relative to LAMOST, the median offset changes by only \nTeffEdriftL\ across $E_{\rm fit}=0$--1.5, and \nTeffEdriftR\ relative to \citetalias{Rix2026}. From $E_{\rm fit}=1.5$--2.5, the median offset is \nTeffHighEK.

\paragraph{Above 18\,kK.} Here, $T_{\rm eff}$ come from the hot-star fit (Section~\ref{sec:params}). In cross-validation, where no star is fitted with its own template, the bias at 30--50\,kK relative to IACOB stars (Figure~\ref{fig:validation}f) is \nHotCVAfter\ (Section~\ref{sec:params}). \citetalias{Rix2026} $T_{\rm eff}$ are typically lower relative to IACOB (blue line in Figure~\ref{fig:validation}a), which they attribute to model-atmosphere code differences. Our temperatures scatter by \nTeffHotRscatLow\ against \citetalias{Rix2026} at $E_{\rm fit}<0.65$, and by \nTeffHotRscatHigh\ above. At 18--30\,kK, the median offset from \citetalias{Rix2026} is \nTeffHotRbyOurPct\ in bins of our $T_{\rm eff}$ (Figure~\ref{fig:validation}a), and \nTeffHotRbyRPct\ in their bins. Halfway between, \nTeffHotRmidPct\ matches the IACOB offset from \citetalias{Rix2026}. Still, all of these \citetalias{Rix2026} stars are above 10\,kK, so this does not affect our selection, but does impact $T_{\rm eff}$, luminosity and mass for the \nNcatHot\ catalog stars above 18\,kK (\nFracCatHot\ of the catalog), \nFracCatHotHighE\ of which have $E_{\rm fit}>0.65$. Horizontal stripes in Figure~\ref{fig:validation}a arise because our color relation ends at 17.8\,kK and $T_{\rm label}$ comes from IACOB templates in $\sim$2\,kK bins (Section~\ref{sec:limitations}, item d).

\paragraph{O-type labels.} \nOlabelPur\ of stars we classify as O-type are O-stars according to \citetalias{Rix2026}, and we classify \nOlabelIacKept/\nOlabelIacN\ IACOB O stars as O-type. We favor purity: about half of the \citetalias{Rix2026} O-types, mostly behind $A_V>2.5$\,mag, lose O-type labels to our vetoes (Section~\ref{sec:params}), but stay in the catalog as OB stars.

\paragraph{Supergiants.} For the \nNSGhot\ IACOB supergiants, the median offset is \nSGhot, with \nSGscat\ scatter (Figure~\ref{fig:validation}f). \texttt{flag\_supergiant} recovers \nSGflagged\ of the IACOB supergiants.

\subsection{Luminosity}\label{sec:val-lum}

Below $\log L/L_\odot=4$, our luminosities differ from \citetalias{Rix2026} by \nLdiffLow\ in the median, with \nLscatLow\ scatter (Figure~\ref{fig:validation}c). Above, for O and early-B stars, the median difference is \nLdiffHigh. Relative to \nNLI\ non-supergiants from \citet{Holgado2025}, the median difference is \nLdiffI\ (Figure~\ref{fig:validation}h).  Scatter comes from $BC_G$, $T_{\rm eff}$, and distances.

\paragraph{The $R_V$ term.} The extinction curve matters more for $L$ than $T_{\rm eff}$. Against \citetalias{Rix2026}, our $\log L$ residuals change by \nLRVslope\,dex per unit $R_V$ at $E=1$--2, whereas our $T_{\rm eff}$ residuals only change by \nTRVslope\,dex. We add an $R_V$ term to the $\log L$ uncertainty in quadrature, $\sigma_{\log L,R_V}=f\,k_L\,E\,\sigma_{R_V}$, where $k_L=\nkLRV$\,dex is $d\log L/d\rho$ for a 20\,kK star, $f=\nfGrey$ is the fraction of the $L$ change that 2MASS colors support, and $\sigma_{R_V}=\nRVprior$ is the $R_V$ prior width. We measure $f$ at $E=0.65$--2: we regress $E(J-K_s)/E$ of catalog stars with good 2MASS photometry on our fitted $R_V$, correct the slope for dilution by $R_V$ noise, and divide by the slope of the \citet{Gordon2023} curve. The median $\sigma_{\log L,R_V}$ of the catalog is \nmedsigLRV\,dex, and \nmedsigLRVhigh\,dex at $E_{\rm fit}>1.5$.

\subsection{Distances}\label{sec:val-dist}

Our distances use the same Gaia parallaxes as \citet{BailerJones2021}, but different zero points, uncertainties and priors. For \nDistHRn\ memberships of catalog stars in \nDistHRncl\ open clusters in \citet{HuntReffert2023} (\nDistHRdup\ stars belong to two clusters, so Figure~\ref{fig:validation}i shows \nDistHRuniq\ stars), the median offset is \nDistHRmed\ and the scatter \nDistHRscat\ (Figure~\ref{fig:validation}i). The prior matters for weak $\plx$: at $\plxsnr=2$--5, our distances to cluster members are \nDistHRlowSnrMed\ larger than the cluster distances, with \nDistHRlowSnrScat\ scatter.

The catalog distance $d$ comes from parallax alone, which is a deliberate choice that cluster members support. At $\plxsnr=10$--20, the distance implied by the fitted $u$ (Section~\ref{sec:fit-model}) lies \nDistFitMidSnrMed\ beyond the cluster, but \nDistHRmidSnrMed\ for $d$. At $\plxsnr=2$--5, it lies \nDistFitLowSnrMed\ beyond, against \nDistHRlowSnrMed\ for $d$.

%% file: v2/selection.tex
\section{\texorpdfstring{Completeness and purity}{Completeness and purity}}\label{sec:selection-function}

Every cut that defines \cat\ is either Gaia's or our own. None depend on which stars a spectroscopic survey chose to observe. An OB-type star enters \cat\ if:
\begin{enumerate}
    \item Gaia published XP and a parallax for it (Section~\ref{sec:query}). Gaia DR3 XP spectrophotometry is available for $G<17.65$ \citep{DeAngeli2023}, but is often missing for very bright stars. 
    \item It passes our preselection with map-dereddened color and brightness, or one of the two tests: noisy parallaxes and underestimated extinction, and $\plxsnr>2$ (Section~\ref{sec:fitsample}).
    \item Its fitted color passes our OB-type cut (Section~\ref{sec:cut}).
    \item It has an acceptable fit and passes the extinction and parallax cuts of Section~\ref{sec:cut}.
\end{enumerate}

\subsection{Purity}\label{sec:purity}

\begin{figure}
    \centering
    \includegraphics[width=\linewidth]{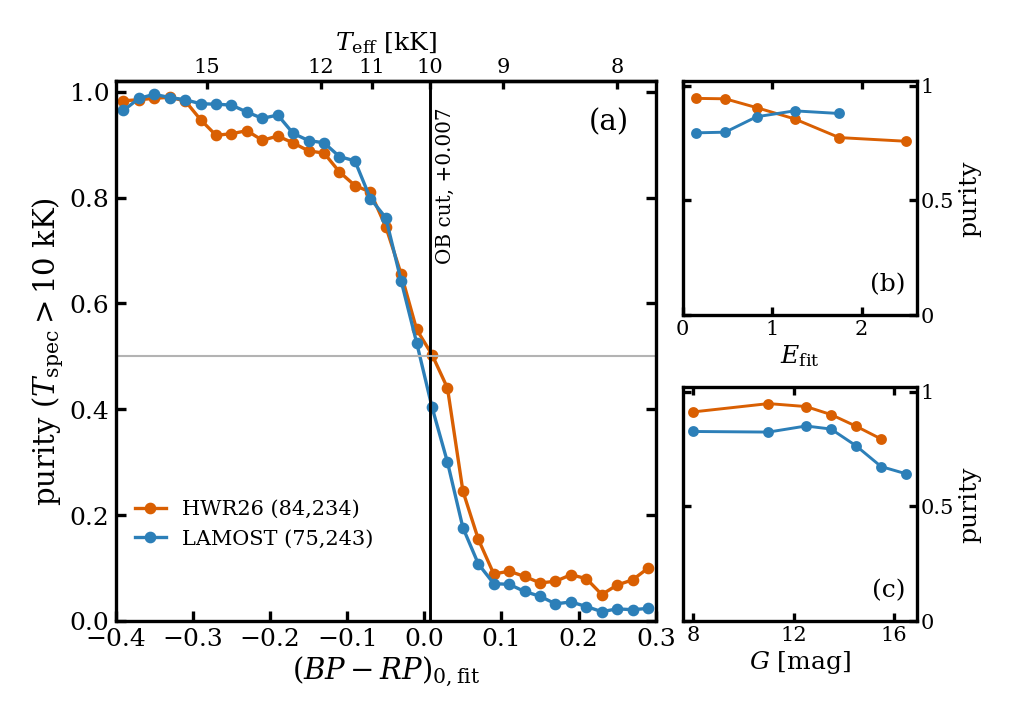}
    \caption{OB-type selection. (a) Purity: the fraction of fitted stars hotter than 10\,kK, according to \citetalias{Rix2026} (orange) and LAMOST (blue), as a function of fitted dereddened color. The vertical line marks the OB cut, $\cfit<\cOB$: 10\,kK on the color relation. The top axis is the color relation $T_{\rm eff}$. (b, c) Purity of our OB-type cut against fitted extinction and $G$.}
    \label{fig:purity}
\end{figure}

We measure purity using \citetalias{Rix2026} and LAMOST stars in our fit sample (Section~\ref{sec:refs}). We take the reference $T_{\rm eff}$ as the truth: a star is OB-type if the reference says $T_{\rm eff}>10$\,kK (‘hot’). Of our OB-types in the reference catalogs, \PurR\ are hot according to \citetalias{Rix2026}, and \PurL\ according to LAMOST. Above 12\,kK, purity rises to \nPurVtRTwelve\ for \citetalias{Rix2026}, and \nPurVtLTwelve\ for LAMOST. The vast majority of disagreements sit just below the OB-type boundary ($\sim$9--11\,kK). Relative to \citetalias{Rix2026}, \nWarmFracR\ of the selected stars have $T_{\rm eff}>9$\,kK, and only \nCoolFracR\ have $T_{\rm eff}<8$\,kK. On the LAMOST scale, \nWarmFracL\ and \nCoolFracL. The fraction of stars with $T_{\rm eff}>10$\,kK rises as $\cfit$ gets bluer (Figure~\ref{fig:purity}a). At the color cut, half are OB-type in the reference catalogs.

Relative to \citetalias{Rix2026}, purity falls with extinction and faintness (Figure~\ref{fig:purity}b,c): \nPurElow\ below $E_{\rm fit}=0.65$ and \nPurEhigh\ above $E_{\rm fit}=1.5$, \nPurGbright\ at $G<14$ and \nPurGfaint\ at $G=15$--16. LAMOST purity also falls with faintness, to \nPurLGfaint\ at $G=15$--16. Above $G=16$, neither reference tests our purity. Intriguingly, for LAMOST, purity rises with extinction: contaminants are mostly A-stars at high Galactic latitudes with low extinctions.

\paragraph{Misclassification.} Above, we took OB classifications of the reference catalogs as the truth, but the reference catalogs also make mistakes. A star  is ‘misclassified’ by a catalog if it places a star on the wrong side of 10\,kK. Unfortunately, this cannot be measured directly: we only observe disagreement between catalogs. Our OB-type classification disagrees with \citetalias{Rix2026} for \nMisUpperR\ of stars we both classify, and with LAMOST for \nMisUpperL. These are not strict bounds on our misclassification rate. Reference errors inflate the disagreement where we are right, but errors we share with a reference near 10\,kK count as agreement. So, which catalog is wrong? \citetalias{Rix2026} and LAMOST also disagree with each other, for \nMisRLall\ of their \nNbothRLall\ stars in common, mostly near the OB-type threshold. So, some of our disagreements are reference catalog errors, not ours. To separate these effects, we fit a latent-class model to the \nNthreeWay\ stars that all three catalogs classify \citep{Dawid1979}. We find a misclassification rate of \nMisLC\ for our catalog, and a purity of \nPurLC. But, this model assumes that the catalog errors are independent. We are all wrong most often near 10\,kK, so this is optimistic. Still, disagreements are typically late-B or early-A stars that straddle the OB-type threshold.

\paragraph{OB-type probability.} For each star we measure $p_{\rm OB}$, the probability that $T_{\rm eff}>10$\,kK (\eqref{eq:phot}). Compared to spectroscopic samples it is very close to calibrated, but slightly overconfident. Of the stars with $p_{\rm OB}>0.99$, \nPhotTopR\ are hot according to \citetalias{Rix2026}, and \nPhotTopL\ according to LAMOST. Of those with $p_{\rm OB}=0.80$--0.95, with a mean of 0.89, \nPhotMidR\ are OB-type according to \citetalias{Rix2026}, and \nPhotMidL\ according to LAMOST. Users who require a pure sample can select on $p_{\rm OB}$ or color. Similarly, $p_{\rm O}$ is the probability that a star is O-type ($T_{\rm eff}>30$\,kK): $p_{\rm O}>0.5$ selects O-types. Of these stars in \citetalias{Rix2026}, \nPOpurRscale\ are O-type according to \citetalias{Rix2026}, when accounting for \citetalias{Rix2026} O-types being 4\% cooler than IACOB. Most false O-stars are early-B stars, with a median \citetalias{Rix2026} $T_{\rm eff}$ of \nPOfalseTR. Of the IACOB O-stars in the catalog, \nPOrecI\ have $p_{\rm O}>0.5$, but only \nPOrecR\ of \citetalias{Rix2026} O-types do, mostly behind $A_V>2.5$\,mag. $p_{\rm O}$ is not as well calibrated as $p_{\rm OB}$, but can still rank O-star candidates.

\subsection{Completeness}\label{sec:completeness}

\begin{figure*}[t!]
    \centering
    \includegraphics[width=\linewidth]{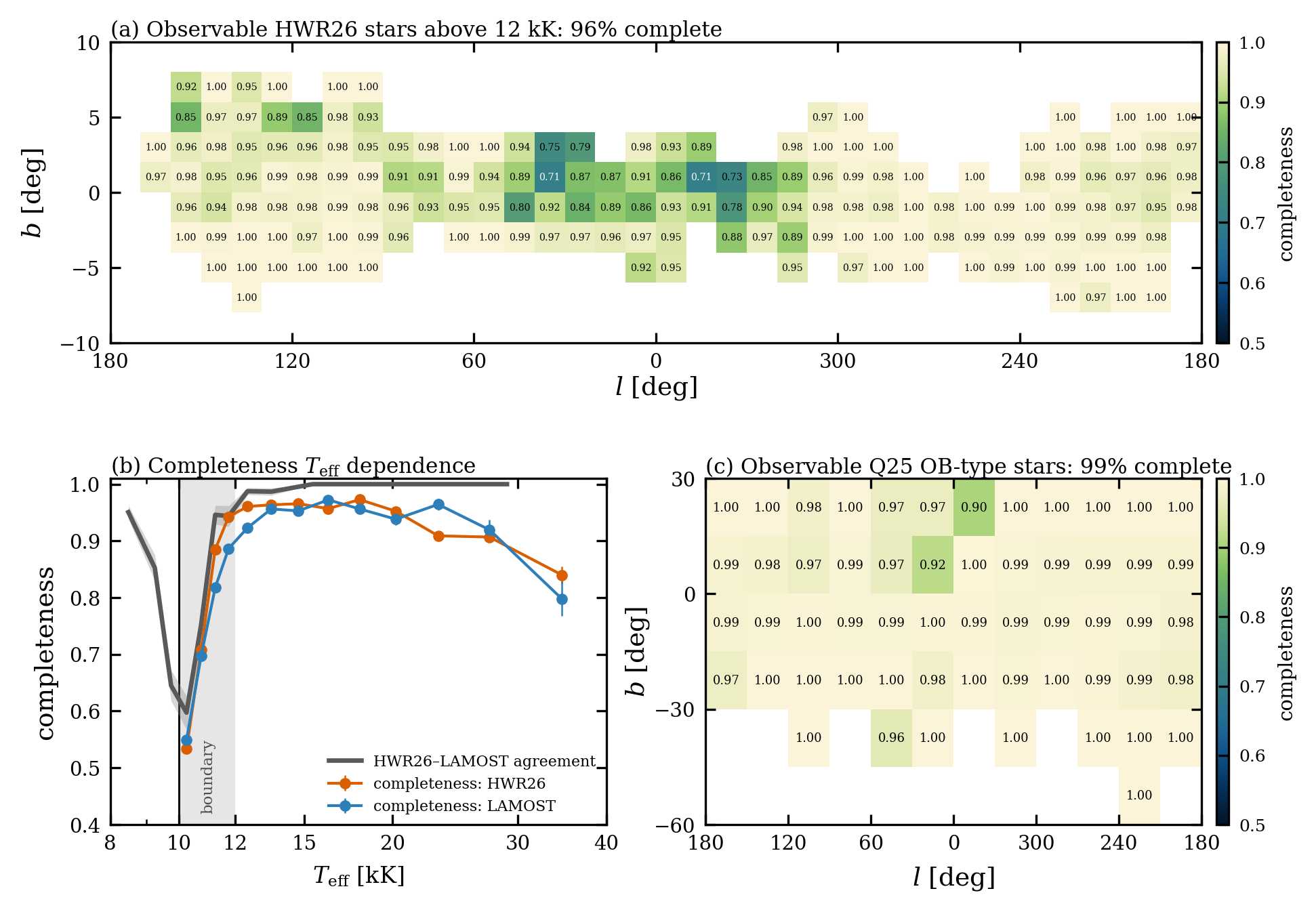}
    \caption{Completeness (Section~\ref{sec:completeness}). (a) Fraction of the \citetalias{Rix2026} stars hotter than 12\,kK in the catalog, in 10$\degree$$\times$2$\degree$ cells. (b) Completeness as a function of $T_{\rm eff}$, for \citetalias{Rix2026} and LAMOST, with the fraction of stars they agree on OB-type (gray); the shaded band is the 10--12\,kK boundary, where they differ. (c) Fraction of \citetalias{Quintana2025} OB-type stars in the catalog, in 30$\degree$$\times$15$\degree$ cells. Each cell gives completeness (for $>$15 stars).}
    \label{fig:completeness}
\end{figure*}

We characterize completeness against three reference catalogs, measuring the fraction of OB stars from those references that are also in \cat, and where reference catalog OB stars are lost within our overall method (Figure~\ref{fig:completeness}). We only consider stars that could enter our catalog: Gaia DR3 sources with XP and $\plxsnr>2$, outside the Magellanic Clouds. All subsequent losses, from query to fit to selection, are our own.

\paragraph{\citetalias{Rix2026}.} Of the \nNcompRelig\ \citetalias{Rix2026} OB stars that could enter our catalog, \nCompRelig\ are present. Completeness is \nCompReligMid\ at 12--20\,kK and \nCompReligHot\ above 20\,kK, and falls below 12\,kK. At 10--12\,kK it is \nCompReligLow: measurement scatter moves stars across the OB-type threshold in both directions (Section~\ref{sec:purity}). Most of these losses sit where the reference catalogs themselves disagree: at 10--12\,kK, \citetalias{Rix2026} and LAMOST agree on whether a star is hotter than 10\,kK for only \nAgreeVtRLBand\ of the stars they share, against \nAgreeVtRLTwelve\ above 12\,kK (Figure~\ref{fig:completeness}b). Over all $T_{\rm eff}$, \nLossEligPre\ fail our preselection, \nLossEligRed\ are fitted redder than the OB-type threshold, and very few are lost to $E_{\rm fit}\ge2E_{\rm map}$ or to poor fits. Stars whose only extinction prior is SFD lie toward the inner Galaxy, where Bayestar19 gives no reliable values, but they are nearly as complete as the rest: \nCompReligSFD, versus \nCompReligMap\ for stars with a 3D map. \citetalias{Rix2026} stars come from OBA-type candidates based on Gaia/2MASS photometry, which they fit to SDSS-V BOSS spectra jointly with XP and parallaxes, the same data we use, so we are not fully independent. However, LAMOST OB-type stars of \citet{Xiang2022}, whose $T_{\rm eff}$ do not use XP, are as complete: \nCompLeligMidHot\ above 12\,kK.

\citetalias{Rix2026} stars are brighter than $G\approx16$ and luminous, but \nMainFaintFrac\ of our stars are fainter. Completeness falls toward faint, reddened stars: at 12--20\,kK it is \nCompReligMidBright\ at $G<13$ and \nCompReligMidFaint\ at $G=15.5$--16. For fainter stars it is probably lower.

\paragraph{\citetalias{Quintana2025}.} Within 1\,kpc, \nCompQelig\ of the \nNcompQelig\ OB stars of \citetalias{Quintana2025} that could enter our catalog are present, but we lack some bright OB stars. Of all \nQlossAll\ \citetalias{Quintana2025} OB stars, \nQlossNoXP\ (\nQlossNoXPfrac) have no XP. Their median magnitude is $G=\nQnoXPmedG$, and \nQlossNoId\ are naked-eye stars, such as Spica and Regulus, without a Gaia DR3 entry, for which \citetalias{Quintana2025} used Hipparcos astrometry.

\paragraph{ALS III.} For ALS III, \nALSmEligInMain\ of the class M stars that could enter our catalog are present, and only \nALSmEligRed\ are fitted redder than the color cut.

\subsection{\texorpdfstring{Binary candidates}{Binary candidates}}\label{sec:binary-cp}

Our binary flags (Section~\ref{sec:binary-flags}) have \emph{very} low completeness. Of the mock data-driven binaries with $q\ge0.5$ (Section~\ref{sec:mock-binaries}), the strict flag recovers \nBinCompStrict, for both O/B and late-B/A stars, and the loose flag recovers \nBinCompTier\ of the late-B/A binaries. Even if most OB stars have a $q\ge0.5$ companion, the strict flag would find only a few percent of them. We have no reference sample to measure the purity of our binary flags directly, but they do select binaries. Of the \nNSBtwoLate\ Gaia DR3 double-lined spectroscopic binaries (SB2s; \citealt{Gaia2023}) with $\cfit\ge-0.1$, \nBinSBtwoLate\ pass the strict flag and \nBinSBtwoTier\ pass the loose flag. Of the \nNSBtwoOB\ OB SB2s, mostly $q=1$ binaries, only 1 passes, as expected from Section~\ref{sec:binary-detection}.

\subsection{Dust map correction}\label{sec:why-fit}

Our extinction fits increase completeness and purity substantially. Behind $A_V\approx4$--7\,mag of dust, a dereddened color cut with $E_{\rm map}$ retains only \nMapKeepHighE\ of the \citetalias{Rix2026} hot stars, whereas our $E_{\rm fit}$ retains \nFitKeepHighE. Over the whole sample, a $E_{\rm map}$ cut is \nMapPurR\ pure relative to \citetalias{Rix2026}, against \PurR\ for our  $E_{\rm fit}$ cut. $E_{\rm fit}$ differs from $E_{\rm map}$ by $>$25\% for \nMapCorrQuarter\ of the catalog, and corrections grow with extinction. We recommend $E_{\rm fit}$ (\texttt{E\_fit}) for our catalog, and, in general, using our glued maps (Table~\ref{tab:glue}, Appendix~\ref{app:dust}).

\subsection{Towards a complete selection function model}\label{sec:sf-model}

Reference catalogs aside, completeness follows from Gaia, and is brightness dependent. A star at the faint end of our preselection ($M_{G,0}=1.5$) is lost beyond $A_G\approx4.6$\,mag at 2\,kpc and $A_G\approx2.6$\,mag at 5\,kpc, whereas an O star ($M_{G,0}\approx-4$) is retained up to $A_G\approx8$\,mag at 5\,kpc. A full-blown selection function model as a function of position, distance and $M_{G,0}$ combines the selection function of Gaia DR3 \citep{CantatGaudin2023} and of its XP subsample \citep{CastroGinard2023} with the glued dust maps and our cuts. All of these ingredients are public, and we leave this effort for our rerun on Gaia DR4.

%% file: v2/limitations.tex
\section{Limitations}\label{sec:limitations}

Gaia DR3, XP, 3D dust maps and parallaxes each limit the scope of \cat, which we list:

\paragraph{OB-type classification.}
\begin{enumerate}
    \item[(a)] \textbf{No spectral lines.} We cannot measure surface gravity or rotation. A star's dereddened color decides if it is OB-type, with OB-type probability per star $p_{\rm OB}$.
    \item[(b)] \textbf{Temperature scale at the OB boundary.} The spectroscopic scales of \citetalias{Rix2026} and LAMOST differ by up to 0.04\,dex near 10\,kK. Our boundary is their mean.
    \item[(c)] \textbf{Purity falls with extinction and faintness.} Behind more dust, relative to \citetalias{Rix2026}, purity falls from \nPurElow\ below $E=0.65$ to \nPurEhigh\ above $E=1.5$. It also falls to \nPurGfaint\ at $G=15$--16. \nFracGfaint\ of the catalog is fainter than $G=16$, where neither reference catalog tests purity.
\end{enumerate}

\paragraph{Temperatures and extinctions.}
\begin{enumerate}
    \item[(d)] \textbf{Hot stars.} Above $\sim$18\,kK, color changes less with $T_{\rm eff}$. For the hottest stars, we rely on IACOB templates. Relative to IACOB, our median $T_{\rm eff}$ offset above 18\,kK is \nTeffHotIPct, but less precise than \citetalias{Rix2026}. Of the \citetalias{Rix2026} stars in the catalog, we estimate $T_{\rm eff}=19.5$--22.5\,kK for \nClumpNR, but on the \citetalias{Rix2026} scale, their median is \nClumpTR\,kK, so we are hotter by \nClumpOff\ (Figure~\ref{fig:validation}a).
    \item[(e)] \textbf{Extinction curve.} We fit one extinction curve for all stars, but the curve varies in 3D \citep{ZhangGreen2025}. In \citetalias{Rix2026}, $R_V$ is 2.7--2.9 behind a lot of dust in the inner Galaxy, despite their prior at 3.1. Where $R_V\neq3.1$, a single curve is wrong. We tested fitting $R_V$ per star, which enlarges our sample by \nRVfreeChange. Mostly, it moves boundary stars across the OB-type threshold (Section~\ref{sec:val-ext}). Our fit quality cut also assumes $R_V=3.1$. At $E\ge2$ it removes \nRVgofLoss\ of OB stars on sightlines with $R_V\lesssim2.7$, but only \nRVgofLossThree\ near $R_V=3$.
    \item[(f)] \textbf{Dust maps.} Our extinction prior inherits \emph{some} dust map systematics. Still, after our correction, the step in the prior at the \citetalias{Edenhofer2024} 1.25\,kpc seam exceeds steps between neighboring distance shells by $\lesssim$\nGlueSeam. However, Bayestar19 requires a scale \nBayScaleCas\ larger toward $l=120\degree$--$150\degree$ than elsewhere in the plane, and we cannot test DECaPS for $E_{\rm m}\gtrsim2$. \nNOBsfd\ catalog stars rely on SFD. Their prior is wide, 35\% of $E_{\rm map}$, so their extinction relies on XP. Newer all-sky 3D maps, built from Gaia XP and LAMOST \citep{Wang2025}, could replace SFD in a rerun.
\end{enumerate}

\paragraph{Modeling.}
\begin{enumerate}
    \item[(g)] \textbf{Templates.} Our empirical templates are MS stars in the local Galactic Disk, with no metallicity axis, and only the hot-star fit adds IACOB supergiant templates. Supergiants, emission-line stars, metal-poor stars, and stars with evolved or compact companions are fitted as MS stars, and their parameters are less reliable.
    \item[(h)] \textbf{MIST boundary of the templates.} Our templates are empirical, but MIST decides which stars become templates because they lie between the MIST ZAMS and TAMS (Section~\ref{sec:ms-templates}). A star outside the band is fitted with a biased template. The band also influences how many unresolved binaries are members, which define our binary flags (Section~\ref{sec:binary-model}). If the band is offset from the real MS, through metallicity, core overshoot or rotation, these change. We have not rebuilt a different template grid, so we have not measured these effects.
    \item[(i)] \textbf{Binaries.} XP struggles to detect OB binaries. Our strict binary flag recovers only \nBinCompStrict\ of binaries with $q\ge0.5$, and the looser flag recovers \nBinCompTier\ of late-B/A binaries: follow-up candidates. All parameters assume single stars, so $L$ and $M$ of binaries are biased high, by up to 0.30\,dex in $\log L$ and \nBinMassTwin\ in primary mass (\nBinMassTwinO\ for O stars).
    \item[(j)] \textbf{Masses and ages.} We assume rotating, single-star, solar-metallicity MIST tracks. Relative to PARSEC \citep{Bressan2012}, rotating MIST tracks make \citetalias{Rix2026} ages 0.08\,dex younger, and masses 4\% higher. We adopt MIST, to match \citetalias{Rix2026}. At 10--15\,kK, \nBelowZAMSfrac\ of stars lie below the MIST ZAMS, so they have no age, and their mass is the ZAMS mass at their $T_{\rm eff}$. Random $T_{\rm eff}$ and $L$ errors place \nBelowZAMSerr\ of the stars below the ZAMS. The rest of the excess would disappear if our $\log L$ were \nBelowZAMSdelta\,dex too low, close to the ZAMS shift for a 0.1\,dex change in metallicity. The same offset appears against \citetalias{Rix2026} below $\log L=4$ (\nLdiffLow) and against \citet{Holgado2025} (\nLdiffI; Section~\ref{sec:val-lum}). Possible causes are our bolometric corrections, taken at $\log g=4$, the metallicity of the MIST ZAMS, and the MIST band of our templates (item h). The number of massive stars depends on the $T_{\rm eff}$ scale. For \nMassEightNR\ of our massive stars in \citetalias{Rix2026}, our $T_{\rm eff}$ are \nMassEightOff\ higher. With \citetalias{Rix2026} $T_{\rm eff}$, \nMassEightStay\ remain above 8\,$M_\odot$. First, the spectroscopic scales differ: for the \nMassEightScaleN\ stars with both, IACOB $T_{\rm eff}$ are \nMassEightScaleLow\ higher than \citetalias{Rix2026} at 20--25\,kK and \nMassEightScaleHigh\ higher above. Second, the $T_{\rm eff}$ offset grows with extinction: \nMassEightOffLowAV\ at $A_V<3$\,mag and \nMassEightOffHighAV\ at $A_V=4$--7\,mag.
\end{enumerate}

\paragraph{Distances.}
\begin{enumerate}
    \item[(k)] \textbf{Weak parallaxes.} Below $\plxsnr\approx5$, distances depend on the prior. We only fit stars with $\plxsnr>2$. The \Nnewweak\ candidates with weak parallaxes are not in our catalog (Section~\ref{sec:requery}). Our distance prior is isotropic, with $L=1.35$\,kpc (Section~\ref{sec:distances}). At $\plxsnr=2$--5, our distances to cluster members are \nDistHRlowSnrMed\ larger than cluster distances (Section~\ref{sec:val-dist}). A Galactic Disk prior would suit distant stars, such as those in the far Sagittarius--Carina arm (Section~\ref{sec:galaxy}). 
\end{enumerate}

%% file: v2/science.tex
\section{Science snapshots}\label{sec:science}

As noted above, OB stars are important for numerous science cases. Here, we provide a selection of science cases that can be tackled with the \cat\ catalog.

\subsection{Massive stars}\label{sec:galaxy}

\begin{figure*}[p]   %
    \centering
    \includegraphics[width=0.96\linewidth]{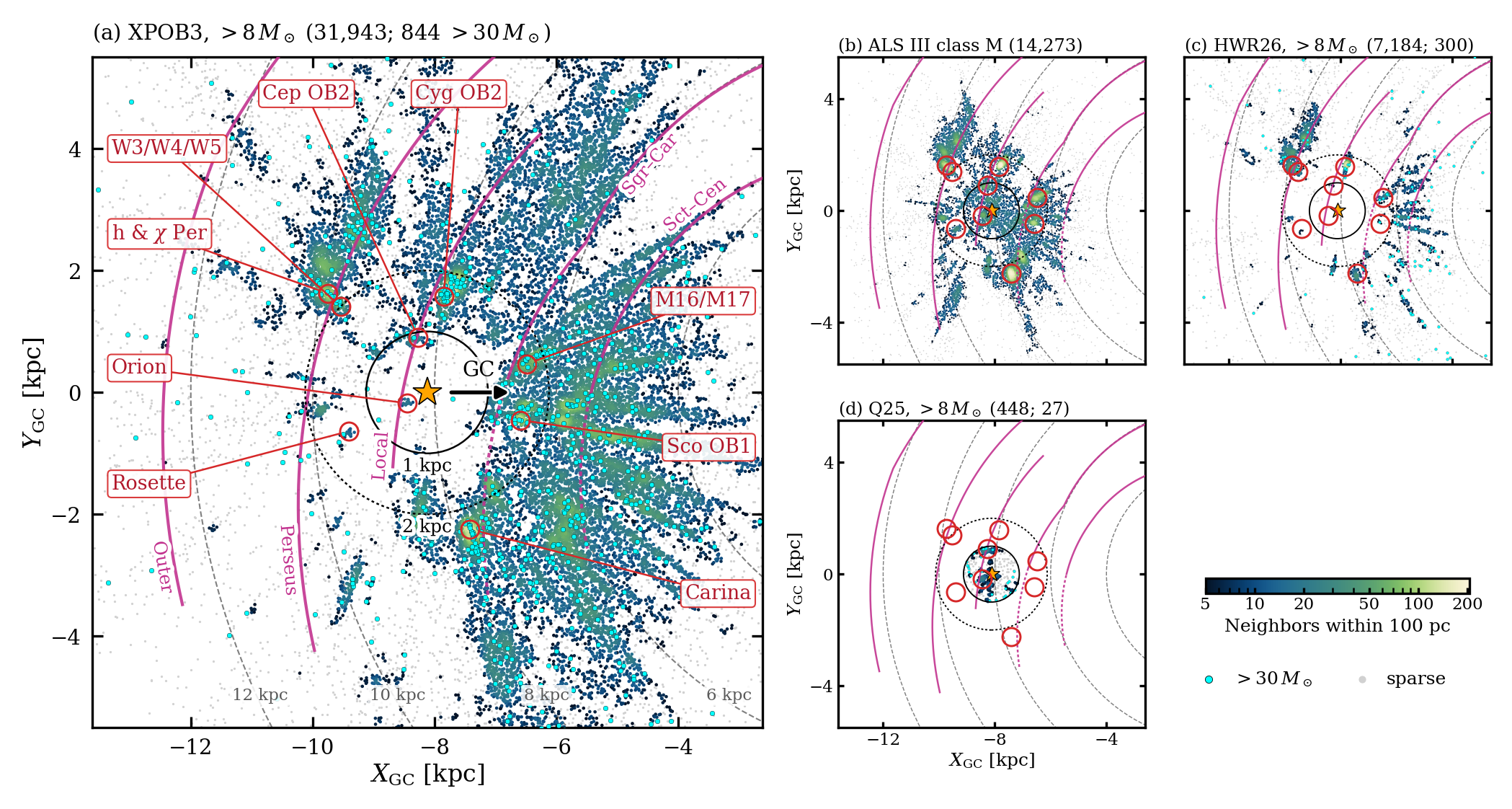}
    \caption{Face-on maps of stars more massive than 8\,$M_\odot$ and hotter than 18\,kK for four samples, in Galactocentric coordinates: (a) \cat\ (this work); (b) ALS III class M; (c) \citetalias{Rix2026}; (d) \citetalias{Quintana2025}. ALS III gives no masses or temperatures, so (b) has neither cut. Cyan points are stars above 30\,$M_\odot$, and the panel titles give counts. The solid black circle is 1\,kpc from the Sun (dotted circle 2\,kpc). Points are colored by the number of neighbors within 100\,pc in the plane, and stars below the color scale are light gray. The Sun is the orange star, the arrow points to the Galactic center, and dashed circles are Galactocentric radii. Red circles mark star-forming complexes at their Gaia cluster distances, labeled in (a). Magenta lines are the spiral arms of \citet{Reid2019}, dotted where extrapolated. All panels share one color scale (bottom right).}
    \label{fig:faceon-massive}
    \vspace{0.3em}
    \begin{minipage}[t]{0.485\textwidth}
    \includegraphics[width=\linewidth]{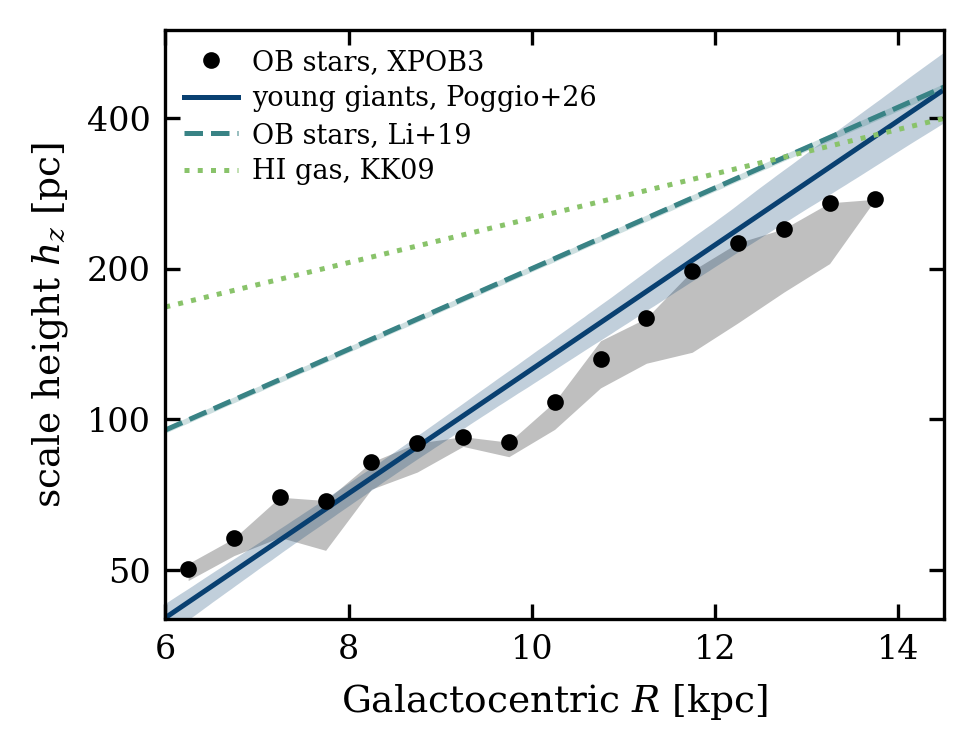}
    \caption{Vertical scale height $h_z$ against Galactocentric radius $R$ for catalog stars with $\plxsnr>5$ (black points), after removing the warp. The gray band spans our catalog, up to $\plxsnr>10$, with $T_{\rm eff}>15$\,kK and $p_{\rm OB}>0.9$. Lines show flaring disk models for three tracers: young giants (solid; \citealt{Poggio2026}), OB stars (dashed; \citealt{Li2019}) and H\,{\sc i} gas (dotted; \citealt{Kalberla2009}). Shaded bands around models are 1$\sigma$ uncertainties.}
    \label{fig:flaring}
    \end{minipage}\hfill
    \begin{minipage}[t]{0.485\textwidth}
    \includegraphics[width=\linewidth]{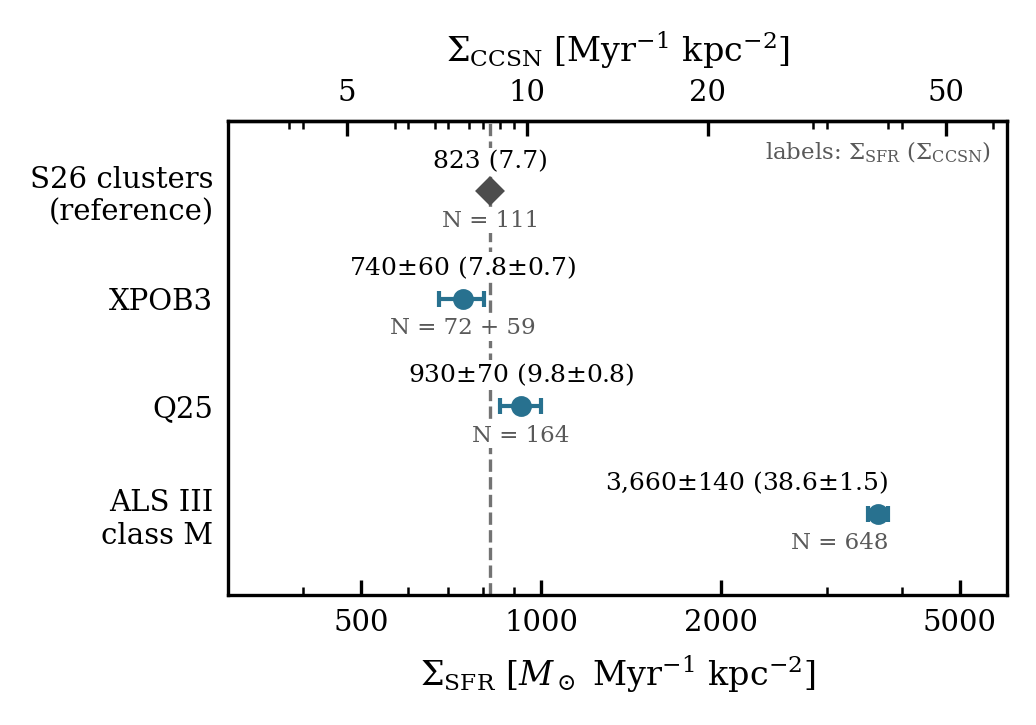}
    \caption{Star formation and core-collapse supernova rates in the 1\,kpc cube around the Sun ($|X|,|Y|,|Z|\le0.5$\,kpc). S26: the 40\,Myr mean of the \citet{Swiggum2026} cluster reconstruction, with their $N$ living synthetic stars, also the dashed line. Other rows: $N$ stars above 8\,$M_\odot$, converted for a constant SFR as in S26, $\Sigma_{\rm SFR}=N/(A\,C_{\rm alive})$ with $A=1$\,kpc$^2$ and $C_{\rm alive}=0.17713$\,Myr\,$M_\odot^{-1}$, and $\Sigma_{\rm CCSN}=0.01054\,M_\odot^{-1}\,\Sigma_{\rm SFR}$ (top axis). \cat: 72 catalog stars plus 59 \citetalias{Quintana2025} stars that have no Gaia XP or no Gaia DR3 entry, with their \citetalias{Quintana2025} masses. Errors are Poisson. Rates are rounded to 10\,$M_\odot$\,Myr$^{-1}$\,kpc$^{-2}$ (0.1 for $\Sigma_{\rm CCSN}$); S26 values are as published.}
    \label{fig:sfr}
    \end{minipage}
\end{figure*}

Figure~\ref{fig:faceon-massive} shows \nNmassEightHot\ catalog stars with single-star masses above 8\,$M_\odot$ and hotter than 18\,kK:\footnote{Approximately the coolest MS $T_{\rm eff}$ of an 8\,$M_\odot$ MIST star.} candidate progenitors of core-collapse supernovae (CCSNe). Massive stars (Figure~\ref{fig:faceon-massive}a) are concentrated in known OB associations and star-forming complexes \citep{Wright2020} along spiral arms, as traced by masers \citep{Reid2019} and young Gaia stars \citep{Zari2021, Poggio2021}. These include: the Local arm (Cygnus, Cepheus and Orion), the Perseus arm ($h$/$\chi$ Persei and W3/W4/W5), and the Sagittarius--Carina arm (M16/M17, Sco OB1 and Carina). Behind $A_V\approx\nCarFarAV$\,mag of dust, we also trace the Sagittarius--Carina arm beyond Carina, \nCarFarDlo--\nCarFarDhi\,kpc away, with \nCarFarRatio$\times$ more massive stars there than ALS III or \citetalias{Rix2026}. Optical spectroscopic surveys do not currently go this deep: these stars enter our catalog because we fit their extinction with XP. Their parallaxes are weak: \nCarFarWeak\ have $\plxsnr<5$, so their distances depend on our prior (Sections~\ref{sec:val-dist} and~\ref{sec:limitations}, item k). Distance errors `streak' groups along sightlines. We compare with three other samples of massive stars: ALS III class M, \citetalias{Rix2026} and \citetalias{Quintana2025}.  Within 4\,kpc in the plane, \cat\ has \nNfaceMassFour, ALS III \nNfaceMassALSFour\ and \citetalias{Rix2026} \nNfaceMassHWRFour. Near the Sun the counts flip: within 1\,kpc, ALS III has \nNfaceMassALSOne, \citetalias{Quintana2025} \nNfaceMassQOne\ and \cat\ \nNfaceMassOne. ALS III class M corresponds to stars above a 20\,kK track in the Gaia CMD, a photometric proxy for massive stars, which is generous. Of its class M stars within 1\,kpc, \citetalias{Quintana2025} places only \nFfaceALSOneQ\ above 8\,$M_\odot$, and we place \nFfaceALSOneCat. We have fewer massive stars near the Sun than \citetalias{Quintana2025}, largely because \nFfaceQNotFit\ of theirs above 8\,$M_\odot$ are not in \cat: bright stars which lack XP (Section~\ref{sec:sfr}).

Our catalog reinforces that not all massive stars are in clusters \citep{Gies1987, deWit2005}. Between the dense complexes of Figure~\ref{fig:faceon-massive}a, many are in sparse groups, or alone. Most massive stars form in clusters and associations, but these are mostly unbound and disperse within tens of Myr \citep{Wright2020}. Whether some O stars form in isolation is debated \citep{Lamb2010, Gvaramadze2012}, because isolated O-stars can be ejected. Indeed, binaries can eject massive stars: when the primary star explodes, most massive binaries are disrupted, and the companion wanders off as a slow `walkaway', or, rarely, as a fast runaway. \citet{Renzo2019} predict that $\sim$10\% of massive stars are walkaways, but only $\sim$0.5\% are runaways. With proper motions and RVS radial velocities from the recently released Gaia DR4, \cat\ could test this prediction across several kpc, for massive stars far from known clusters.

\subsection{Disk flaring}\label{sec:flaring}

The young disk, as traced by \cat, thickens outward (Figure~\ref{fig:flaring}). We measure the vertical scale height $h_z$ of stars with $\plxsnr>5$ in 0.5\,kpc bins of Galactocentric radius $R$. To separate flare from warp, we subtract the median height $z$. We then take half the 1$\sigma$ range of $z$ and divide by $\ln(1/0.32)$, which gives $h_z$ for an exponential profile. Out to $R\approx14$\,kpc, we agree with \citet{Poggio2026}, who fit young giants. The flare of OB stars from \citet{Li2019} starts thicker, and rises more slowly \citep[see also][]{Yu2021}. The H\,{\sc i} layer \citep{Kalberla2009} is even thicker and flares even slower, but traces the gas, not the stars. Our scale heights may be biased by dust in the midplane, and by changes of the warp with azimuth within radial bins.

\subsection{Local star formation and core-collapse supernova rates}\label{sec:sfr}

Stars more massive than 8\,$M_\odot$ live less than $\sim$40\,Myr \citep{Choi2016} and explode as CCSNe \citep{Smartt2009}. Their number measures the recent star formation rate (SFR) and the CCSNe rate. \citet{Swiggum2026} reconstructed both from ages and masses of young Gaia clusters. In the 1\,kpc cube around the Sun, they find a mean SFR of 823\,$M_\odot$\,Myr$^{-1}$ and 7.7 CCSNe\,Myr$^{-1}$ over the past 40\,Myr. They also converted counts of massive stars into steady-state rates, $\Sigma_{\rm SFR}=N/(A\,C_{\rm alive})$, where $N$ stars above 8\,$M_\odot$ occupy a projected area $A$, and $C_{\rm alive}=0.177$\,Myr\,$M_\odot^{-1}$ is the lifetime-weighted Kroupa IMF above 8\,$M_\odot$. The CCSN rate is $\Sigma_{\rm CCSN}=0.01054\,M_\odot^{-1}\,\Sigma_{\rm SFR}$. We apply the same conversion to the same cube, which reproduces their published values for \citetalias{Quintana2025} and ALS III (Figure~\ref{fig:sfr}).

The cube holds \nNcubeCat\ catalog stars above 8\,$M_\odot$, but the brightest massive stars cannot enter the catalog. Of the \nNcubeQ\ \citetalias{Quintana2025} stars above 8\,$M_\odot$ in the cube, \nNcubeQnoXP\ have no XP or no Gaia DR3 entry. When accounting for these stars, with their \citetalias{Quintana2025} masses, we obtain $\Sigma_{\rm SFR}=\nSFRcubeCatXP\pm\neSFRcubeCatXP\,M_\odot$\,Myr$^{-1}$\,kpc$^{-2}$ and $\Sigma_{\rm CCSN}=\nCCSNcubeCatXP\pm\neCCSNcubeCatXP$\,Myr$^{-1}$\,kpc$^{-2}$. With \cat\ alone, $\Sigma_{\rm SFR}=\nSFRcubeCat\pm\neSFRcubeCat\,M_\odot$\,Myr$^{-1}$\,kpc$^{-2}$, \nSFRcubeCatRatio$\times$ the cluster value. These rates also assume a constant SFR over the last $\sim$40\,Myr, whereas the recent star formation history of the disk may not be constant \citep{Zari2023}. Within these systematics, we are consistent with \citet{Swiggum2026}, and to a slightly lesser extent with \citetalias{Quintana2025}. In contrast, ALS III class M is \nSFRcubeALSRatio$\times$ the cluster value, as in \citet{Swiggum2026}. 

\subsection{Nearby OB associations}\label{sec:nearby}

\begin{figure*}[t!]   %
    \centering
    \includegraphics[width=\linewidth]{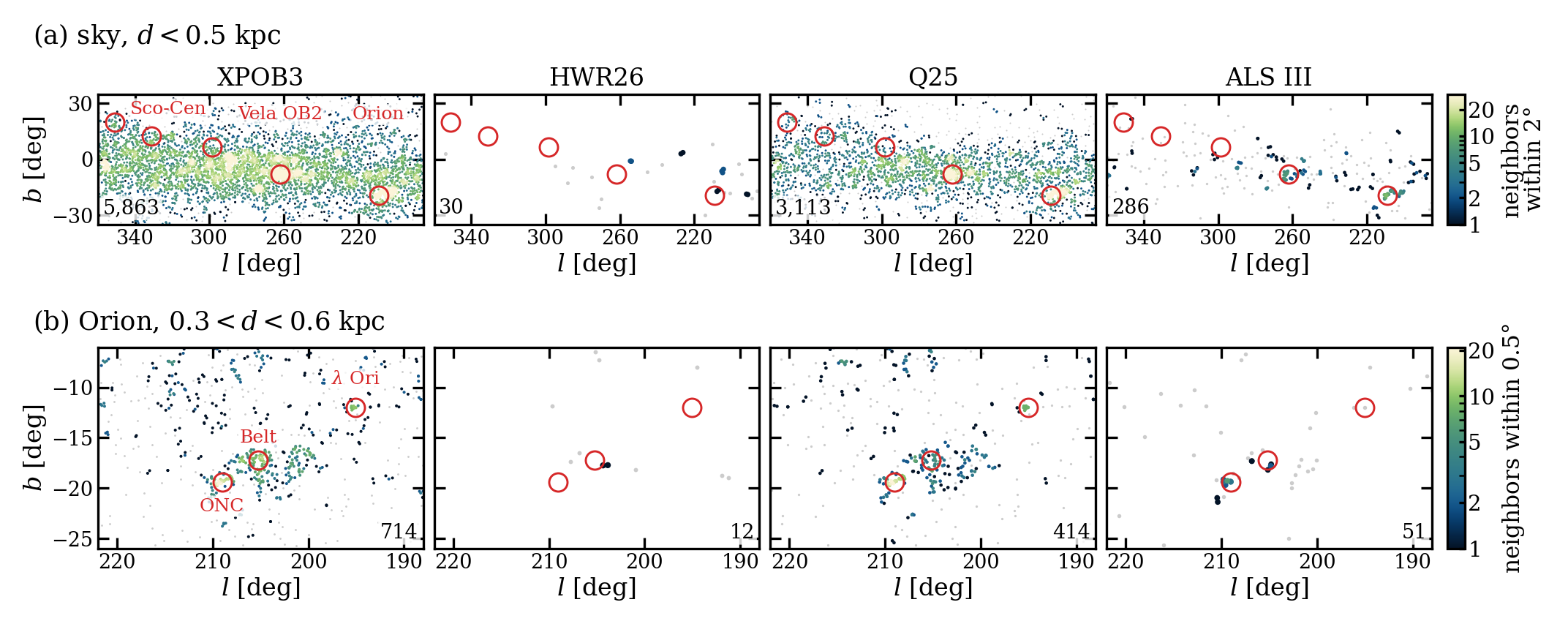}
    \caption{OB stars near the Sun in four samples, one per column: \cat\ (this work), \citetalias{Rix2026}, \citetalias{Quintana2025}, and ALS III class M (Section~\ref{sec:galaxy}). Each panel gives the number of plotted stars. (a) Sky positions of the stars within 0.5\,kpc of the Sun. Red circles mark Orion, Vela OB2 and the Sco-Cen subgroups US, UCL and LCC \citep{deZeeuw1999}. (b) Orion on the sky, for stars at 0.3--0.6\,kpc. The ONC, the Belt and $\lambda$~Ori are marked. Circles mark positions only. Points are colored by number of sample neighbors: within $2\degree$ on sky in (a) and within $0.5\degree$ in (b).}
    \label{fig:catalog-maps}
\end{figure*}

OB stars within 0.5\,kpc drive feedback that shapes the local interstellar medium. For example, supernovae in Sco-Cen carved out the Local Bubble, and star-forming complexes near the Sun trace its surface \citep{Zucker2022}. With distances, a complete OB census places these sources in 3D next to the clouds traced by dust maps. Figure~\ref{fig:catalog-maps} compares the stars within 0.5\,kpc in our catalog, and three other OB-type samples, to nearby OB associations. Each sample defines OB-type differently, so counts reflect magnitude limits and selection. \citetalias{Rix2026} has only \nNmapHalfkpcR\ stars within 0.5\,kpc. \citetalias{Quintana2025} is an all-sky 1\,kpc photometric census. Within 0.5\,kpc it contains \nNmapHalfkpcQ\ stars and shows Orion, Vela OB2 and the Sco-Cen chain, like our catalog. We count $\sim$2$\times$, mostly because \citetalias{Quintana2025} $T_{\rm eff}$ are cooler near 10\,kK. ALS III class M is the sparsest, with \nNmapHalfkpcALS\ stars within 0.5\,kpc. In Orion, ALS III has \nNmapOriALS\ stars, against \nNmapOriCat\ in \cat\ and \nNmapOriQ\ in \citetalias{Quintana2025}.

\subsection{Galactic stripped stars}\label{sec:stripped}

Some massive stars lose their hydrogen envelopes through binary interaction, commonly referred to as stripped stars \citep{Gotberg2018}. While a population of ``intermediate mass'' helium stars (with current masses of $\sim$2--8 $M_\odot$; thought to be formed from stars with initial masses between $\sim$8--20 $M_\odot$) was recently discovered in the Magellanic Clouds \citep{Drout2023,Gotberg2023}, a similar Galactic population remains elusive, although individual objects have been found \citep[e.g.,][]{MullerHorn2026}. However, such systems should be in \cat.
In particular, the stripped star models of \cite{Gotberg2018} span $M_G$ from \nSSmgFaint\ to \nSSmgBright, and those bright enough to be in our catalog are more massive than \nSSmassCut\,$M_\odot$. Their $(\BPRP)_0$ range from \nSScolBlue\ to \nSScolRed, so they easily pass our color cut. Second, while many stripped stars should orbit MS companions that outshine them in the optical \citep[e.g.][]{Hovis-Afflerbach2025,Ludwig2026}, these binaries should also enter our catalog since the companion is expected to be OB-type. 

However, we emphasize that a stripped star that dominates the optical light of its system is bluer than our templates, and several mag fainter than a MS star of its color, \emph{so no template in this current work can match its XP and distance.} In \cat, a stripped star should be a hot star below the ZAMS, with a $T_{\rm eff}$ lower limit. At fixed color, stripped star models bright enough to enter \cat\ are $\sim$\nSSzamsGap\,mag below the ZAMS, so only applying a distance \nSSzamsDist$\times$ too large could hide them in the MS. We also note that at solar-metallicity stripped stars more massive than \nSSnearMass\,$M_\odot$ are slightly redder and lie within \nSSnearGap\,mag of the ZAMS, due to stronger wind emission lines. Overall, while \cat\ can serve as the parent population for a future Galactic stripped star search, we emphasize that extracting them from the catalog and deriving accurate physical parameters will require follow-up work using additional templates and ancillary information from e.g. Gaia DR4.

Hot subdwarfs (with masses $\lesssim$ 1 M$_\odot$) are far more numerous than intermediate-mass stripped stars \citep{Heber2016, Culpan2022}. However, our preselection removes most of them: hot subdwarfs have $M_G$ around \nSSsdMGlo\ to \nSSsdMGhi. Indeed, \cat\ contains only \nCulpanCand\ of \nCulpanCandAll\ hot subluminous star candidates from \citet{Culpan2022}. Most of those found within the catalog have weak parallaxes (\nCulpanCandWeak\ at $\plxsnr<5$) whose corresponding distances are prior dominated (Section~\ref{sec:sample-fit}). All of them pass our fit quality cut (Section~\ref{sec:cut}). \citet{Culpan2022} selected them as blue stars below the MS, where a stripped star dominating the optical flux should also appear, so they provide a means to test if we should find stripped stars. We find that they are detectable: \nCulpanCandIsl\ lie below the ZAMS, and their $T_{\rm eff}$ within \cat\ are lower limits \nCulpanLimRatio$\times$ more often. $T_{\rm eff}$ lower limits identify the hottest subdwarfs: \nCulpanSdOLim\ of known sdO stars, but only \nCulpanSdBLim\ of sdB stars, in \cat. Stripped stars, which can be hotter, should be similar. After removing \citet{Culpan2022} sources, we find \nSSCand\ stars more than 0.5\,dex below the ZAMS (Section~\ref{sec:hrd}), or with $T_{\rm eff}$ lower limits and $M_{G,0}>$\,\nSSmgBright: stripped star candidates.

%% file: v2/summary.tex
\section{Summary}\label{sec:summary}

We have presented \cat: a catalog of \NOB\ OB-type stars in the Galactic Disk, based on Gaia DR3 XP spectrophotometry, parallaxes and 3D dust maps. Our main takeaways are as follows:
\begin{enumerate}
    \item \textbf{Method.} We fit XP with  empirical templates: the mean XP of MS stars in dereddened CMD cells. Priors on distance come from parallax, and priors on extinction from 3D dust maps. 
   \item \textbf{Catalog.} \cat\ reaches $G=17.65$ and is \nratioR$\times$ bigger than the largest spectroscopic sample of Galactic OB stars. The typical star is \nmedD\,kpc away, behind $A_V=\nmedAV$\,mag, and \nfracBeyondTwo\ lie beyond 2\,kpc, where photometry alone cannot detect OB stars. Dust maps predict extinction, and XP corrects it. A star is OB-type if its Gaia color, dereddened with fitted extinction, is bluer than a 10\,kK star, with a $p_{\rm OB}$ probability.
   \item \textbf{Purity and completeness.} Every cut is Gaia's or our own. Above 12\,kK, \cat\ is \nPurVtRTwelve\ pure and \nCompReligMidHot\ complete relative to \citetalias{Rix2026}, and it contains \nCompQelig\ of the \citetalias{Quintana2025} OB stars that could enter it. Disagreements concentrate at the 10\,kK boundary.
   \item \textbf{Stellar parameters.} For each star we give $A_V$, distance, $T_{\rm eff}$, luminosity, mass and age, with uncertainties. Below 17.8\,kK, our $T_{\rm eff}$ agree with \citetalias{Rix2026} and LAMOST to \nTeffAgreeK\,kK in the median, and our extinctions agree with \citetalias{Rix2026} to \nAVagree. Above 18\,kK, where XP changes little with $T_{\rm eff}$, we scatter more.
   \item \textbf{Science.} \cat\ traces massive stars behind $A_V\approx\nCarFarAV$\,mag, the flaring of the young disk, a local star formation rate consistent with young clusters, and nearby OB associations. It is also a parent sample for a Galactic stripped star search (Section~\ref{sec:science}).
   \item \textbf{Binarity.} An OB binary can mimic a single brighter star in XP, even with perfect templates. Binaries leave the color and extinction almost unchanged, so our sample is robust to binarity. Still, binaries bias single-star $L$ by up to $+0.30$\,dex. OB binaries are difficult to detect with XP, so our binary flags mostly catch late-B stars, where binaries differ more from single stars.
\end{enumerate}

We consider a few avenues for future work. First, we identified \Nnewweak\ candidates with $\plxsnr\le2$, out to 20\,kpc, which require distance and extinction priors for weak parallaxes (Section~\ref{sec:requery}). Gaia DR4 was released in December 2026, after our analysis, and sharpens parallaxes beyond 2\,kpc. Our pipeline builds templates and errors from XP, so it does not require new spectroscopy or retraining, and our dust map correction and validation samples carry over directly. The single-star fit takes $\sim$\nRunHoursSS\,h on one GPU, and the binary fit $\sim$\nRunHoursBin\,h. We will apply our method to DR4, to reach OB stars at fainter magnitudes and find binaries hidden in DR3, with new time-series data in DR4. Finally, stripped stars more massive than \nSSmassCut\,$M_\odot$ should pass our selection (Section~\ref{sec:stripped}). Discovering the Galactic population of stripped stars was the original motivation of this catalog, and we will search for them in future work by incorporating XP models of stripped stars. The code is available at \xpobgit, and the catalog on Zenodo (\xpobdoi).

%% file: v2/appendix.tex
\section{Dust map correction}\label{app:dust}

\begin{figure*}[t!]
    \centering
    \includegraphics[width=\linewidth]{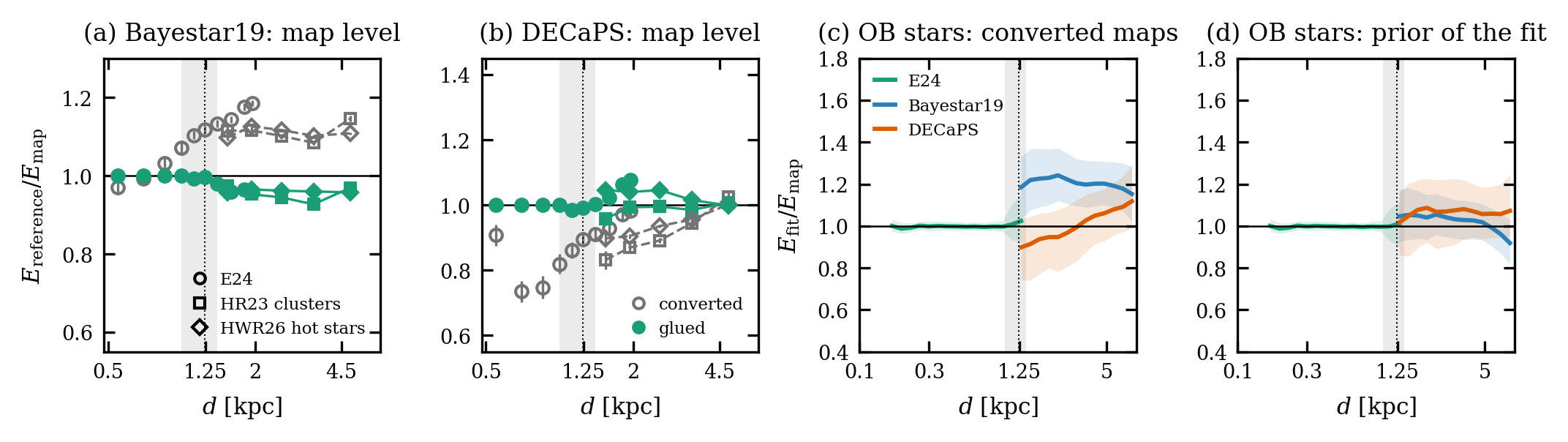}
    \caption{Corrected dust maps. (a, b) Map extinction against distance, for Bayestar19 and DECaPS, for the converted maps (open gray) and the corrected fit prior, glued with \eqref{eq:glue}. References: \citetalias{Edenhofer2024} (circles), \citet{HuntReffert2023} clusters (squares) and \citetalias{Rix2026} hot stars (diamonds). The gray band marks the blend range (1.0--1.4\,kpc), and the dotted line is the \citetalias{Edenhofer2024} edge. (c, d) Median ratio of fitted to prior extinction of OB-types against distance, with the converted maps (c) and the fit prior (d); bands are interquartile ranges.}
    \label{fig:dust-glue}
\end{figure*}

\begin{figure*}[t!]
    \centering
    \includegraphics[width=\linewidth]{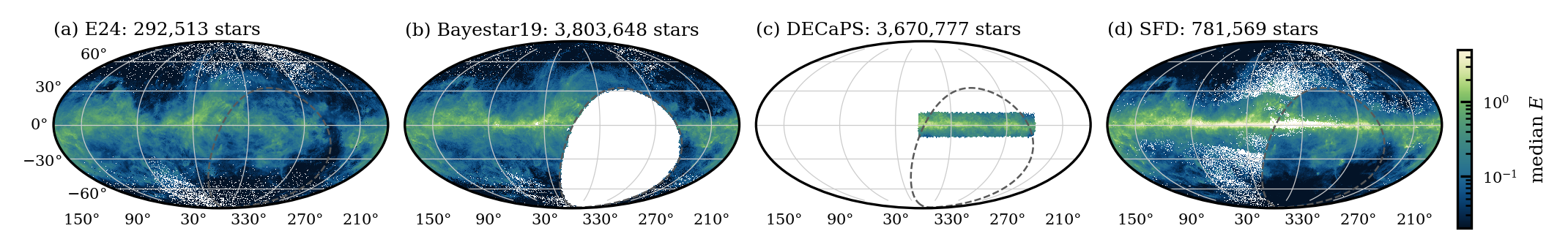}
    \caption{Sky coverage of the dust maps in Galactic coordinates. Each panel shows queried sources with extinction priors from that map, as the median converted extinction. Panel titles give the number of the \Nfitall\ preselected stars that use each map (Section~\ref{sec:fitsample}): \citetalias{Edenhofer2024} from 69\,pc to 1.25\,kpc, Bayestar19 or DECaPS beyond, and SFD without a 3D map; \nNoMapStars\ stars within 69\,pc have $E_{\rm m}=0$. In map units, $E_{\rm m}$ is $E_{\rm Ed}$, $0.986\,E_{\rm B19}$, $1.195\,E_{\rm DC}$ and $0.986\,E_{\rm SFD}$; the factors convert to \citetalias{Zhang2023} through $A_V$, and Bayestar19 and DECaPS are then corrected with \eqref{eq:glue}. The dashed line marks declination $-30\degree$, the southern limit of Bayestar19.}
    \label{fig:dust-maps}
\end{figure*}

Here, we derive the glued dust map prior of Section~\ref{sec:ext-maps}: the scale of \eqref{eq:glue}, the seam factor $c_{\rm m}(E)$ and the blend over 1.0--1.4\,kpc. Table~\ref{tab:glue} lists the coefficients, Figure~\ref{fig:dust-glue} shows the result, and Figure~\ref{fig:dust-maps} shows sources per map.

\paragraph{Map choice.} We read maps at the median parallax distance (Section~\ref{sec:distances}). Beyond 1.25\,kpc, we use Bayestar19 where reliable and converged, else DECaPS where also not infilled, else SFD. For \citetalias{Edenhofer2024}, we use the sample mean and standard deviation.

\paragraph{Map comparison.} \citetalias{Edenhofer2024} fixes $s_{\rm m}$ at 1.25 and 2.0\,kpc. We query all maps on \nGlueNsight\ sightlines, toward fit sample stars on a uniform sky grid, at 21 distances from 0.15--8\,kpc. \citetalias{Edenhofer2024} ends at 1.25\,kpc, but their low-resolution map reaches 2\,kpc, which we use as a reference. At each distance, $s_{\rm m}$ is the median ratio of \citetalias{Edenhofer2024} to the converted map, with sightlines weighted to fit sample latitudes. We use only $E_{\rm m}<0.8$. Above it, the median ratio depends on binning, because any two maps scatter by \nGlueLnScat\ in $\ln E$.

\paragraph{Beyond 2\,kpc.} \citetalias{Edenhofer2024} does not go beyond 2\,kpc. Bayestar19 and DECaPS overlap at $l=239\degree$--$270\degree$ and near the Galactic center. There, between 2.2 and 4\,kpc, the DECaPS scale rises by a factor \nGlueDecRise\ relative to Bayestar19. With the glued Bayestar19 as the reference, this ratio sets the DECaPS scale at 4.5\,kpc.

\paragraph{External references.} Two references determine how \eqref{eq:glue} depends on distance beyond 2\,kpc and on $E_{\rm m}$: isochrone extinctions of \nGlueNcl\ open clusters \citep{HuntReffert2023} and $A_V$ of \nGlueNrix\ hot stars from \citetalias{Rix2026}. We tether each reference to \citetalias{Edenhofer2024} inside 1.25\,kpc and use a free normalization in the fit. Thus, these references set the shape of \eqref{eq:glue}, whereas the maps set the scale. The fitted normalizations are effectively unity (Table~\ref{tab:glue}), in agreement.

\paragraph{Saturation and latitude.} The last factor of \eqref{eq:glue} makes the prior saturate: $E_{\rm map}\approx E_{\rm m}$ at low extinction and approaches $E_{c,{\rm m}}$ at high extinction, more sharply for larger $n_{\rm m}$. First, a map value is a noisy estimate of $E$ for one star, so stars with a high map $E$ have lower true $E$ on average. Second, behind $E\gtrsim2$, only very luminous stars are bright enough for XP, so stars we fit there are biased toward lower $E$. For Bayestar19, the turnover is gradual ($n_{\rm m}=1$). For DECaPS, it is sharp ($n_{\rm m}=6$): $E_{\rm map}$ follows the map up to $E_{\rm m}\approx1.5$ and stays near 2 above $E_{\rm m}\approx2.5$. DECaPS also requires a scale that grows from the plane to $|b|=8\degree$: $\beta_{\rm m}$. SFD bounds the extinction of a star from above, so we saturate it exponentially, at a level $E_c(d)$ that rises with distance (Table~\ref{tab:glue}):
\begin{equation}
    E_{\rm map}=E_c(d)\left[1-\exp\left(-E_{\rm m}/E_c(d)\right)\right],
    \label{eq:sfd-sat}
\end{equation}
where $E_{\rm m}$ is the converted SFD value.

\paragraph{The seam.} At the edge of \citetalias{Edenhofer2024}, Eq. \ref{eq:glue} without $c_{\rm m}$ leaves a residual. On the same sightlines, the glued Bayestar19 is \nSeamResLow\ low at $E=0.5$--1.5 and \nSeamResHigh\ high at $E<0.2$. The factor $c_{\rm m}(E)$ is the median ratio of \citetalias{Edenhofer2024} to the glued map at 1.0--1.25\,kpc, as a function of the glued extinction per sky pixel, fading to one at 2\,kpc through $f(d)$ of \eqref{eq:glue}.

\paragraph{Prior width.} The scatter about \eqref{eq:glue} sets the prior width. $\sigma_E$ adds $f_{\rm m}E_{\rm map}$ in quadrature to $\sigma_{\rm map}$, the standard deviation of the map posterior, scaled by $E_{\rm map}/E_{\rm m}$ (Table~\ref{tab:glue}). Beyond uncertainties, cluster extinctions scatter by \nGlueScatClB\ around the glued Bayestar19 and by \nGlueScatClD\ around DECaPS, and hot stars scatter by \nGlueScatStB\ and \nGlueScatStD. We adopt $f_{\rm m}$ between the two. For \citetalias{Edenhofer2024}, $f_{\rm m}$ is 0.02, rising to 0.10 between $E_{\rm map}=0.65$ and 2.

\paragraph{Result.} With the glued, corrected and blended prior, the extinction discontinuity at 1.25\,kpc is effectively gone, in every bin of extinction (Figure~\ref{fig:dust-glue}a,b). The fitted extinctions of OB stars follow the prior on every map, without jumps at the seam (Figure~\ref{fig:dust-glue}c,d). Two small differences remain: a larger Bayestar19 scale toward $l=120\degree$--$150\degree$ (Section~\ref{sec:limitations}), and clusters and \citetalias{Rix2026} stars prefer a Bayestar19 scale \nGlueRefDiff\ lower than \citetalias{Edenhofer2024}. We adopt the scale of \citetalias{Edenhofer2024}.

\input{figures/p1_tab_dust_glue.tex}

\section{The covariance of the likelihood}\label{app:covariance}

\begin{figure*}[p]   %
    \centering
    \includegraphics[width=\linewidth]{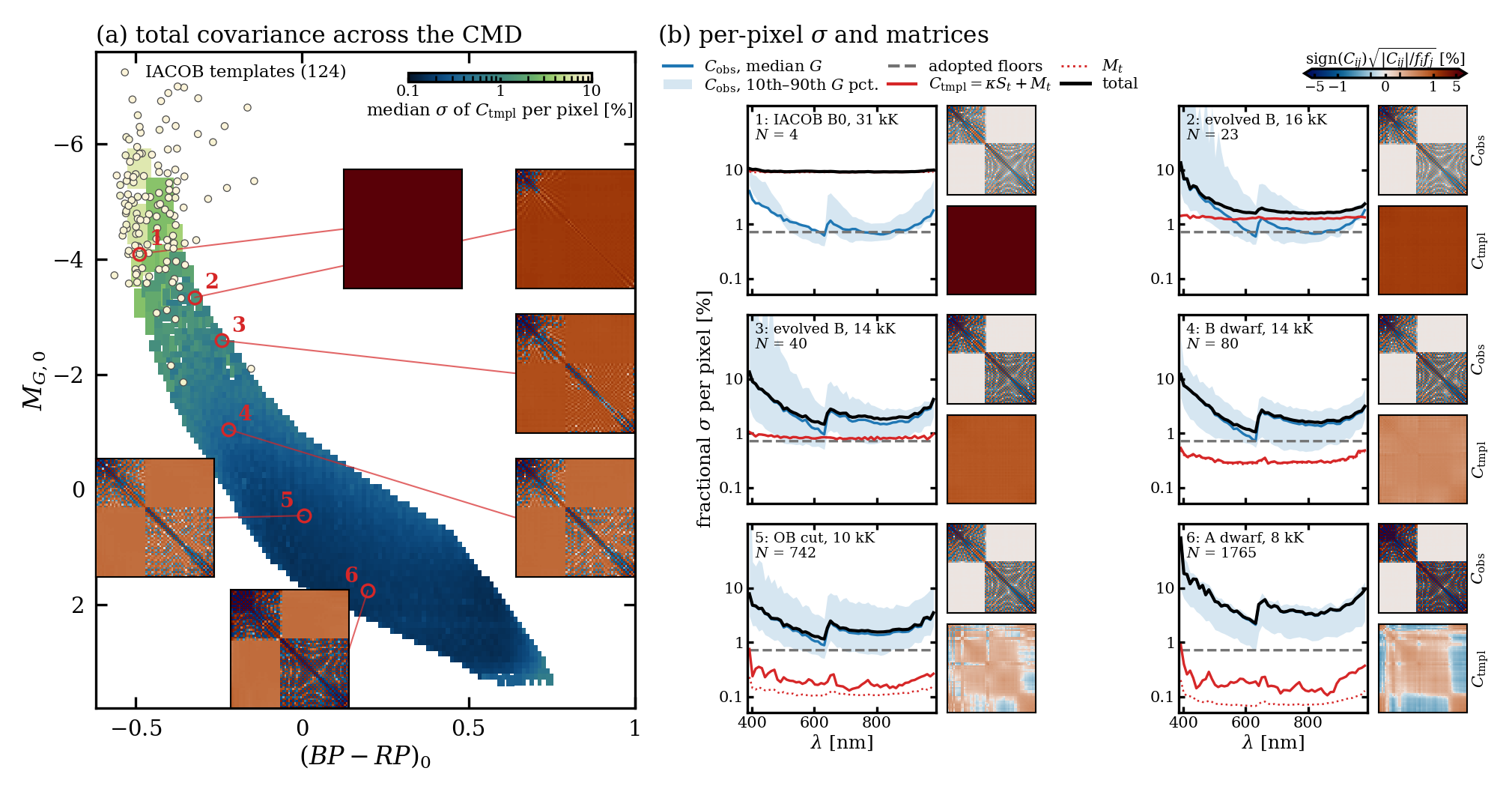}
    \caption{The covariance of the likelihood across the CMD. Matrices show $\mathrm{sign}(C_{ij})\sqrt{|C_{ij}|/f_if_j}$ in percent, with $f_i$ the flux in pixel $i$, on one color scale, linear below 0.1\% and logarithmic above. (a) Empirical templates in the dereddened CMD, colored by median fractional error per pixel, and the IACOB templates (circles). Six templates are marked, numbered as in (b) and connected to insets showing total covariance of a typical star. (b) For each marked template: the fractional error per pixel of each term, with the $\mathbf{C}_{\rm obs}$ (top) and $\mathbf{C}_{\rm tmpl}$ (bottom) matrices beside it. $\mathbf{C}_{\rm obs}$ comes from a star at the median $G$ (solid line and matrix), and shading spans 10th to 90th percentile of $G$. The dashed line marks the adopted floors, $\mathbf{C}_{\rm sys}$, the same for every star. The template term is $\kappa\mathbf{S}_t+\mathbf{M}_t$, the dotted line is $\mathbf{M}_t$, and $N$ is the number of members.}
    \label{fig:covariance}
    \vspace{8pt}   %
    \includegraphics[width=\linewidth]{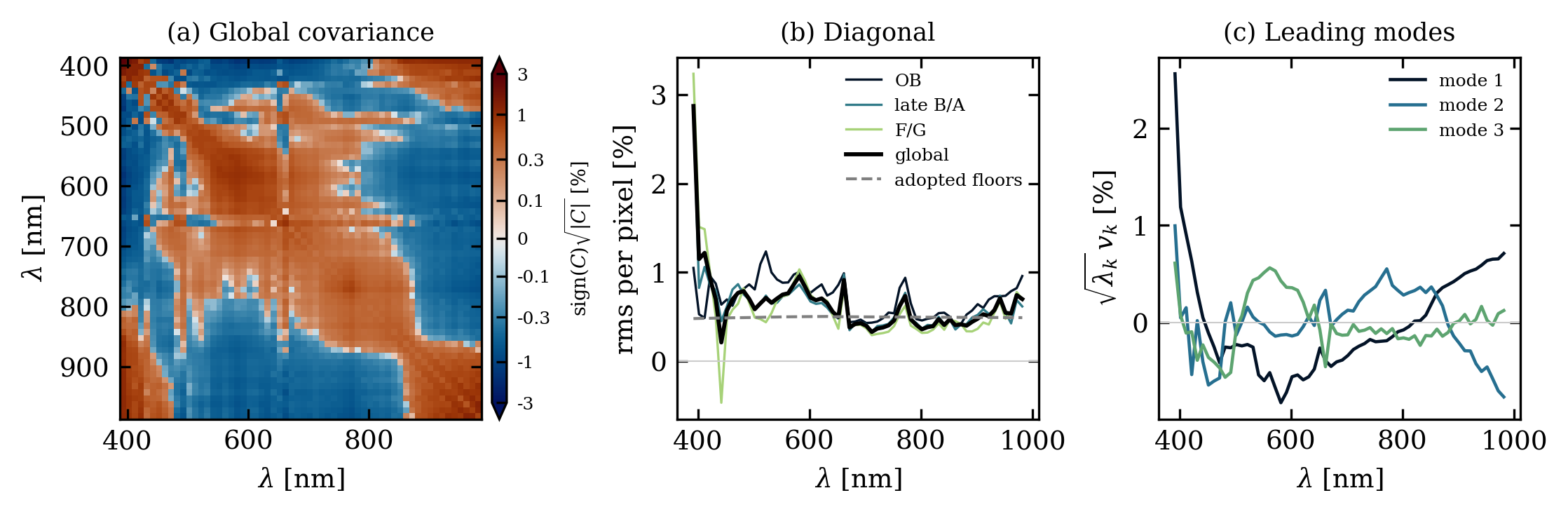}
    \caption{The global XP covariance, learned from \nGcovN\ held-out template members: the covariance of their fractional residuals beyond what $\mathbf{C}_{\rm obs}$ and $\mathbf{C}_{\rm tmpl}$ can explain. (a) The matrix, as $\mathrm{sign}(C_{ij})\sqrt{|C_{ij}|}$ in percent, linear below 0.1\% and logarithmic above, with pixels running from 392\,nm to 982\,nm. (b) rms per pixel, over all spectral types (black) and colored for individual spectral types, with adopted floors (dashed). The rms is signed: negative where covariance exceeds residual scatter. (c) Three leading modes, $\sqrt{\lambda_k}\,\bm{v}_k$, with eigenvalue $\lambda_k$ and eigenvector $\bm{v}_k$.}
    \label{fig:global-cov}
\end{figure*}

The likelihood of \eqref{eq:model} is Gaussian, with covariance
\begin{equation}
    \mathbf{C}_t=\mathbf{C}_{\rm obs}+\mathbf{C}_{\rm sys}+\mathbf{C}_{\rm tmpl}
    \label{eq:ct}
\end{equation}
for template $t$ (Figure~\ref{fig:covariance}). $\mathbf{C}_{\rm obs}$ is the coefficient covariance, propagated to the 60 pixels (Section~\ref{sec:xp}). For a typical OB star it is \nCovXPmed\% per pixel, largest at the blue end. $\mathbf{C}_{\rm sys}$ contains the calibration floors of \citet{Li2025}, which exceed $\mathbf{C}_{\rm obs}$ only for bright stars.

The template term is $\mathbf{C}_{\rm tmpl}$ of \eqref{eq:ctmpl}, where $\mathbf{D}$ is the diagonal model flux. $\mathbf{S}_t$ is the intrinsic scatter of the members. $\mathbf{M}_t$ is the mean template covariance. A typical template, with \nCovNmemTyp\ members, adds \nCovTmplTyp\% per pixel. $\mathbf{C}_t$ is positive definite by construction: $\mathbf{C}_{\rm obs}$ passes a Cholesky test, and we clip $\mathbf{S}_t$ to be positive semi-definite. A template whose $\mathbf{C}_t$ still fails a Cholesky factorization gets no evidence. Sparser templates with $M_{G,0}<-4$ add \nCovTmplBright\%, but \nCovScaleShareBright\ of this is a common flux scale, which only relaxes brightness. We add 2\% per pixel to the IACOB templates: a regularizer against false O-types (Section~\ref{sec:params}). The function \texttt{xpob.templates.template\_at} returns the template and its $\mathbf{C}_{\rm tmpl}$ at any point in the dereddened CMD (Section~\ref{sec:catalog-columns}). 

\paragraph{Global covariance.} The adopted floors approximate calibration errors, which template members can actually measure (Figure~\ref{fig:global-cov}). We fit \nGcovN\ held-out template members (Section~\ref{sec:fit-model}), and take their fractional residuals from the best template. What $\mathbf{C}_{\rm obs}$ and $\mathbf{C}_{\rm tmpl}$ cannot explain is the global covariance. Its median rms per pixel, \nGcovDiag\%, is close to the \nGcovFloor\% of the floors of \citet{Li2025}, but its structure is \emph{very} different: a turtle-esque shape which peaks at the blue end of BP and lowers towards RP. We publish the matrix (\texttt{xpob3\_global\_cov.fits}), but do not use it in this work. Replacing $\mathbf{C}_{\rm sys}$ with it means recalibrating $\kappa$ and the binary thresholds, which we will do for Gaia DR4.

\section{Catalog columns}\label{app:columns}

Table~\ref{tab:columns} lists the columns of the catalog (\texttt{xpob3\_main.fits}) and the full table (\texttt{xpob3\_full.fits}). Stellar parameters come from the single star fit. $E$ are in \citetalias{Zhang2023} units ($A_V=2.779\,E$). Columns we could not derive for individual stars are empty.

\input{figures/p1_tab_columns_appendix_v2.tex}

%% file: figures/p1_tab_dust_glue.tex
\begin{table}[t!]
    \centering
    \caption{Coefficients that put Bayestar19 and DECaPS on the \citetalias{Edenhofer2024} extinction scale, following \eqref{eq:glue}.}
    \label{tab:glue}
    \begin{minipage}[c]{0.47\linewidth}
    \centering
    \begin{tabular}{lcc}
        \hline\hline
        Coefficient & Bayestar19 & DECaPS \\
        \hline
        Unit conversion, $E_{\rm m}/E_{\rm native}$ & 0.986 & 1.195 \\
        $s_{\rm m}$ at 1.25\,kpc & $1.24\pm0.01$ & $0.88\pm0.02$ \\
        $s_{\rm m}$ at 2.0\,kpc & $1.35\pm0.01$ & $0.88\pm0.02$ \\
        $s_{\rm m}$ at $\geq4.5$\,kpc & $1.35\pm0.01$ & $1.04\pm0.02$ \\
        $E_{c,{\rm m}}$ & $4.8\pm0.2$ & $2.0\pm0.1$ \\
        $n_{\rm m}$ & 1 & 6 \\
        $\beta_{\rm m}$ [deg$^{-1}$] & 0 & $0.018\pm0.004$ \\
        $f_{\rm m}$ (fractional prior width) & 0.15 & 0.18 \\
        $c_{\rm m}(E)$, range & 0.74--1.05 & 0.82--1.07 \\
        Check: glued / open clusters & $1.02\pm0.01$ & $1.00\pm0.02$ \\
        Check: glued / \citetalias{Rix2026} hot stars & $1.03\pm0.01$ & $0.99\pm0.01$ \\
        \hline
    \end{tabular}
    \end{minipage}\hfill
    \begin{minipage}[c]{0.50\linewidth}
    {\footnotesize\textsc{Note}---$E_{\rm map}=s_{\rm m}(d)\,[1+\beta_{\rm m}(\min(|b|,8\degree)-2\degree)]\,[1+(c_{\rm m}-1)\,f(d)]\,E_{\rm m}/[1+(E_{\rm m}/E_{c,{\rm m}})^{n_{\rm m}}]^{1/n_{\rm m}}$, with $E$ in \citetalias{Zhang2023} units ($A_V=2.779\,E$) and $E_{\rm m}$ the converted map value. $s_{\rm m}(d)$ is linear in $\log d$ between knots and constant outside. Prior width: $\sigma_E^2=(E_{\rm map}/E_{\rm m}\;\sigma_{\rm map})^2+(f_{\rm m}E_{\rm map})^2$. \citetalias{Edenhofer2024} is the reference ($E_{\rm map}=E_{\rm Ed}$). $c_{\rm m}$ is linear in $\log E$ between knots, with $E$ the glued extinction without $c_{\rm m}$. The $c_{\rm m}$ knots are on Zenodo. $f(d)$ is 1 within 1.25\,kpc and falls linearly in $\log d$ to 0 at 2\,kpc. Over 1.0--1.4\,kpc each star's prior is blended linearly in distance with \citetalias{Edenhofer2024}. SFD: $E_{\rm map}=E_c(d)\,[1-\exp(-0.986\,E_{\rm SFD}/E_c(d))]$, $E_c=0.75$, 1.20, 1.35, 1.50, 1.80 at 1.45, 1.90, 2.60, 3.50, 4.70\,kpc, linear in $\log d$ between knots and constant outside. Uncertainties bootstrap over sightlines, clusters and stars. The last two rows are a sanity check: fitted normalizations of open cluster \citep{HuntReffert2023} and \citetalias{Rix2026} hot star references, which set the shape of \eqref{eq:glue} but not its scale. A value of 1 means agreement with \citetalias{Edenhofer2024}.}
    \end{minipage}
\end{table}

%% file: figures/p1_tab_columns_appendix_v2.tex
\begin{deluxetable*}{lll}
\tabletypesize{\fontsize{6pt}{7pt}\selectfont}\def\arraystretch{0.9}
\tablecaption{Columns of the \cat\ catalog and full table.\label{tab:columns}}
\tablehead{\colhead{Column} & \colhead{Unit} & \colhead{Description}}
\startdata
\cutinhead{Identification and astrometry}
\texttt{source\_id} &  & \parbox[t]{0.74\textwidth}{Gaia DR3 source identifier\strut} \\
\texttt{RA\_ICRS}, \texttt{DE\_ICRS} & deg & \parbox[t]{0.74\textwidth}{Gaia DR3 position (epoch 2016.0)\strut} \\
\texttt{Gmag} & mag & \parbox[t]{0.74\textwidth}{Gaia DR3 $G$\strut} \\
\texttt{plx}, \texttt{e\_plx} & mas & \parbox[t]{0.74\textwidth}{Corrected parallax, and uncertainty (Section~\ref{sec:astrometry}); \texttt{e\_plx} includes the $\sim$1.5$\times$ inflation for $\mathit{RUWE}>1.4$\strut} \\
\texttt{plx\_snr} &  & \parbox[t]{0.74\textwidth}{$\plxsnr$, with the inflated \texttt{e\_plx}; the catalog contains $\plxsnr>2$\strut} \\
\texttt{dist}, \texttt{b\_dist}, \texttt{B\_dist} & kpc & \parbox[t]{0.74\textwidth}{Distance: median and 16th/84th percentiles of the distance posterior (Section~\ref{sec:distances})\strut} \\
\cutinhead{Extinction}
\texttt{dust\_map} &  & \parbox[t]{0.74\textwidth}{Dust map that sets the extinction prior (Figure~\ref{fig:dust-maps})\strut} \\
\texttt{E\_m} &  & \parbox[t]{0.74\textwidth}{Map extinction $E_{\rm m}$, converted to \citetalias{Zhang2023} units, before correction\strut} \\
\texttt{E\_map}, \texttt{e\_E\_map} &  & \parbox[t]{0.74\textwidth}{Corrected prior extinction and its width, from \eqref{eq:glue} and Table~\ref{tab:glue}\strut} \\
\texttt{E\_fit}, \texttt{e\_E\_fit} &  & \parbox[t]{0.74\textwidth}{Fitted extinction $E_{\rm map}+\Delta E$ of the single-star fit, and its uncertainty\strut} \\
\texttt{AV}, \texttt{e\_AV} & mag & \parbox[t]{0.74\textwidth}{$A_V=2.779\,E_{\rm fit}$ and its uncertainty\strut} \\
\texttt{RV}, \texttt{e\_RV} &  & \parbox[t]{0.74\textwidth}{$R_V$ diagnostic from a refit with $R_V$ free, and its uncertainty; empty where the data do not constrain it (Section~\ref{sec:val-ext}). Not used for any other column\strut} \\
\texttt{flag\_RV} &  & \parbox[t]{0.74\textwidth}{$R_V$ constrained by the data: $E>0.5$ and formal uncertainty $<0.21$; \texttt{RV} is empty where false\strut} \\
\texttt{e\_logL\_RV} & dex & \parbox[t]{0.74\textwidth}{$R_V$ term of the $\log L$ uncertainty, $f\,k_L\,E\,\sigma_{R_V}$ with $\sigma_{R_V}=0.3$, the width of the $R_V$ prior (Section~\ref{sec:val-lum}); included in \texttt{e\_logL}\strut} \\
\texttt{BPRP0}, \texttt{MG0} & mag & \parbox[t]{0.74\textwidth}{$\cfit$ and $M_{G,0}$, dereddened with $E_{\rm fit}$, at the median distance $d$\strut} \\
\texttt{e\_BPRP0} & mag & \parbox[t]{0.74\textwidth}{Uncertainty of \texttt{BPRP0}: spread of the fitted $E$, with a 0.01\,mag floor\strut} \\
\cutinhead{Stellar parameters}
\texttt{Teff}, \texttt{e\_Teff} & K & \parbox[t]{0.74\textwidth}{Effective temperature and uncertainty from \eqref{eq:teff-err} in Section~\ref{sec:params}\strut} \\
\texttt{Teff\_lowerlimit} &  & \parbox[t]{0.74\textwidth}{\texttt{Teff}, \texttt{logL}, \texttt{Mass} are lower limits: bluer than the color relation ($\cfit<-0.36$), with the color temperature after an O-type label veto (Section~\ref{sec:params})\strut} \\
\texttt{Teff\_method} &  & \parbox[t]{0.74\textwidth}{$T_{\rm eff}$ from the color relation, the IACOB hot-star second fit, or a blend with \eqref{eq:join}\strut} \\
\texttt{BC\_G} & mag & \parbox[t]{0.74\textwidth}{MIST bolometric correction at $T_{\rm eff}$ and $\log g=4$\strut} \\
\texttt{logL}, \texttt{e\_logL} & $[L_\odot]$ & \parbox[t]{0.74\textwidth}{$\log L=(4.74-M_{G,0}-BC_G)/2.5$ and its uncertainty, including the extinction-curve term (Section~\ref{sec:val-lum})\strut} \\
\texttt{Mass}, \texttt{b\_Mass}, \texttt{B\_Mass} & $M_\odot$ & \parbox[t]{0.74\textwidth}{Initial mass from MIST tracks ([Fe/H]$\,=0$) at ($T_{\rm eff}$, $L$), single-star, and its 16th/84th percentiles\strut} \\
\texttt{logAge}, \texttt{b\_logAge}, \texttt{B\_logAge} & [yr] & \parbox[t]{0.74\textwidth}{Age from the same tracks, and its 16th/84th percentiles (Section~\ref{sec:params}); some ages are upper limits, or empty if the star is below the ZAMS\strut} \\
\texttt{below\_ZAMS} &  & \parbox[t]{0.74\textwidth}{Below the MIST ZAMS: \texttt{logAge} empty, and \texttt{Mass} is the ZAMS mass at $T_{\rm eff}$\strut} \\
\texttt{flag\_supergiant} &  & \parbox[t]{0.74\textwidth}{$M_{G,0}<-5$: likely supergiant, which relies on the IACOB supergiant templates (Section~\ref{sec:val-teff})\strut} \\
\texttt{flag\_template\_edge} &  & \parbox[t]{0.74\textwidth}{Fitted with the bluest empirical templates of the grid\strut} \\
\texttt{hot\_pass} &  & \parbox[t]{0.74\textwidth}{Refitted with the IACOB hot-star templates (Section~\ref{sec:params})\strut} \\
\texttt{p\_iacob}, \texttt{p\_iacob\_sg} &  & \parbox[t]{0.74\textwidth}{Weight of the IACOB templates, and of the IACOB supergiant templates alone, in the hot-star fit; empty without \texttt{hot\_pass}\strut} \\
\texttt{flag\_iacob\_fit} &  & \parbox[t]{0.74\textwidth}{Well fit by an IACOB template: \texttt{p\_iacob}$\,>0.5$ and empirical $p\ge10^{-3}$ of the hot-star fit\strut} \\
\cutinhead{Binarity (Section~\ref{sec:binaries})}
\texttt{P\_MSMS} &  & \parbox[t]{0.74\textwidth}{Posterior probability of the binary model, with equal prior probabilities\strut} \\
\texttt{logZ\_ratio} &  & \parbox[t]{0.74\textwidth}{$\log_{10}(\mathcal{Z}_{\rm MSMS}/\mathcal{Z}_{\rm MS})$, the evidence ratio of the binary and single-star models (Section~\ref{sec:binary-model})\strut} \\
\texttt{flag\_binary} &  & \parbox[t]{0.74\textwidth}{Strict binary candidate: passed by 1\% of held-out template members (Section~\ref{sec:binary-model})\strut} \\
\texttt{cand\_binary} &  & \parbox[t]{0.74\textwidth}{Binary candidate tier, independent of \texttt{flag\_binary}: passed by 10\% of held-out members; only for $\cfit\ge-0.1$\strut} \\
\cutinhead{Classification and flags (Section~\ref{sec:flags})}
\texttt{in\_main} &  & \parbox[t]{0.74\textwidth}{In the catalog; full table only\strut} \\
\texttt{flags} &  & \parbox[t]{0.74\textwidth}{Bit mask of the flags, defined by the \texttt{FLAG}$n$ header keys\strut} \\
\texttt{OB} &  & \parbox[t]{0.74\textwidth}{$\cfit<\cOB$ ($T_{\rm eff}>10$\,kK on the color relation): true, false, or empty if unclassified. Every \cat\ star has \texttt{OB} true; the full table also holds the other fitted stars\strut} \\
\texttt{p\_OB} &  & \parbox[t]{0.74\textwidth}{Probability that $T_{\rm eff}>10$\,kK, from $T_{\rm eff}$ and its uncertainty with \eqref{eq:phot}; tested on \citetalias{Rix2026} and LAMOST in Section~\ref{sec:purity}\strut} \\
\texttt{P\_O} &  & \parbox[t]{0.74\textwidth}{Probability that $T_{\rm eff}>30$\,kK, same definition; empty for \texttt{Teff\_lowerlimit} stars and vetoed O-type labels (Section~\ref{sec:params})\strut} \\
\texttt{flag\_hot\_unvalidated} &  & \parbox[t]{0.74\textwidth}{Second-fit temperature not trusted: a vetoed O-type label, or a refitted star with first-fit $E_{\rm fit}\ge3$, or with an O-type label at $M_{G,0}>-2$ (Section~\ref{sec:flags})\strut} \\
\texttt{Cstar\_ok} &  & \parbox[t]{0.74\textwidth}{Reliable BP/RP photometry, $|C^\star|<3\sigma_{C^\star}$ \citep{Riello2021}\strut} \\
\texttt{flag\_E\_unvalidated} &  & \parbox[t]{0.74\textwidth}{DECaPS sightline with $E_{\rm m}>2$, where no reference tests the extinction (Section~\ref{sec:limitations})\strut} \\
\texttt{flag\_hiE\_decaps} &  & \parbox[t]{0.74\textwidth}{\texttt{flag\_E\_unvalidated} for a star refitted with the hot-star templates\strut} \\
\texttt{sfd\_only} &  & \parbox[t]{0.74\textwidth}{Extinction prior from SFD only\strut} \\
\texttt{plx\_snr\_le5} &  & \parbox[t]{0.74\textwidth}{$\plxsnr\le5$\strut} \\
\texttt{flag\_presel} &  & \parbox[t]{0.74\textwidth}{Added by the looser preselection, color below 0.5 at $E+2\sigma_E$ of the prior; lower purity\strut} \\
\texttt{flag\_hot\_misfit} &  & \parbox[t]{0.74\textwidth}{Hot-star refit at $E_{\rm fit}\ge2$ with $\chi^2/{\rm dof}\ge3$, mostly G and K stars; full table only (Section~\ref{sec:sample})\strut} \\
\texttt{flag\_highE\_misfit} &  & \parbox[t]{0.74\textwidth}{Not refitted, $E_{\rm fit}\ge2.5$ with $\chi^2/{\rm dof}\ge3$, mostly late-type stars; full table only (Section~\ref{sec:sample})\strut} \\
\texttt{flag\_cool\_refit} &  & \parbox[t]{0.74\textwidth}{Hot-star refit with $T_{\rm eff}<10$\,kK, outside the OB-type definition; full table only (Section~\ref{sec:params})\strut} \\
\texttt{flag\_noMS} &  & \parbox[t]{0.74\textwidth}{No admissible single-star fit; stellar parameters not given\strut} \\
\texttt{gof\_p} &  & \parbox[t]{0.74\textwidth}{Empirical goodness-of-fit $p$-value of the best model\strut} \\
\texttt{n\_eff} &  & \parbox[t]{0.74\textwidth}{Effective number of templates in the single-star fit\strut} \\
\texttt{flag\_poorMS} &  & \parbox[t]{0.74\textwidth}{Poor single-star fit, empirical $p<10^{-3}$\strut} \\
\enddata
\end{deluxetable*}